\documentclass[aps,pra,10pt,a4paper,onecolumn,superscriptaddress,showkeys,showpacs]{revtex4-2}
\usepackage[T1]{fontenc}
\usepackage{lmodern}
\usepackage{amsmath,amssymb,amsthm}
\usepackage{graphicx}
\usepackage{float}
\usepackage{microtype}
\usepackage{xcolor}
\usepackage{booktabs}
\usepackage{orcidlink}
\usepackage{hyperref}
\hypersetup{colorlinks=true,linkcolor=black,urlcolor=blue!50!black,citecolor=black}
\newcommand{\Tr}{\operatorname{Tr}}
\newcommand{\D}{\mathcal{D}}

\newtheorem{lemma}{Lemma}
\newcommand{\id}{I}
\newcommand{\A}{\mathcal A}
\newcommand{\ad}{\operatorname{ad}}
\begin{document}
	\title{Operational Control of Slow Quantum Relaxation through Parity-Sector Populations}

	\author{G. D. de Moraes Neto~\orcidlink{0000-0003-4273-8380}}
	\email{gentil.neto@hibiuh.edu.cn}
	\affiliation{Department of Fundamental Sciences, Hainan Bielefeld University of Applied Sciences, Danzhou, Hainan 578101, China}
        
        	\author{Gabriella G. Damas~\orcidlink{0000-0003-3376-9281}}
\email{gabrielladamas@discente.ufg.br}
	\affiliation{Instituto de Física, Universidade Federal de Goiás, 74.001-970, Goiânia- GO, Brazil}
	
	\author{Diego Paiva Pires~\orcidlink{0000-0003-4936-1969}}
	\affiliation{Programa de Pós-Graduação em Física, Universidade Federal do Maranhão, Campus Universitário do Bacanga, 65080-805, São Luís, Maranhão,Brazil}

    	\author{Norton G. de Almeida~\orcidlink{0000-0001-8517-6774}}
	\affiliation{Instituto de Física, Universidade Federal de Goiás, 74.001-970, Goiânia- GO, Brazil}
	
	\begin{abstract}
Controlling the late relaxation of an interacting open quantum system usually requires identifying its slow Liouvillian modes. We show how spatially correlated dissipation and interacting dynamics select a slow parity-sector imbalance that can be controlled through state preparation. In reflection-symmetric arrays, parity-even collective jumps preserve the populations of the two physical parity sectors, while weaker parity-odd channels exchange them. When other populations and coherences relax more rapidly, matching the stationary sector balance suppresses the leading slow-mode amplitude without changing its decay rate. We derive the parity current and construct an interacting spin model realizing the required spectral separation at every fixed finite size in a controlled weak-leakage limit. In an interacting thermal Davies model, full-rank, isospectral, energy-diagonal states exhibit a thermodynamic Mpemba reversal through population redistribution alone. A driven bosonic dimer extends the preparation principle to a non-Gibbs stationary state and reveals the role of competing slow coherences. In a four-qutrit waveguide model, parity signals from two Bell preparations select a calibrated mixture that relaxes faster than stationary-parity matching in both full-state trace distance and excitation readout, with finite-shot precision quantified. Together, these results identify the conditions under which a measurable sector population can control late quantum relaxation.
\end{abstract}
\keywords{Quantum relaxation, quantum Mpemba effect, spatially correlated dissipation, reflection symmetry, reservoir engineering}
\pacs{03.65.Yz, 05.30.-d, 05.70.Ln}
\maketitle
	
\section{Introduction}
\label{sec:intro}

The relaxation of an open quantum system depends on both the decay rates of its dynamical modes and the amplitudes with which these modes are excited by the initial state. An initially more distant state may therefore overtake one that starts closer to equilibrium. The thermal Mpemba problem~\cite{MpembaOsborne1969} admits a spectral interpretation in Markovian dynamics~\cite{LuRaz2017,Klich2019,Carollo2021,Ares2025,Teza2026}. Exponentially accelerated cooling has been observed in colloidal systems~\cite{Kumar2020}, while inverse and strong quantum Mpemba relaxation have been demonstrated in trapped-ion, photonic, and superconducting systems~\cite{Shapira2024,Zhang2025,XuSuperconducting2026,Zhan2026Coherence}. A strong Mpemba reversal occurs when the initially more distant preparation cancels all contributions at the slowest decay rate, while the reference retains a contribution at that rate~\cite{Carollo2021,Song2026,Xu2026}. The time required to reach a prescribed accuracy depends also on the amplitudes of the surviving modes~\cite{BeatoTeza2026,MackinnonPaternostro2026}.

The amplitude of a Liouvillian decay mode is determined by the overlap of its left eigenoperator with the initial density matrix. Unitary transformations and population rearrangements can suppress slow-mode amplitudes~\cite{Carollo2021,Kochsiek2022,CaldasPires2026,Hong2026Geometric}, while symmetry selection and many-body criticality can restrict the spectral contributions excited by a preparation~\cite{Westhoff2025,Wei2026}. Metastability theory describes the effective dynamics among long-lived states~\cite{Macieszczak2016,MacieszczakRose2021}, and weak interactions between dissipative subsystems can establish population-matching conditions for accelerated relaxation~\cite{Longhi2026}. Exact selection through the energy expectation is possible in locally dephased constrained Rydberg chains, where the Hamiltonian is a left Liouvillian eigenoperator~\cite{Xu2026}. These results motivate the search for physical observables that provide preparation targets without reconstruction of many-body eigenoperators.

Collective dissipation offers a route to such observables. Weak local dissipation can couple otherwise protected collective-spin sectors, leading to preparation-dependent relaxation~\cite{Saliba2026}; collective bosonic modes coupled to a common reservoir provide another setting for anomalous relaxation~\cite{deAraujo2026}. More generally, the environment can shape anomalous relaxation through its noise and spectral properties~\cite{FurtadoSantos2025,ZhaoHou2026}. In a mirror-symmetric array, spatial reservoir correlations organize the collective dissipative channels according to their reflection parity. Reflection-even jumps preserve the populations of the physical parity sectors, whereas reflection-odd jumps transfer population between them. When the array is small compared with the characteristic reservoir length scale, destructive interference suppresses the odd collective channels. Such interference underlies collective radiance and subradiance~\cite{Dicke1954,Lehmberg1970,Sheremet2023}, with experimental manifestations in superconducting waveguide circuits and atomic systems~\cite{Zanner2022,Guerin2016,Rui2020}.

Anomalous relaxation also accompanies symmetry restoration in isolated and driven many-body systems~\cite{Joshi2024,Rylands2024,ChenDickeSymmetry2026,Summer2026}. Here the relevant memory is carried by the populations of physical symmetry sectors. When symmetry-preserving dynamics relax the remaining populations and coherences more rapidly than the weak parity-changing dissipation exchanges the sector weights, their difference emerges as a slow variable. The corresponding left Liouvillian eigenoperator approaches reflection parity centered on its stationary expectation. This identifies a preparation strategy based on matching the initial and stationary parity expectations. At finite leakage, time-resolved parity measurements on two accessible endpoint preparations refine this leading target.

Collectively coupled accelerated quantum detectors
provide a realization of strong Mpemba relaxation
through weak exchange between reflection
sectors~\cite{Matos2026Accelerated}.
Here we develop the microscopic population dynamics
underlying this mechanism, deriving the exact parity
current and establishing the conditions under which
the sector populations provide an effective description
of late-time relaxation. For a constructive class of
interacting spin chains, we analytically establish an
isolated slow parity-population mode at every fixed
finite size in the weak-leakage regime. The separation
of timescales follows from two complementary physical
ingredients: the suppression of reflection-odd reservoir
channels and the relaxation of other degrees of freedom
through the interacting dynamics.

The resulting preparation mechanism has consequences for both thermal and driven open quantum systems. In an interacting thermal model, redistribution of energy populations between reflection sectors produces preparations with identical entropy but different nonequilibrium free energies and slow relaxation amplitudes. With two thermal reservoirs, the slow sector imbalance also contributes to the relaxation of heat currents. In a driven nonlinear
bosonic dimer, varying the stabilization amplitude reverses the relaxation ordering of two fixed initial preparations by modifying their slow-mode amplitudes and their distances from the coherent stationary state. These examples establish distinct ways of controlling relaxation through parity populations and reservoir parameters.

The operational aspect of the preparation strategy is developed in a four-qutrit waveguide model, where time-resolved reflection-parity signals calibrate the mixing probability of two Bell-state preparations. The calibrated mixture exhibits faster relaxation in both full-state trace distance and the experimentally accessible excitation signal. The analysis connects this relaxation advantage to the precision of parity measurements, preparation errors, and calibration overhead.

Extending this mechanism to large arrays requires control of both the global parity contrast and the relaxation of the remaining many-body degrees of freedom. We derive size-dependent preparation and measurement requirements, distinguish instantaneous parity transfer from asymptotic population relaxation, and establish observable bounds that reveal relaxation processes unresolved by parity. An explicit fixed-footprint spin-chain construction
identifies internal excitation memory that can survive stationary-parity matching, while an engineered detailed-balance model demonstrates a thermodynamic-limit free-energy reversal. Together, these results identify the physical resources required for parity-based preparation to control relaxation beyond few-body systems.

\begin{figure}[t]
    \centering
    \includegraphics[width=0.98\textwidth]{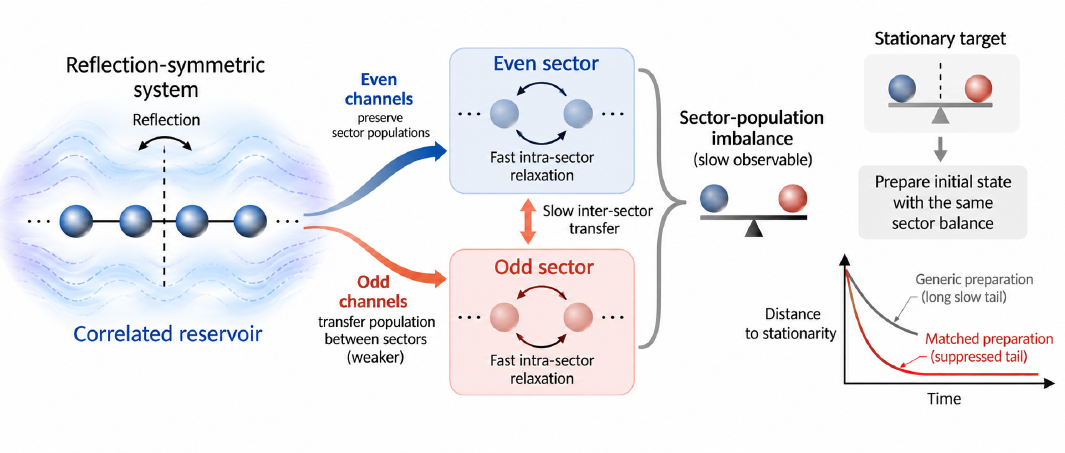}
\caption{Reservoir-guided control of slow parity relaxation. Spatially correlated dissipation in a reflection-symmetric system gives rise to collective channels of definite reflection parity. Reflection-even channels preserve the sector populations $p_+$ and $p_-$, whereas reflection-odd channels induce population exchange between them. When intra-sector relaxation is fast compared with inter-sector population exchange,
the late-time dynamics are governed primarily by the population imbalance $q=p_+-p_-=\Tr(\Pi\rho)$.
Matching the initial imbalance to its stationary value suppresses the leading slow-mode amplitude without
altering the intrinsic decay rate. The colored pathways distinguish the reflection parity of the dissipative
channels. The schematic relaxation curves illustrate the effect of different initial preparations evolving
toward the same stationary state under the same Liouvillian.}
    \label{fig:overview}
\end{figure}

Figure~\ref{fig:overview} summarizes the mechanism that connects collective reservoir channels, reflection-sector populations, and preparation-dependent relaxation. The following analysis establishes when this physical population imbalance provides an effective and measurable description of the slow dynamics.

	\section{Weakly leaking reflection sectors as a measurable slow variable}
\label{sec:mechanism}

When population exchange between reflection-parity sectors is
much slower than the relaxation of the remaining degrees of
freedom, the Liouvillian can acquire an isolated nonzero
eigenvalue near zero whose associated mode describes the
relaxation of the parity-sector population imbalance.
Such spectral separation underlies open-system
metastability~\cite{Macieszczak2016}. In this regime, the
leading slow-mode amplitude is determined by the parity-sector
populations, without requiring reconstruction of the many-body
left eigenoperator.

For a system of $N$ sites, the reflection operator $\Pi$ reverses
the site order and satisfies $\Pi^\dagger=\Pi$ and $\Pi^2=I$,
where $I$ is the identity. Its eigenvalues $\pm1$ define two
parity sectors with projectors $P_\pm=(I\pm\Pi)/2$ and populations
$p_\pm(t)=\Tr[P_\pm\rho(t)]$, satisfying $p_+(t)+p_-(t)=1$.
Their imbalance is
\begin{equation}
    q(t)=p_+(t)-p_-(t)=\Tr[\Pi\rho(t)].
    \label{eq:parity_imbalance}
\end{equation}
The populations measure the total weight of the state in the
subspaces that are symmetric or antisymmetric under spatial
reflection. Each sector generally contains many energy levels
and supports its own internal dynamics. Two states can therefore
have identical parity-sector populations while differing
substantially in their energies, correlations, and internal
occupations.

The conservation of these populations depends on how reflection
symmetry is realized in the dissipative dynamics. When the
Hamiltonian and every jump operator commute with $\Pi$,
the parity-sector populations are conserved: $\Pi$ is a strong
symmetry, and the dynamics admits no unique stationary balance
between the sectors. A generator can also remain invariant
under conjugation of the density matrix by $\Pi$ while containing
jumps that exchange the sector populations. This weak symmetry
does not, in general, conserve $p_\pm$~\cite{BucaProsen2012,
AlbertJiang2014,Lieu2020}. Weak breaking of a strong symmetry
can therefore generate a separation of timescales in which
the system retains memory of its initial sector populations
after the remaining degrees of freedom have nearly
equilibrated~\cite{Halati2022,MacieszczakRose2021,Matern2023}.
The relevant question here is how the environment determines
the rate at which this memory is lost.

Spatially correlated reservoirs provide a physical mechanism
for controlling population exchange between reflection sectors.
When several sites couple to a common electromagnetic, phononic,
or engineered propagating field, the environmental fluctuations
at different sites are correlated. At a transition frequency
$\Omega$, these correlations are described by the damping matrix
$C_{ij}(\Omega)$, whose diagonal elements determine the local
dissipative strengths, while its off-diagonal elements characterize
correlations between the transitions at sites $i$ and $j$.
The magnitude and phase of these correlations determine the
constructive or destructive interference between local transition
amplitudes.

Because the frequency-resolved damping matrix is positive
semidefinite, it can be diagonalized into orthogonal spatial
combinations. Its eigenvectors determine the collective
transition operators through which the reservoir acts on the
system, while the corresponding eigenvalues determine their
dissipative strengths. For two equivalent emitters with real
spatial cross-correlations, this structure takes the form
\begin{align*}
    C&=\begin{pmatrix}
        c_0&c_{12}\\
        c_{12}&c_0
    \end{pmatrix},\\
    u_e&=\frac{(1,1)}{\sqrt2},\qquad
    u_o=\frac{(1,-1)}{\sqrt2},\\
    \lambda_{e/o}&=c_0\pm c_{12}.
\end{align*}
Here $c_0$ characterizes the local reservoir fluctuations and
$c_{12}$ their spatial cross-correlation. Denoting the local
transition operators by $A_1$ and $A_2$, the collective
transition operators are
\begin{equation*}
    B_e=\frac{A_1+A_2}{\sqrt2},\qquad
    B_o=\frac{A_1-A_2}{\sqrt2},
\end{equation*}
with corresponding jump operators
$C_e=\sqrt{\lambda_e}B_e$ and $C_o=\sqrt{\lambda_o}B_o$.
When the two emitters experience nearly identical reservoir
fluctuations, $c_{12}\simeq c_0$, their transition amplitudes
interfere constructively in the symmetric channel and
destructively in the antisymmetric one. The reservoir thus
couples predominantly to the symmetric combination, while
the antisymmetric channel is suppressed. This interference
is the origin of bright and dark collective channels in
collective radiance~\cite{Dicke1954,Lehmberg1970,Lehmberg1970II,Sheremet2023}.
The two channels also have distinct symmetry properties:
under spatial reflection, $C_e$ is invariant whereas $C_o$
changes sign. For two spins, the reflection-even and reflection-odd subspaces are the triplet and singlet sectors. Weak independent local dissipation can couple these sectors in a collectively damped system~\cite{Saliba2026}; its two local jumps can be expressed as even and odd combinations. Spatial correlations provide a continuous means of controlling their relative strengths.

For a reflection-symmetric array, this construction extends
beyond two emitters. Reflection exchanges the local transition
operators at sites $i$ and $N+1-i$. If the damping matrix is
also invariant under spatial reversal, its collective
eigenvectors can be chosen reflection even or reflection odd.
The resulting dissipative channels either preserve the
physical parity of the system or transfer population between
opposite parity sectors. Near collectivity, the suppression
of odd spatial channels reflects the limited ability of the
environment to resolve differences between emitter positions.
The environment can consequently redistribute excitations
within each parity sector while inducing much weaker population
exchange between them. The spatial decomposition of the
reservoir channels is derived in Appendix~\ref{app:reflection}
and developed for general arrays in Sec.~\ref{sec:generalN}.

Collective reservoirs and their dark channels are experimentally
accessible in several platforms. Shared microwave waveguides
produce phase-dependent collective emission and permit control
of long-lived dark states in superconducting-qubit
arrays~\cite{Zanner2022}. Subradiant decay has also been observed
in cold atomic ensembles~\cite{Guerin2016}, while the collective
optical response of ordered atomic layers can be controlled
through their spatial organization~\cite{Rui2020}. These
platforms provide the reservoir ingredients needed to control
parity-changing dissipation. The emergence of a slow
parity-population mode additionally depends on the symmetry
of the Hamiltonian and the relaxation dynamics within the
sectors, as illustrated by the interacting thermal model
in Sec.~\ref{sec:fourspin}.

We denote the even and odd collective jump operators by $C_{e,\mu}$ and $C_{o,\nu}$, where $\mu$ and $\nu$ distinguish the channels within each symmetry class and the dissipative strengths are absorbed into the jump operators. Setting $\hbar=1$, the Gorini--Kossakowski--Sudarshan--Lindblad (GKLS) equation~\cite{Gorini1976,Lindblad1976,BreuerPetruccione} takes the form
\begin{align} \nonumber
    \dot\rho=\mathcal L\rho={}&-i[H,\rho]
    +\sum_\mu\mathcal D[C_{e,\mu}]\rho
    &+\sum_\nu\mathcal D[C_{o,\nu}]\rho,\\
    \mathcal D[C]\rho={}&C\rho C^\dagger
    -\tfrac12\{C^\dagger C,\rho\},
    \label{eq:gkls}
\end{align}
where $H$ is the system Hamiltonian and $\mathcal L$ the Liouvillian generator. Reflection symmetry of the Hamiltonian and the definite parity of the collective jump operators imply
\begin{equation}
    [H,\Pi]=0,\qquad
    \Pi C_{e,\mu}\Pi=+C_{e,\mu},\qquad
    \Pi C_{o,\nu}\Pi=-C_{o,\nu}.
    \label{eq:parity_jump_conditions}
\end{equation}
Consequently, $C_{e,\mu}P_\pm=P_\pm C_{e,\mu}$, whereas $C_{o,\nu}P_\pm=P_\mp C_{o,\nu}$. An even jump preserves the parity of a state supported in one sector, while an odd jump transfers it to the opposite sector whenever the jump has nonzero amplitude. Since $C^\dagger C$ commutes with $\Pi$ for a jump operator of definite parity, the anticommutator terms act within the original sectors. Population exchange therefore originates exclusively from the gain terms of the odd dissipators.

The distinct actions of the collective channels lead to an exact decomposition of the Liouvillian,
\begin{equation}
    \mathcal L=\mathcal L_{\rm preserve}+\mathcal L_{\rm flip},
    \label{eq:liouvillian_decomposition}
\end{equation}
where
\begin{align} \nonumber
    \mathcal L_{\rm preserve}\rho
    &=-i[H,\rho]+\sum_\mu\mathcal D[C_{e,\mu}]\rho,
    \\
    \mathcal L_{\rm flip}\rho
   & =\sum_\nu\mathcal D[C_{o,\nu}]\rho.
    \label{eq:liouvillian_parts}
\end{align}
The preserving part conserves $p_+$ and $p_-$, whereas the complete generator generally admits only the weaker conjugation symmetry and allows population exchange between the sectors.

The microscopic population flux is determined by the positive
operator $K_o=\sum_\nu C_{o,\nu}^\dagger C_{o,\nu}$, which
commutes with $\Pi$. The Hamiltonian and even dissipators
give no contribution to $\mathcal L^\dagger\Pi$, whereas
each odd dissipator contributes
$\mathcal D^\dagger[C_o]\Pi=-2\Pi C_o^\dagger C_o$.
The adjoint Liouvillian therefore satisfies
\begin{equation}
    \mathcal L^\dagger\Pi=-2\Pi K_o.
    \label{eq:parity_adjoint}
\end{equation}
Writing $\rho_{\pm\pm}=P_\pm\rho P_\pm$ for the unnormalized
diagonal parity blocks of the density matrix, the population
dynamics follows as
\begin{equation}
    \dot p_+=-\Tr(K_o\rho_{++})
    +\Tr(K_o\rho_{--})=-\dot p_-.
    \label{eq:parity_flux}
\end{equation}
The two contributions represent the outgoing and incoming
probability fluxes of the even sector. Since $K_o$ is block
diagonal in the reflection basis, inter-sector coherences do
not enter these fluxes directly. The fluxes generally depend,
however, on the internal state of each sector rather than
solely on its total population.

An exact closure of the population dynamics occurs when the
total odd-jump intensity is constant within each reflection
sector. In this case, $K_o=aP_++bP_-$, with $a,b\geq0$,
and Eq.~\eqref{eq:parity_flux} reduces to
\begin{equation}
    \dot q=-(a+b)\left[q-\frac{b-a}{a+b}\right],
    \qquad a+b>0.
    \label{eq:parity_exact_closure}
\end{equation}
The centered parity $\Pi-q_{\rm ss}I$, with
$q_{\rm ss}=(b-a)/(a+b)$, is then an exact left eigenobservable
of the Liouvillian with eigenvalue $-(a+b)$. Its expectation
relaxes exponentially, independently of the internal dynamics
of either sector. For $a=b=0$, parity is strictly conserved.
The condition $K_o=aP_++bP_-$ is both necessary and sufficient
for the adjoint dynamics considered here to preserve the
linear span of $I$ and $\Pi$, as shown in
Appendix~\ref{app:projection}. Exact population closure
requires no separation of timescales, although the dominance
of this parity mode at late times requires the remaining
nonstationary modes to decay faster.

In interacting systems, the odd channels generally address selected transitions, and their intensities depend on the internal occupations of each sector. A closed population description can nevertheless emerge through fast relaxation under the preserving generator. Assume that each parity sector admits a unique normalized conditional stationary state, denoted by $\rho_+$ and $\rho_-$, and that all complementary modes, including coherences between the sectors, decay at rates bounded below by $\Delta_{\rm intra}>0$. The preserving dynamics then approaches the stationary manifold
\begin{equation}
    \rho_{\rm fast}\simeq p_+\rho_++p_-\rho_-.
    \label{eq:fast_manifold}
\end{equation}
The conditional stationary states determine the internal structure of each sector, while their relative populations remain conserved.

Weak parity-changing dissipation lifts this stationary
degeneracy by allowing population exchange between the
sectors. When this exchange is sufficiently slow, the
internal states remain close to $\rho_\pm$ while their
populations evolve. Projecting the full Liouvillian onto
the stationary manifold of the preserving generator yields,
to leading order in the odd-channel strength,
\begin{equation}
    \frac{d}{dt}
    \begin{pmatrix}p_+\\p_-\end{pmatrix}
    \simeq
    \begin{pmatrix}
        -k_{+\to-}&k_{-\to+}\\
        k_{+\to-}&-k_{-\to+}
    \end{pmatrix}
    \begin{pmatrix}p_+\\p_-\end{pmatrix}.
    \label{eq:rate_matrix}
\end{equation}
The transition rates
$k_{\pm\to\mp}=\Tr(K_o\rho_\pm)$ are the expectations
of the odd-channel jump intensities in the corresponding
conditional stationary states. Their dependence on the
microscopic reservoir channels is developed for general
$N$ in Sec.~\ref{sec:generalN}, with the perturbative
derivation and its validity conditions given in
Appendix~\ref{app:projection}. For
$k_{+\to-}+k_{-\to+}>0$, the rate matrix has a zero
eigenvalue associated with the stationary population balance
and a nonzero eigenvalue $-(k_{+\to-}+k_{-\to+})$.
The separation of timescales thus reduces the many-body
relaxation to an effective two-state population dynamics,
whose slow decay rate is determined by inter-sector exchange.

The associated left Liouvillian eigenoperator determines how strongly the initial state excites this slow relaxation mode. For an isolated real slow eigenvalue satisfying $\mathcal L^\dagger L_s=-\gamma_sL_s$, the amplitude is proportional to $\Tr(L_s^\dagger\rho_0)$. Within the projected population dynamics, the corresponding left eigenobservable is centered reflection parity. In the weak-leakage regime, the full left eigenoperator therefore takes the leading-order form
\begin{equation}
    L_s\simeq c(\Pi-q_{\rm ss}I),
    \label{eq:left_eigenoperator}
\end{equation}
where $c$ is a normalization constant and $q_{\rm ss}=\Tr(\Pi\rho_{\rm ss})$ is the stationary parity of the full dynamics.

The symmetry of the slow eigenoperator determines how the population mode can be controlled. Let $\mathcal P(X)=\Pi X\Pi$ denote reflection conjugation in operator space. A symmetry-odd left eigenoperator satisfying $\mathcal P(L_{\rm odd})=-L_{\rm odd}$ has zero overlap with every reflection-invariant initial state~\cite{Westhoff2025}. The population-mode operator $\Pi-q_{\rm ss}I$ is even under $\mathcal P$, and its overlap with a reflection-invariant preparation depends on the relative weights of the physical parity sectors.

This population memory also differs from the asymmetry that relaxes during symmetry restoration~\cite{Summer2026,ChenDickeSymmetry2026}. With $\Delta_\Pi\rho=\sum_{s=\pm}P_s\rho P_s$, the relative-entropy asymmetry $D(\rho\Vert\Delta_\Pi\rho)$ vanishes for every reflection-invariant state, including any mixture $p_+\rho_++p_-\rho_-$. The imbalance $q=p_+-p_-$ can nevertheless differ from its stationary value. Weak inter-sector exchange therefore gives rise to a relaxation process within the reflection-invariant states themselves. The reservoir-selected slow observable identifies the population balance that controls this process.

The stationary parity consequently provides an operational
preparation target. To leading order, suppression of the
slow population mode requires
\begin{equation}
    \Tr(\Pi\rho_0)=q_0=q_{\rm ss}.
    \label{eq:matching}
\end{equation}
For example, mixing an even-parity seed and an odd-parity
seed with probabilities $(1+q_{\rm ss})/2$ and
$(1-q_{\rm ss})/2$, respectively, realizes this condition
independently of their internal occupations. Equation~\eqref{eq:matching} defines an affine slice of the state space. Preparations on this slice may exhibit distinct early-time dynamics while sharing the same leading-order suppression of the slow relaxation tail. At finite leakage the exact cancellation constraint is set by the corrected left eigenoperator; Sec.~\ref{sec:generalN} examines the accessibility of the parity target.

Equation~\eqref{eq:matching} controls the amplitude of
the slow mode rather than its decay rate. Preparations
evolving under the same Liouvillian share the same
relaxation spectrum, but can approach stationarity on
substantially different timescales because they populate
its modes differently. At finite leakage, corrections to
the left eigenoperator can shift the exact cancellation
point from $q_{\rm ss}$ to a nearby $q_{\rm opt}$ within
a specified preparation family. The thermal and driven
examples below examine this distinction and establish
conditions under which suppression of the slow
parity-population mode allows an initially more distant
state to relax faster, giving rise to a Mpemba reversal
for the chosen distance measure.

\section{An interacting many-body class with a single slow parity population}\label{sec:constructive}

A weak parity-changing bath channel need not produce a single slow variable: the dynamics must also erase memory of the state \emph{within} each reflection sector. In an interacting spin chain, coherent excitation exchange can supply this internal mixing while collective radiation leaves the sector weights nearly conserved. We first establish this separation of timescales at fixed finite system size and then show its relaxation consequences. Consider $N$ two-level sites with excitation-exchange Hamiltonian
\begin{equation}
 B_N=\sum_{i<j}\frac{\sigma_i^+\sigma_j^-+\sigma_i^-\sigma_j^+}{j-i},
 \qquad J_\pm=\sum_{j=1}^N\sigma_j^\pm.
 \label{eq:constructive_exchange}
\end{equation}
The inverse-distance exchange redistributes excitations without changing their total number. Collective lowering and raising by $J_-$ and $J_+$ act on all sites with equal amplitudes; at this collective point both preserve physical reflection parity. Their interplay has the exact algebraic property
\begin{equation}
\{B_N,J_+,J_-\}'=\operatorname{span}\{I,\Pi_N\}
 \qquad(N\ge2),
 \label{eq:constructive_commutant}
\end{equation}
where the prime denotes the set of operators commuting with every listed operator. The proof, valid for even and odd chains, is given in Appendix~\ref{app:constructive}. It means that the preserving generator has no independent conserved observable beyond the identity and reflection. The result depends on the exchange structure, not simply on the presence of a reflection symmetry: purely collective spin dynamics can retain many further conserved quantities.

\begin{figure}[t]
  \centering
  \includegraphics[width=0.95\textwidth]{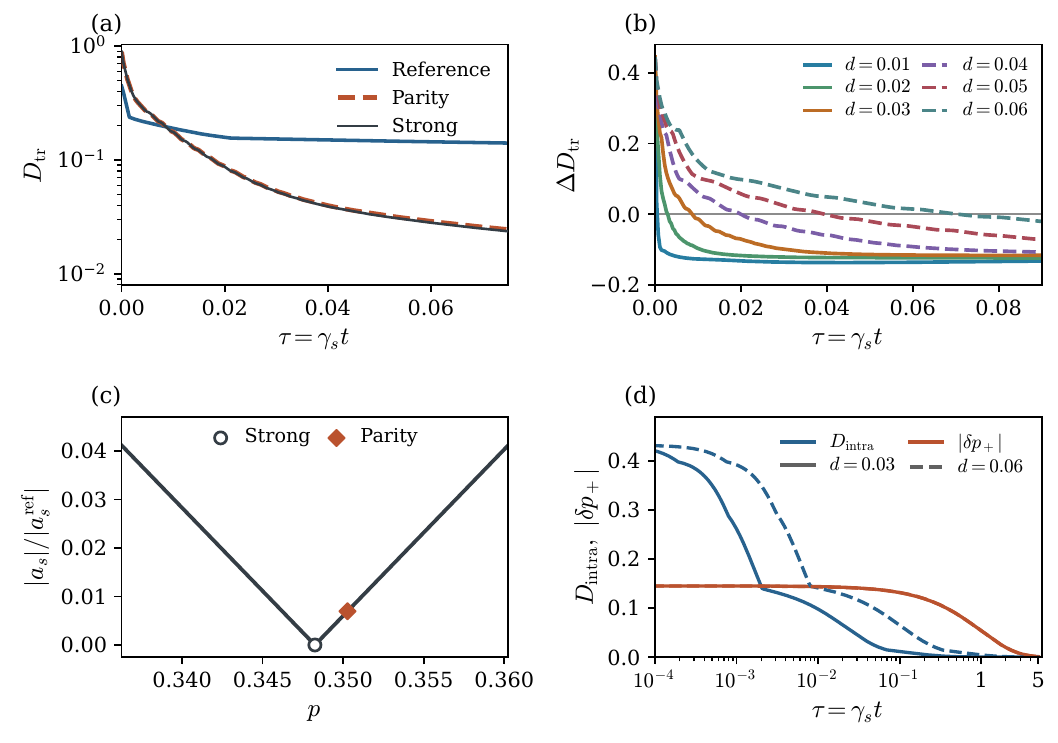}
  \caption{Strong-Mpemba crossing and parity-sector relaxation.
  Four interacting spins evolve under Eq.~\eqref{eq:constructive_gkls}, with $J/\gamma_\downarrow=0.13$ and $\gamma_\uparrow/\gamma_\downarrow=0.4$.
  The preparation family is $\rho_A(p)=(1-p)|1000\rangle\langle1000|+p|1111\rangle\langle1111|$; the closer reference is $\rho_B=(1-\varepsilon)\rho_r+\varepsilon|1111\rangle\langle1111|$, chosen to have at most half the initial trace distance of the tuned preparation (Appendix~\ref{app:constructive_spectral}).
  Here $D_{\rm tr}=\|\rho(t)-\rho_r\|_1/2$ and $\tau=\gamma_s(d)t$.
  (a) At $d=0.03$, both parity matching ($p=q_{\rm ss}$) and exact cancellation ($p=p_*$) overtake the reference.
  (b) The trace-distance difference $\Delta D_{\rm tr}=D_A-D_B$ for six interacting-model settings, with $p_*$ recalculated at each spacing.
  (c) Slow-mode amplitude near cancellation, normalized by that of the reference; the markers distinguish parity matching from the exact zero.
  (d) $D_{\rm intra}$, the distance to the mixture of conditional stationary states (blue), and $|\delta p_+|$, the even-sector population imbalance (orange), for the reference at $d=0.03$ (solid) and $d=0.06$ (dashed). Each spacing uses its own $\gamma_s$; changing $d$ modifies both the bath correlations and the coherent exchange $J B_N/d$.}
  \label{fig:constructive_strong}
\end{figure}

To connect the reflection algebra to the relaxation spectrum, consider a spin array with excitation-conserving coherent exchange and spatially correlated absorption and emission. The dynamics is governed by
\begin{equation}
    \mathcal L_d\rho
    =-i\Big[\frac{J}{d}B_N,\rho\Big]
    +\sum_{i,j=1}^N F_{ij}(d)
    \big(\gamma_\downarrow\mathcal D_{ij}^{-}\rho
    +\gamma_\uparrow\mathcal D_{ij}^{+}\rho\big),
    \label{eq:constructive_gkls}
\end{equation}
where $\mathcal D_{ij}^{\pm}\rho = \sigma_j^\pm\rho\sigma_i^\mp - \frac{1}{2}\{\sigma_i^\mp\sigma_j^\pm,\rho\}$ and $F_{ij}(d) = \operatorname{sinc}[d(i-j)]$, with $\operatorname{sinc}(z) = (\sin z)/z$. Here $d>0$ is the dimensionless separation parameter, $J\ne0$ sets the coherent exchange scale, and $0<\gamma_\uparrow<\gamma_\downarrow$ are the absorption and emission rate coefficients. The matrix $F(d)$ is the Gram matrix of the phase factors $e^{idjv}$ averaged uniformly over $-1\le v\le1$, so it is positive semidefinite and Eq.~\eqref{eq:constructive_gkls} generates completely positive and trace-preserving dynamics for every $d>0$.

Since the coherent exchange conserves the total excitation number $M=\sum_j\sigma_j^+\sigma_j^-$ and all collective channels share the same absorption-to-emission ratio $r=\gamma_\uparrow/\gamma_\downarrow$, the product state
\begin{equation}
    \rho_r=\frac{r^M}{\Tr(r^M)}
    =\bigotimes_{j=1}^N
    \frac{|0\rangle_j\langle0|+r|1\rangle_j\langle1|}
    {1+r}
\end{equation}
is stationary. Using the product-state reflection identity derived in Appendix~\ref{app:reflection}, its stationary parity is
\begin{equation}
    t_N=\Tr(\Pi_N\rho_r)
    =\left[\frac{1+r^2}{(1+r)^2}\right]^{\lfloor N/2\rfloor}.
    \label{eq:constructive_stationary}
\end{equation}
The reservoir thus fixes the stationary excitation distribution and reflection parity through $r$, while the coherent exchange $J$ influences the relaxation spectrum. This stationary state does not generally coincide with the Gibbs state of the interacting Hamiltonian $JB_N/d$.
The preparation family consists of incoherent mixtures of two product states: an excitation at one end of the chain and the fully excited state. Adjusting their relative weight $p$ sets the reflection expectation directly, $q_0=p$. The reference is a different separable mixture, built from the stationary state and the fully excited state (Appendix~\ref{app:constructive}); its initial trace distance from stationarity is at most half that of the farther preparation [Appendix~\ref{app:constructive_spectral}]. However, its parity imbalance is not matched to the stationary one.

The closer reference loses distance rapidly at first, but retains a tail that the farther preparation largely avoids [Fig.~\ref{fig:constructive_strong}(a)]. The source of this difference is the separation between relaxation within each parity sector and transfer of population between the sectors. Let $P_\pm=(I\pm\Pi_N)/2$ and $p_\pm(t)=\Tr[P_\pm\rho_B(t)]$. With the conditional stationary states $\rho_\pm=P_\pm\rho_rP_\pm/p_\pm^{\rm ss}$, define $\rho_{\rm sec}(t)=p_+(t)\rho_++p_-(t)\rho_-$ and $D_{\rm intra}=\frac12\|\rho_B(t)-\rho_{\rm sec}(t)\|_1$. The remaining population imbalance is $\delta p_+=p_+(t)-p_+^{\rm ss}$. Because $\rho_+$ and $\rho_-$ occupy orthogonal sectors, the trace distance obeys
\begin{equation}
 |\delta p_+|\le D_{\rm tr}(\rho_B(t),\rho_r)
 \le |\delta p_+|+D_{\rm intra}.
 \label{eq:constructive_distance_bounds}
\end{equation}
The lower bound follows from measuring parity; the upper bound follows by separating the full deviation into internal relaxation and the change in sector weights. Once $D_{\rm intra}$ becomes small, the distance to stationarity is governed by $|\delta p_+|$. This is the two-stage motion shown directly in Fig.~\ref{fig:constructive_strong}(d). At larger $d$, internal deviations persist longer relative to the parity-transfer timescale, postponing the crossing. Neither regime changes the slow decay rate by altering the initial state: the matched preparation simply excites that mode much less.

Stationary-parity matching requires only the stationary expectation $q_{\rm ss}$, whereas exact cancellation uses the left slow eigenoperator. The two probabilities are close in this model, but not identical. Figure~\ref{fig:constructive_strong}(c) resolves their distinct residual amplitudes; only the latter vanishes exactly. 

The commutant structure established in Eq.~\eqref{eq:constructive_commutant} ensures separation of the slow parity mode from complementary relaxation in the controlled weak-leakage limit. For every fixed $N\geq2$ and fixed positive $J$, $\gamma_\uparrow$, and $\gamma_\downarrow$, the Liouvillian has, at sufficiently small $d>0$, a unique stationary state and an isolated real eigenvalue $-\gamma_s$ associated with the relaxation of the reflection-sector population imbalance. The corresponding decay rate is
\begin{equation}
    \gamma_s(d)=
    \frac{\gamma_\downarrow u N(N^2-1)}
    {9(1-t_N^2)}d^2+O(d^4),
    \label{eq:constructive_rate}
\end{equation}
where $u=r/(1+r)$ is the stationary excitation probability of each spin. In the limit $d\to0$, the corresponding left eigenoperator approaches $(\Pi_N-t_N I)/2$.

The quadratic dependence on $d$ originates from the suppression of the reflection-odd reservoir channels, whereas the interacting commutant structure ensures that the remaining degrees of freedom relax on faster timescales. These properties establish the spectral separation required for parity to act as a slow population variable at fixed finite $N$. The spectral derivation, including the boundedness of the complementary reduced inverse as $d\to0$, is given in Appendix~\ref{app:constructive_spectral}.

The resulting separation of timescales allows the slow relaxation amplitude to be controlled through the initial parity-sector populations. Since the stationary parity $t_N$ is positive, it can be matched by fully separable preparations, without requiring entanglement. This preparation mechanism is established for arbitrary fixed finite $N$ in the weak-leakage regime; its persistence as $N$ increases depends on the scaling of both parity transfer and intra-sector relaxation.

The crossing also persists across the six interacting-model settings of Fig.~\ref{fig:constructive_strong}(b). As the ratio between the internal and parity-transfer timescales decreases, the crossing occurs later in units of the slow relaxation time. Exact removal of the slow mode still selects one mixture at each spacing; a broader interval can yield a finite-time reversal. This preparation tolerance and its disappearance at a fixed observation time for the largest spacing are shown in Fig.~\ref{fig:appH_preparation_window} of Appendix~\ref{app:constructive_window}.

The preparation family is defined in Appendix~\ref{app:finiteN_crossings}, with the corresponding decay rates and first crossing times given in Table~\ref{tab:appHfiniteN}. For fixed total bath phase extent $X=(N-1)d=0.15$, $J/\gamma_\downarrow=0.13$, and $\gamma_\uparrow/\gamma_\downarrow=0.4$, exact slow-mode cancellation produces a trace-distance crossing for $N=2,\ldots,6$. Its onset is nonmonotonic: the $N=3$ crossing occurs near $\gamma_s t=0.34$, whereas those for $N=4$--6 occur near $0.05$. The delay reflects the relaxation of other components after the parity-population amplitude has been cancelled. The preparation family, full finite-size decay rates, and first crossings are given in Appendix~\ref{app:finiteN_crossings}. Since the Hamiltonian prefactor is $J/d$, this fixed-footprint comparison also changes the physical exchange strength as $N$ varies and does not define an asymptotic scaling law.

The parameter $d$ changes both the bath correlation kernel and the coherent exchange $JB_N/d$. The comparison therefore probes the defined interacting model family, rather than bath geometry at a fixed Hamiltonian. The frequency-resolved Davies calculation below asks how the same parity mechanism manifests itself with an interacting Gibbs stationary state.

\section{Reflection structure, leakage rates, and preparations for general $N$}\label{sec:generalN}

For a chain of $N$ sites, spatial reflection is given by a product of swaps between mirror-related sites,
\begin{equation}
    \Pi_N=\prod_{j=1}^{\lfloor N/2\rfloor}S_{j,N+1-j},
    \qquad \Pi_N^2=I,
\end{equation}
where $S_{j,N+1-j}$ exchanges the local states of sites $j$ and $N+1-j$, leaving the central site unchanged for odd $N$. Although the dimensions of the reflection sectors defined by $P_\pm=(I\pm\Pi_N)/2$ grow with system size, their relative populations are specified by a single observable, $q=\Tr(\Pi_N\rho)$. When the internal dynamics and inter-sector coherences relax much faster than population exchange, this observable provides an effective description of the late-time relaxation.

The classification of collective dissipative channels extends to arbitrary reflection-symmetric arrays. Let $\mathsf R_{ij}=\delta_{i,N+1-j}$ denote spatial reversal in the space of reservoir coupling coefficients. For a reflection-symmetric Hamiltonian, $[H,\Pi_N]=0$, and the local transition operators satisfy $\Pi_N A_i(\Omega)\Pi_N=A_{N+1-i}(\Omega)$ when the system–reservoir coupling respects reflection symmetry. If the spatial correlation matrix satisfies $\mathsf R C(\Omega)\mathsf R=C(\Omega)$ at each Bohr frequency, it commutes with $\mathsf R$. The two operators can therefore be diagonalized simultaneously, within each degenerate eigenspace, in a basis of definite reflection parity; the positive semidefiniteness of $C(\Omega)$ ensures that the corresponding rates are non-negative. The collective transition operators satisfy
\begin{equation}
    \Pi_N B_{\alpha,\pm}(\Omega)\Pi_N
    =\pm B_{\alpha,\pm}(\Omega).
\end{equation}
The spatial symmetry of the reservoir channels thus determines whether they preserve or exchange the many-body sector populations, while their dissipative strengths determine the associated transition intensities. Suppression of the odd channels produces slow population exchange when the remaining degrees of freedom relax on shorter timescales.

For equally spaced sites, the spatial structure of the leading weak reservoir channel follows from the small-separation expansion of the correlation matrix. At a given transition frequency, consider a smooth, even kernel
\begin{equation*}
    C_{ij}=K(d|i-j|),\qquad
    K(s)=1-a_2s^2+O(s^4),\quad a_2>0,
\end{equation*}
where $d$ is the adjacent-site separation in units of the relevant correlation length. At perfect collectivity ($d=0$), $C=\mathbf1\mathbf1^T$ has a single bright mode with eigenvalue $N$, while the remaining $N-1$ modes form a degenerate dark subspace; finite separation lifts this degeneracy and allows the reservoir to distinguish combinations that are dark in the collective limit.

Introducing the centered coordinates $x_i=i-(N+1)/2$ and the projector $Q_\perp=I-\mathbf1\mathbf1^T/N$ onto the dark subspace, the identity $(i-j)^2=x_i^2+x_j^2-2x_ix_j$ gives
\begin{equation*}
    Q_\perp C Q_\perp=2a_2d^2xx^T+O(d^4),
    \qquad x=(x_1,\ldots,x_N)^T.
\end{equation*}
The quadratic correction has rank one and selects the reflection-odd profile $x/\|x\|$. Using $\sum_i x_i^2=N(N^2-1)/12$, the corresponding eigenvalue is
\begin{equation}
    \lambda_{\rm odd}=
    \frac{a_2N(N^2-1)}{6}\,d^2+O(d^4)
    \qquad (N\text{ fixed}),
    \label{eq:oddweight_N}
\end{equation}
while all other dark eigenvalues enter at higher order in this fixed-$N$ expansion. Thus, for smooth even kernels with nonzero quadratic curvature, the leading dissipative channel emerging from the dark subspace is reflection odd.

For the sinc kernel used in the thermal example below, $a_2=\Omega^2/6$; for a cosine kernel, $a_2=k^2/2$. Both select the same leading odd profile, although kernels with a different leading small-distance dependence may produce different scaling laws. The expansion is controlled by the total extent $X=(N-1)d$ relative to the bath correlation length rather than by $d$ alone; its remainder is not uniform in $N$. The perturbative derivation is given in Appendix~\ref{app:reflection}.

The spatial eigenvalue is not itself a Liouvillian decay rate. The odd jumps resolve many-body transitions with strengths set by their Bohr frequencies and by the populations on which they act. Let $\rho_\pm$ be the unique normalized conditional stationary states of the parity-preserving generator, and suppose all other modes, including intersector coherences, relax more rapidly. For physical odd jumps $C_{o,\nu}$ that include their thermal and spatial rate factors, the leading transition rates are
\begin{equation}
    \begin{aligned}
        k_{+\to-}&=\sum_{\nu\in\mathrm{odd}}
        \Tr(C_{o,\nu}^\dagger C_{o,\nu}\rho_+),\\
        k_{-\to+}&=\sum_{\nu\in\mathrm{odd}}
        \Tr(C_{o,\nu}^\dagger C_{o,\nu}\rho_-).
    \end{aligned}
    \label{eq:transition_rates}
\end{equation}
These are the total intensities for a jump that leaves one equilibrated sector and enters the other. After a jump, fast parity-preserving dynamics restore the conditional distribution. The resulting population exchange is Eq.~\eqref{eq:rate_matrix}, with rate $\gamma_{\rm inter}=k_{+\to-}+k_{-\to+}$ and stationary parity $t_{\rm eff}=(k_{-\to+}-k_{+\to-})/\gamma_{\rm inter}$. The projection is derived in Appendix~\ref{app:projection}.

The validity of the effective population dynamics is controlled by the strength of parity-changing dissipation relative to relaxation under the preserving generator. Writing $\mathcal{L}=\mathcal{L}_0+\delta\mathcal{L}$, we introduce the projection onto the stationary manifold of $\mathcal{L}_0$,
\begin{equation}
    \mathcal{M} X=\rho_+\Tr(P_+X)+\rho_-\Tr(P_-X),
    \label{eq:projection_operator}
\end{equation}
and define
\begin{equation}
    \mathcal{Q}=\mathcal{I}-\mathcal{M},\qquad
    \mathcal{S}=\mathcal{Q}
    (\mathcal{Q}\mathcal{L}_0\mathcal{Q})^{-1}\mathcal{Q},
    \label{eq:resolvent}
\end{equation}
where the inverse is restricted to the complementary subspace. The reduced resolvent $\mathcal{S}$ characterizes the response of the complementary modes to the parity-changing perturbation.

Assume that the stationary manifold of $\mathcal{L}_0$ is two dimensional, all complementary modes decay, and the leading intersector transfer coefficient is nonzero. For a fixed finite system, the perturbative parameter is $\eta=\|\delta\mathcal{L}\|\|\mathcal{S}\|$. When $\eta\ll1$, the stationary degeneracy is lifted, leaving one stationary mode and an isolated slow mode with decay rate
\begin{equation}
    \gamma_s=\gamma_{\rm inter}
    +O\!\left(\|\delta\mathcal{L}\|^2\|\mathcal{S}\|\right).
    \label{eq:slow_rate_proposition}
\end{equation}
Normalizing the slow left eigenoperator through $\Tr[L_s(\rho_+-\rho_-)]=1$, perturbation theory gives
\begin{equation}
    \begin{aligned}
        q_{\rm ss}&=t_{\rm eff}+O(\eta),\\
        L_s&=\tfrac12(\Pi_N-q_{\rm ss}I)+O(\eta),\\
        \Tr(L_s\rho_0)&=\tfrac12(q_0-q_{\rm ss})+O(\eta),
    \end{aligned}
    \label{eq:perturbative_corrections}
\end{equation}
where $q_0=\Tr(\Pi_N\rho_0)$. The remainder constants depend on the unperturbed generator and the chosen compatible operator norm. Stationary-parity matching therefore removes the leading contribution to the slow amplitude, leaving a residual of order $\eta$.

For increasing array sizes, the persistence of this population description depends on the scaling of both the parity-changing perturbation and the reduced resolvent. In addition to $\eta_N\ll1$, relative accuracy of the projected decay rate requires
\begin{equation*}
    \frac{\|\delta\mathcal{L}_N\|^2\|\mathcal{S}_N\|}
    {k_{+\to-}^{(N)}+k_{-\to+}^{(N)}}\ll1.
\end{equation*}
The large-array behavior is thus determined jointly by the spatial suppression of the odd reservoir channels and the relaxation of complementary many-body modes. The scaling of the reservoir eigenvalues alone does not establish spectral separation, and additional slow populations or coherences can defeat a single-coordinate preparation even when the odd-channel weight is small.

Parity matching nevertheless leaves considerable freedom in the initial state. In a common eigenbasis of reflection and a reflection-symmetric Hamiltonian, an energy-diagonal preparation $\rho_0=\sum_{r=1}^D p_r|r\rangle\langle r|$ has the target parity when
\begin{equation}
 \sum_r p_r=1,\qquad
 \sum_r\pi_rp_r=q_{\rm ss},\qquad p_r\ge0,
 \label{eq:preparation_hyperplane}
\end{equation}
with $\pi_r=\pm1$. If both sectors are populated and $|q_{\rm ss}|<1$, the interior matching family has dimension $D-2$. Populations can therefore be rearranged at fixed parity to change the initial energy or free energy, as in the Davies example below.

For product preparations, the mirror-pair swap identity gives the useful restriction
\begin{equation}
 \Tr(\Pi_N\rho_1\otimes\cdots\otimes\rho_N)
 =\prod_{j=1}^{\lfloor N/2\rfloor}
 \Tr\!\left(\rho_j\rho_{N+1-j}\right).
 \label{eq:product_parity}
\end{equation}
In particular, identical local states give $[\Tr(\rho_1^2)]^{\lfloor N/2\rfloor}$. Every factor is nonnegative, so product states and their convex mixtures cannot reach a negative target parity; an antisymmetric state on one mirror pair provides a negative-parity seed without requiring genuine multipartite entanglement. The product formula also gives the stationary parity of a homogeneous noninteracting product Gibbs state, whereas an interacting Gibbs state generally requires its full correlations to be included. The accessibility of a parity target and its usefulness for relaxation are thus separate properties. The preparation-space dimension and the mirror-pair swap identity are derived in Appendix~\ref{app:reflection}.

\section{Thermodynamic Mpemba reversal in an interacting four-spin Davies model}\label{sec:fourspin}\label{sec:thermo}

To examine parity-controlled relaxation under genuine thermal detailed balance, consider an interacting four-spin chain whose transitions are resolved by a common thermal reservoir. Reflection exchanges sites $1\leftrightarrow4$ and $2\leftrightarrow3$, with $\Pi=S_{14}S_{23}$, where $S_{ij}$ swaps spins $i$ and $j$. The Hamiltonian is
\begin{equation}
    \begin{aligned}
        H={}&\sum_{j=1}^{N}\omega_j n_j
        +J\sum_{j=1}^{N-1}(\sigma_j^+\sigma_{j+1}^-+\sigma_{j+1}^+\sigma_j^-),\\
        &\omega_j=\omega_{N+1-j},
    \end{aligned}
    \label{eq:four_spin_hamiltonian}
\end{equation}
where $n_j=\sigma_j^+\sigma_j^-$. We take $N=4$, $J=0.14$, and $\omega_j=1+0.12x_j^2/x_{\max}^2$, with $x_j=j-(N+1)/2$ and $x_{\max}=\max_j|x_j|$. The symmetric variation of the site frequencies lifts some transition-frequency degeneracies while preserving $[H,\Pi]=0$. All energies and inverse temperatures are expressed relative to the reference frequency.

Each spin couples locally to the reservoir through $\sigma_i^x=\sigma_i^++\sigma_i^-$. In the presence of exchange interactions, a local excitation or de-excitation generally connects different many-body eigenstates, so the energy exchanged with the reservoir is determined by the interacting spectrum rather than by the bare transition frequencies.

The Davies weak-coupling construction~\cite{Davies1974,BreuerPetruccione} resolves the local coupling operators into components associated with the Bohr frequencies of the full Hamiltonian. Writing $H=\sum_\epsilon\epsilon\Pi_\epsilon$, the component that releases energy $\Omega>0$ into the reservoir is
\begin{equation}
    A_i(\Omega)=
    \sum_{\epsilon'-\epsilon=\Omega}
    \Pi_\epsilon\sigma_i^x\Pi_{\epsilon'},
    \label{eq:bohr_component}
\end{equation}
and $A_i^\dagger(\Omega)$ describes the reverse absorption process.

Transitions at the same Bohr frequency interfere through the common reservoir, with spatial correlations
\begin{equation}
    C_{ij}(\Omega)=\operatorname{sinc}[\Omega d|i-j|],
    \qquad
    \operatorname{sinc}x=\frac{\sin x}{x},
    \label{eq:spatial_correlation}
\end{equation}
depending on both the spatial separation and the energy exchanged. Diagonalizing $C(\Omega)$ identifies independent collective channels with profiles $u_\alpha(\Omega)$ and nonnegative weights $\lambda_\alpha(\Omega)$; the corresponding transition operators are $B_\alpha(\Omega)=\sum_i u_{\alpha i}(\Omega)A_i(\Omega)$.

The resulting Liouvillian is
\begin{equation}
    \begin{aligned}
        \mathcal L_\beta\rho={}&-i[H,\rho]\\
        &+\sum_{\Omega>0,\alpha}\lambda_\alpha(\Omega)
        \Bigl[\gamma_\downarrow(\Omega)\D[B_\alpha(\Omega)]\rho\\
        &\hspace{5em}+\gamma_\uparrow(\Omega)\D[B_\alpha^\dagger(\Omega)]\rho\Bigr],
    \end{aligned}
    \label{eq:davies_liouvillian}
\end{equation}
with $\gamma_\downarrow(\Omega)=\Omega/(1-e^{-\beta\Omega})$ and $\gamma_\uparrow(\Omega)=e^{-\beta\Omega}\gamma_\downarrow(\Omega)$. Their ratio satisfies detailed balance at every Bohr frequency, so the interacting Gibbs state $\rho_\beta=e^{-\beta H}/Z$ is stationary. The spatial correlations thus modify the collective relaxation channels and their timescales without altering the Gibbs state. The transition-resolved jump operators are listed in Appendix~\ref{app:fourspin}.

Since $C(\Omega)$ is invariant under spatial reflection, its collective jumps have definite reflection parity at every Bohr frequency. At $d=0$ only the symmetric spatial channel is bright; finite spacing opens a weak reflection-odd channel that transfers population between the many-body sectors. Whether this transfer is the slowest process also depends on exchange-induced mixing within each sector. In the exactly collective four-spin model without exchange, four stationary modes remain; at $J=0.14$ there are only the two sector-conditioned stationary modes. Weak spatial leakage then selects a unique Gibbs state and leaves an isolated parity-population decay. At the representative point $d\simeq0.025$ and
$\beta\simeq2.67$, the next relaxation mode decays about seventy times faster, with the separation and parity alignment increasing toward collectivity (Table~\ref{tab:davies_spectral_separation}).

A reflection-symmetric $ZZ$ interaction would preserve the jump classification but alter the interacting transition frequencies and intra-sector mixing; the spectral separation quoted here pertains to the specified XX chain. With the parity-population mode isolated, shifting occupation between opposite-parity interacting eigenstates can suppress its late-time amplitude even when the initial energy and free energy increase.

For this interacting Gibbs state, the nonequilibrium free-energy excess is
\begin{equation}
 F_{\rm neq}(\rho)-F_{\rm eq}=\beta^{-1}D(\rho\Vert\rho_\beta),
 \label{eq:Fneq}
\end{equation}
where $D(\rho\Vert\sigma)=\Tr[\rho(\ln\rho-\ln\sigma)]$. For $[H,\Pi]=0$, the relative entropy has the exact decomposition
\begin{align}
 D(\rho\Vert\rho_\beta)={}&D(\rho\Vert\Delta_\Pi\rho)
 +D_{\rm KL}(p_\pm\Vert w_\pm)\notag\\
 &+\sum_{s=\pm}p_sD(\rho_s\Vert\tau_s),
 \label{eq:parity_entropy_decomposition}
\end{align}
with $\Delta_\Pi\rho=\sum_sP_s\rho P_s$, actual and Gibbs sector weights $p_s=\Tr(P_s\rho)$ and $w_s=\Tr(P_s\rho_\beta)$, and conditional states $\rho_s=P_s\rho P_s/p_s$ and $\tau_s=P_s\rho_\beta P_s/w_s$ for nonzero sector weights. The three nonnegative terms separate reflection asymmetry from the athermality carried by sector populations and by the conditional states, connecting the decomposition to the resource-theoretical description of Mpemba relaxation~\cite{Summer2026}. Matching stationary parity sets the middle term to zero initially, while allowing the others to relax. Reversal of the free-energy ordering defines the thermodynamic Mpemba criterion considered here~\cite{Moroder2024,CaldasPires2026}; thermomajorization gives a stronger ordering criterion for energy-diagonal thermal relaxation~\cite{VuHayakawa2025}.

To use this freedom, consider an exchange of populations between energy eigenstates of opposite parity. The three lowest levels satisfy $E_0<E_1<E_2$ and have parities $+1,-1,+1$. Both preparations are full rank and diagonal in this interacting energy basis. The reference places an excess population $y$ on the even ground level $E_0$; the parity-matched state instead places the same excess on the odd level $E_1$, leaving the other occupations unchanged. The density matrices are therefore isospectral and have equal initial entropy. The exchange lowers the parity expectation by $2y$ but raises the free energy by
\begin{equation}
    F_{\rm neq}(\rho_{\rm match})-F_{\rm neq}(\rho_{\rm ref})
    =y(E_1-E_0)>0.
    \label{eq:free_energy_cost}
\end{equation}
Choosing $y$ to match $\Tr(\Pi\rho_{\rm match})$ with $\Tr(\Pi\rho_\beta)$ strongly suppresses the slow sector-population tail. The full population construction is given in Appendix~\ref{app:thermodynamic}.

\begin{figure}[t]
 \centering
 \includegraphics[width=0.95\textwidth]{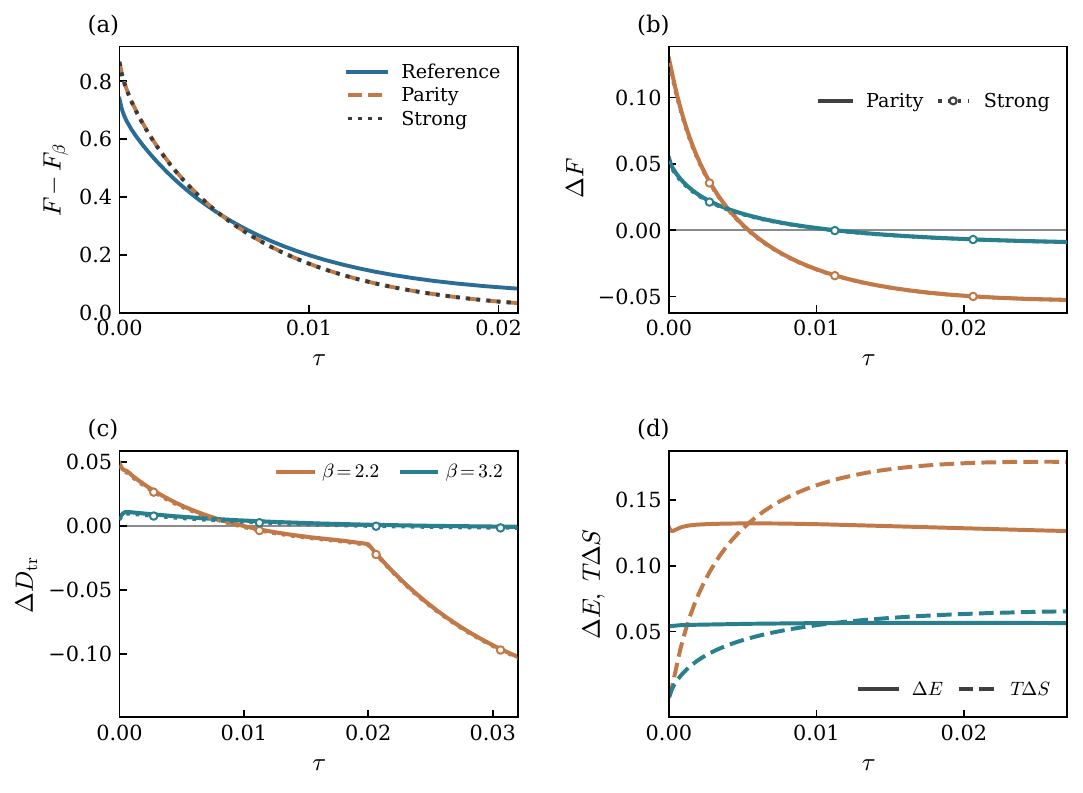}
 \caption{Thermodynamic Mpemba reversal from population redistribution. Four-spin Davies dynamics with $J=0.14$ and $d=0.025$. The full-rank, energy-diagonal reference and parity-matched preparations are isospectral; the exact slow-mode-cancelled preparation is their non-isospectral interpolation. (a) Excess free energy $F-F_\beta$ at $\beta=2.2$. (b) Signed free-energy differences $\Delta F_X=F_{\rm neq}[\rho_X(t)]-F_{\rm neq}[\rho_{\rm ref}(t)]$ for parity matching ($X=\mathrm{match}$) and exact cancellation ($X=*$), at $\beta=2.2$ and $3.2$. (c) Corresponding trace-distance differences $\Delta D_X=D_{\rm tr}[\rho_X(t),\rho_\beta]-D_{\rm tr}[\rho_{\rm ref}(t),\rho_\beta]$. Zero crossing indicates reversal of the initial ordering. (d) Energy and entropy contributions $\Delta F_{\rm match}=\Delta E-T\Delta S$. The shared color key identifies the inverse temperature in (b)--(d); solid lines denote parity matching and open symbols the exact-cancellation benchmark in (b),(c). Each temperature has its own Gibbs state, preparation populations, and slow-rate time unit $\tau=\gamma_s(\beta)t$. See Appendix~\ref{app:thermodynamic}.}
 \label{fig:thermo}
\end{figure}

The higher-free-energy preparation nevertheless overtakes the reference [Fig.~\ref{fig:thermo}(a),(b)]. Its excess energy remains positive relative to the reference during the displayed relaxation, but the redistribution of its populations produces a larger entropy gain, so that $T\Delta S$ eventually exceeds $\Delta E$ [Fig.~\ref{fig:thermo}(d)]. This reversal requires no energy coherence: the energy-diagonal states evolve within the Davies population dynamics. At both $\beta=2.2$ and $3.2$, the free-energy difference changes sign; the trace-distance difference also crosses, but generally at another time because the two distances weight departures from the Gibbs populations differently [Fig.~\ref{fig:thermo}(b),(c)].

To resolve the residual departure from exact slow-mode cancellation, we compare this parity-matched preparation with $\rho_*=(1-\lambda_*)\rho_{\rm ref}+\lambda_*\rho_{\rm match}$, where $\lambda_*$ removes the projection onto the exact left slow eigenoperator. The interpolated state remains full rank and energy diagonal, but is not isospectral with the endpoints. Its relaxation is close to that of the parity-matched state in free energy, while differences in their trace-distance crossings reveal the influence of faster modes. Exact removal of the asymptotic tail need not minimize a finite-time distance.

The sector-population bottleneck also governs energy transport when the
stationary state carries a heat current rather than obeying Gibbs equilibrium.
Coupling the four-spin system to two reflection-symmetric reservoirs at
$\beta_h=1$ and $\beta_c=4$ permits energy exchange within either parity
sector while weak odd channels slowly redistribute their populations. In the
collective limit, the conditional hot-bath currents are about $0.90$ and
$0.46$ in the model's dimensionless units; an arbitrarily small nonzero
separation selects a stationary mixture carrying about $0.78$. The relaxation
of this current retains the parity-transfer timescale even though the
stationary flow remains finite. For the same finite-separation generator at
$d=0.025$, the parity-matched and an initially closer isospectral reference
have absolute current departures of approximately $4\times10^{-4}$ and
$0.10$, respectively, at $\gamma_s t=0.1$. At exactly $d=0$, the sectors
do not exchange population and the stationary current retains the initial
sector weights. The collective and long-time limits therefore do not commute
(Appendix~\ref{app:two_bath_extension}).

\section{Parity control in a driven nonequilibrium steady state}
\label{sec:noneq}

The control of slow population relaxation through parity is
not restricted to thermal reservoirs. In a driven dissipative
system, the reservoir can modify both the relaxation spectrum
and the stationary state, providing an additional means of
controlling the relative relaxation of fixed initial
preparations. Here we explore this possibility using
two-photon stabilization and weak single-photon loss.
Related nonequilibrium Mpemba phenomena have been studied
in multireservoir systems~\cite{NavaEgger2024,WangWang2024}.

We consider a nonlinear bosonic dimer with Hamiltonian
\begin{equation}
    H_{\rm B}=-J(a_1^\dagger a_2+a_2^\dagger a_1)
    +\frac{U}{2}\sum_{j=1}^2 m_j(m_j-1),
    \label{eq:bosonH}
\end{equation}
where $m_j=a_j^\dagger a_j$ is the occupation of mode $j$,
$J$ is the hopping strength, and $U$ characterizes the
local Kerr nonlinearity. Each mode is subject to
two-photon stabilization, as realized in superconducting
circuits~\cite{Leghtas2015}, and single-photon loss,
described by the jump operators
\begin{equation}
    L_{2,j}=a_j^2-\alpha^2,\qquad
    L_{1,j}=\sqrt{\kappa_1}\,a_j.
    \label{eq:bosonjumps}
\end{equation}
The two-photon dissipation rate sets the time unit,
$\alpha$ is the real stabilization amplitude, and
$\kappa_1$ is the single-photon loss rate.

The relevant symmetry is the total photon-number parity
$P=(-1)^{m_1+m_2}$. Hopping redistributes photons between
the two modes without changing their total number, while
two-photon processes change it by an even integer.
Both mechanisms therefore preserve the parity-sector
populations. Single-photon loss instead connects states
of opposite parity, allowing population exchange between
the sectors. When this exchange is slower than the
remaining relaxation processes, the stationary parity
$q_{\rm ss}=\Tr(P\rho_{\rm ss})$ provides the leading
preparation target.

The shift $\alpha^2$ in the two-photon jump introduces
coherent two-photon pumping alongside pair dissipation,
allowing the stationary state to sustain nonzero pair
coherences $\langle a_j^2\rangle_{\rm ss}$. The resulting
stationary state $\rho_{\rm ss}(\alpha)$ is selected by
the driven dissipative dynamics, with both its populations
and coherences depending on $\alpha$. The convergence of
the stationary parity and slow spectral quantities with
the local Fock-space cutoff is reported in
Table~\ref{tab:appEcutoff} of Appendix~\ref{app:ness}.

This dependence allows us to investigate reservoir control of relaxation while keeping the initial preparations fixed. We consider the states
\begin{equation}
    \begin{aligned}
        \rho_A(0)&=\tfrac12
        \bigl(|00\rangle\langle00|+|10\rangle\langle10|\bigr),\\
        \rho_B(0)&=0.9|00\rangle\langle00|
        +0.1|10\rangle\langle10|,
    \end{aligned}
    \label{eq:ness_fixed_pair}
\end{equation}
which differ only in their initial odd-parity populations, $p_A=0.50$ and $p_B=0.10$. Both belong to the preparation family
\begin{equation}
    \rho(p)=(1-p)|00\rangle\langle00|
    +p|10\rangle\langle10|.
    \label{eq:preparation_family}
\end{equation}
Within this family, the amplitude of an isolated real slow mode is an affine function of $p$ and can be written as $c_s(p,\alpha)=\mathcal{A}(\alpha)[p-p_*(\alpha)]$, where $p_*(\alpha)$ is the odd-parity population that cancels the slow-mode amplitude. Changing $\alpha$ shifts this cancellation point relative to the two fixed preparations. State $A$ has the smaller absolute slow-mode amplitude when $|p_A-p_*(\alpha)|<|p_B-p_*(\alpha)|$, or equivalently, $p_*(\alpha)>0.30$.

For a reversal driven by the asymptotic slow-mode ordering,
the preparation with the smaller slow-mode amplitude is
chosen initially farther from stationarity. Defining the trace distance
$D_{\rm tr}[\rho,\rho_{\rm ss}]
=\frac12\|\rho-\rho_{\rm ss}\|_1$,
opposite initial and asymptotic distance orderings
guarantee a crossing when the isolated slow mode governs
late-time relaxation.

For $J=0.5$, $U=0.1$, and $\kappa_1=0.004$, the sampled
drive dependence identifies an approximate crossing
domain between $\alpha\simeq0.72$ and $\alpha\simeq0.81$.
At $\alpha=0.75$, state $A$ is initially farther from
stationarity but approaches the stationary state faster
than $B$. Immediately below this interval, $A$ retains
the larger slow-mode amplitude, whereas immediately
above it, $A$ is already initially closer to stationarity.
The lower and upper boundaries of the crossing domain
thus originate from distinct physical conditions:
the ordering of the slow-mode amplitudes and the ordering
of the initial distances, respectively. The corresponding
relaxation trajectories and their drive dependence are
shown in Fig.~\ref{fig:ness_drive} of
Appendix~\ref{app:ness}.

The role of stationary coherence can be isolated by
removing the coherences between different total-photon-number
sectors of $\rho_{\rm ss}$ while retaining its Fock
populations and parity expectation. At $\alpha=0.75$,
this operation reverses the initial trace-distance ordering
of $A$ and $B$, showing that stationary coherence contributes
to the Mpemba condition independently of the parity
populations. The dephased state serves only as a reference
for this distance comparison; both physical trajectories
evolve toward the original coherent stationary state.
The drive therefore controls the crossing through two
complementary mechanisms: it shifts the slow-mode
cancellation point and changes the stationary coherences
that contribute to the initial distance ordering.

The hopping interaction also determines whether parity
provides a sufficient description of late-time relaxation.
At $J=0$, the Liouvillian supports coherences between
opposite parity sectors that decay more slowly than
the parity-population imbalance. These modes are not
excited by the preparations in
Eq.~\eqref{eq:ness_fixed_pair}, which are diagonal in
photon-number parity, but can be excited by a coherent
superposition of $|00\rangle$ and $|10\rangle$.
Such a superposition and the corresponding incoherent
mixture exhibit identical parity trajectories despite
having markedly different full-state relaxation dynamics.
At finite hopping, the spectral separation is restored
for the interacting dimer considered here
(Appendix~\ref{app:ness}).

These results identify two complementary roles of coherent
dynamics in nonequilibrium relaxation control. Stationary
pair coherence influences the initial distance ordering,
while hopping controls the competition between population
and coherence relaxation modes. The effectiveness of
parity-based preparation is consequently determined by
both the Liouvillian spectrum and the overlap of the
initial states with its slow modes.

\section{Parity-signal calibration in waveguide circuit QED}
\label{sec:measuredcalibration}

\subsection{Dynamical calibration from parity signals}

Stationary-parity matching provides the leading preparation target when parity-changing dissipation is weak. At finite leakage, however, the slow left eigenoperator generally deviates from centered parity, shifting the exact cancellation point. The time required to reach a prescribed accuracy motivates preparation strategies that account for several relaxation modes and finite experimental time windows~\cite{BeatoTeza2026}. Here the correction to the preparation probability is inferred from time-resolved parity signals, which resolve the remaining slow contribution without reconstructing the left Liouvillian eigenoperator.

Consider two accessible preparations $\rho_+$ and $\rho_-$ with opposite definite parity, $\Tr(\Pi\rho_\pm)=\pm1$, evolving under the same generator toward $\rho_{\rm ss}$. Their time-dependent parity expectations are
\begin{equation}
    y_\pm(t)=\Tr\!\left[\Pi e^{t\mathcal L}\rho_\pm\right].
    \label{eq:parity_signals}
\end{equation}
By linearity of the dynamics, the incoherent mixture $\rho(p)=p\rho_++(1-p)\rho_-$ produces the parity signal
\begin{equation}
    y_p(t)=p y_+(t)+(1-p)y_-(t).
    \label{eq:parity_mixture}
\end{equation}
Once the faster modes have sufficiently decayed, the departure $y_p(t)-q_{\rm ss}$ is proportional to the amplitude of the remaining slow mode, provided that this mode contributes to the parity signal. The mixture that reaches the stationary parity at the measurement time $t$ is therefore determined by
\begin{equation}
    p_{\rm cal}(t)=
    \frac{q_{\rm ss}-y_-(t)}{y_+(t)-y_-(t)},
    \qquad q_{\rm cal}(t)=2p_{\rm cal}(t)-1,
    \label{eq:circuit_calibration}
\end{equation}
where $q_{\rm ss}=\Tr(\Pi\rho_{\rm ss})$. The calibration defines a physical mixture whenever the denominator is nonzero and $0\leq p_{\rm cal}\leq1$. As the faster contributions decay, $p_{\rm cal}(t)$ approaches the exact slow-mode cancellation probability when the two endpoint amplitudes of the visible slow mode differ and the cancellation probability lies within the physical mixture family. At finite times, the condition $y_p(t)=q_{\rm ss}$ cancels the measured parity departure, which may still contain contributions from faster modes.

The relation between the calibrated probability and the initial parity follows from the opposite unit parities of the endpoints. More generally, for preparations with parity expectations $q_+$ and $q_-$, the calibrated initial parity is $p_{\rm cal}q_++(1-p_{\rm cal})q_-$.

A second calibration procedure avoids an independent measurement of the stationary parity by comparing the endpoint signals at two different times. Defining $\Delta y_\pm=y_\pm(t_2)-y_\pm(t_1)$, the condition $y_p(t_2)=y_p(t_1)$ gives
\begin{equation}
    p_{\rm 2t}=
    \frac{\Delta y_-}{\Delta y_--\Delta y_+}.
    \label{eq:two_time_calibration}
\end{equation}
In the regime dominated by a single real decaying mode, a vanishing difference between the two measurements identifies the preparation that cancels its amplitude, provided that the endpoint slow amplitudes differ, the mode is visible in parity, and the inferred probability lies in $[0,1]$.

The choice of measurement time involves a competition between residual contributions from faster modes and statistical uncertainty: early measurements retain faster transients, whereas late measurements lose the contrast between the endpoint signals. Both procedures rely on parity measurements on the endpoint states rather than reconstruction of a left Liouvillian eigenoperator. They apply to other sector populations when the chosen observable resolves the dominant slow mode, but independent long-lived coherences invisible to that observable remain outside their control. For the four-qutrit waveguide below, the calibrated preparation relaxes faster in both full-state trace distance and the accessible excitation signal; finite-shot parity statistics determine when that additional reduction can be reliably achieved.

\subsection{Four-qutrit waveguide realization and relaxation}
\label{sec:circuit}

A bidirectional microwave waveguide provides a physical setting in which collective dissipation, state preparation, and parity measurements can be combined to control slow relaxation. We consider four flux-tunable transmons arranged symmetrically about the waveguide center. The propagation phase determines their collective radiative couplings~\cite{Blais2021,Sheremet2023}, while coherent exchange and local dissipation determine the resulting many-body relaxation spectrum. Collective dark states and the control of common and local reservoir couplings have been demonstrated in superconducting waveguide circuits~\cite{Zanner2022,Sharafiev2025}. Mpemba-based calibration has also been realized in neutral-atom quantum processors~\cite{Campaioli2026Calibration}.

For transmons at positions $x_i$ and guided wave number $k=2\pi/\lambda_g$, the spatial decay matrix is
\begin{equation}
    \Gamma_{ij}=\gamma_{\rm wg}\cos[k(x_i-x_j)],
    \label{eq:waveguideC}
\end{equation}
where $\gamma_{\rm wg}$ is the single-transmon radiative decay rate into the waveguide. Taking the array center as the coordinate origin, the vectors $c_i=\cos(kx_i)$ and $s_i=\sin(kx_i)$ are respectively even and odd under reflection, so
\[
    \Gamma=\gamma_{\rm wg}
    \left(
    \boldsymbol{c}\boldsymbol{c}^{\mathsf T}
    +\boldsymbol{s}\boldsymbol{s}^{\mathsf T}
    \right).
\]
In the ideal single-frequency description, the waveguide supports at most two nonzero spatial decay eigenvalues, associated with the even and odd collective channels. At small separation, the even channel remains bright, while the odd-channel weight grows quadratically with the propagation phase, as derived in Sec.~\ref{sec:generalN}.

For adjacent spacing $d=0.60\,\mathrm{mm}$, effective guided wavelength $\lambda_g=96.2\,\mathrm{mm}$, and $\gamma_{\rm wg}/2\pi=14\,\mathrm{MHz}$, the corresponding eigenvalues are $\lambda_e/2\pi\simeq55.89\,\mathrm{MHz}$ and $\lambda_o/2\pi\simeq0.107\,\mathrm{MHz}$. The reflection-odd channel thus carries approximately $0.19\%$ of the bright-channel weight. The extent to which this spatial suppression produces slow population relaxation depends on the coherent and dissipative dynamics of the interacting transmons.

The dynamical model retains the three lowest levels of each transmon and includes anharmonicity, nearest-neighbor exchange, waveguide-mediated coherent coupling, thermal collective excitation and decay, intrinsic loss, and dephasing. At the nominal operating point, the transition frequency is $7.25\,\mathrm{GHz}$, with $J/2\pi=12\,\mathrm{MHz}$, mirror-symmetric detunings $\pm\Delta/2\pi=\pm3.5\,\mathrm{MHz}$, and local dephasing $\gamma_\phi/2\pi=20\,\mathrm{kHz}$. The guided wavelength at this frequency corresponds to an effective phase velocity of about $2.33c$ (with $c$ the vacuum speed of light), consistent with a dispersive waveguide rather than a nondispersive transmission line. The reservoir temperature corresponds to $\beta\hbar\omega\simeq2.67$ and a thermal occupation $\bar n\simeq0.075$. The complete master equation, device parameters, and transition-frequency dependence are given in Appendix~\ref{app:circuit}.

The preparation family consists of the outer-pair Bell states
\begin{equation}
    |B_\pm\rangle=
    \frac{|1000\rangle\pm|0001\rangle}{\sqrt2},
    \label{eq:bell_states}
\end{equation}
and their incoherent mixtures $\rho(p)=p\rho_++(1-p)\rho_-$, where $\rho_\pm=|B_\pm\rangle\langle B_\pm|$. These endpoints have opposite reflection parity under $\Pi=S_{14}S_{23}$, so their mixing probability determines the initial sector imbalance through $\Tr[\Pi\rho(p)]=2p-1$. Every preparation in this family has one initial excitation and evolves under the same Liouvillian.

The stationary state and the Bell-mixture preparations belong to the same invariant zero-excitation-difference block of the Liouvillian. Within this block, the slow left eigenoperator has an overlap of $0.9942$ with centered reflection parity, and the next decay rate is approximately five times larger than the slow rate. The stationary reflection expectation is $q_{\rm ss}\simeq0.788$, corresponding to the preparation probability $p_{\rm ss}\simeq0.894$. Exact cancellation of the slow mode instead occurs at $q_{\rm opt}\simeq0.835$, or $p_{\rm opt}\simeq0.918$. Stationary-parity matching leaves only $2.60\%$ of the larger Bell-endpoint slow amplitude. The remaining amplitude can be further suppressed through the dynamical calibration of Eq.~\eqref{eq:circuit_calibration}.

\begin{figure}[t]
    \centering
    \includegraphics[width=0.55\textwidth]{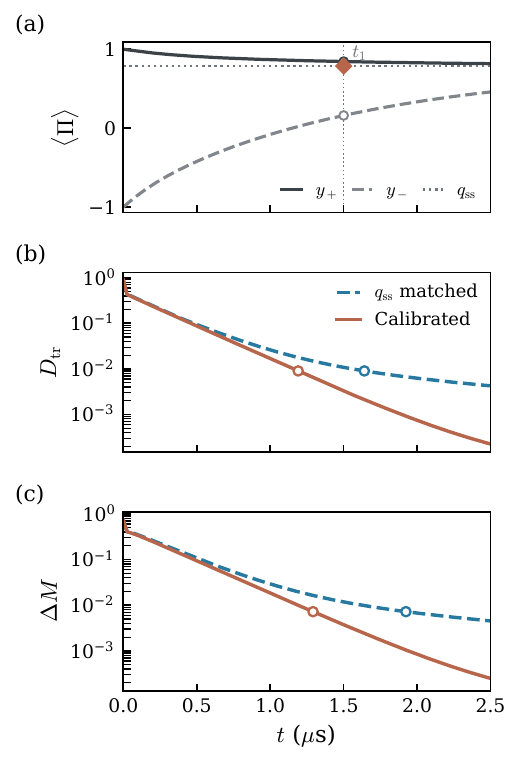}
    \caption{Parity calibration and its observable consequence in a four-qutrit waveguide.
    (a) Calculated parity signals $y_\pm(t)$ of the Bell endpoints and stationary parity $q_{\rm ss}$.
    The filled diamond marks the calibrated mixture at $t_1=1.5\,\mu\mathrm{s}$, where
    $y_{\rm cal}(t_1)=q_{\rm ss}$, yielding the initial parity $q_{\rm cal}\simeq0.834$.
    (b) Full-state trace distance $D_{\rm tr}[\rho(t),\rho_{\rm ss}]$.
    (c) Excess excitation $\Delta M(t)=\langle M(t)\rangle-\langle M\rangle_{\rm ss}$,
    accessible through local qutrit population measurements.
    Panels (b) and (c) compare stationary-parity matching and dynamical calibration under the same generator.
    Open circles indicate the final passage below $1\%$ of the respective initial departure.
    Calibration reduces the settling times from $1.64$ to $1.19\,\mu\mathrm{s}$ in (b)
    and from $1.92$ to $1.29\,\mu\mathrm{s}$ in (c).
    Parameters are given in Appendix~\ref{app:circuit}.}
    \label{fig:circuit}
\end{figure}

The endpoint parity signals in Fig.~\ref{fig:circuit}(a) yield $q_{\rm cal}\simeq0.834$ at $t_1=1.5\,\mu\mathrm{s}$, in close agreement with the exact cancellation target $q_{\rm opt}\simeq0.835$. The calibration advantage is also visible in the relaxation of the total excitation number $M=\sum_j a_j^\dagger a_j$. Since the slow right eigenoperator has a nonzero excitation moment, suppressing its initial amplitude reduces the late-time departures in both trace distance [Fig.~\ref{fig:circuit}(b)] and excess excitation [Fig.~\ref{fig:circuit}(c)]. More generally, an observable resolves a relaxation mode only when it has nonzero overlap with the corresponding right eigenoperator~\cite{Bagui2026}.

Calibration reduces the $1\%$ settling time from $1.64$ to $1.19\,\mu\mathrm{s}$ for the full-state trace distance and from $1.92$ to $1.29\,\mu\mathrm{s}$ for the excess excitation. The settling time is defined by the final passage below the prescribed threshold, so a transient crossing of the stationary value does not count as relaxation. For comparison, the excitation settling times of the odd and even Bell endpoints are $7.37$ and $3.65\,\mu\mathrm{s}$, respectively, under the same generator.

The stationary-parity and calibrated mixtures have essentially the same initial trace distance, $D_{\rm tr}(0)\simeq0.902$. Their different relaxation times therefore demonstrate the additional suppression of the slow mode achieved through calibration, complementing the Mpemba reversals established in the thermal and driven examples. While the full-state trace distance provides a numerical benchmark, the excitation signal offers an experimentally accessible measure of the relaxation advantage without requiring state tomography.

The Bell endpoints can be prepared within the $|g\rangle,|e\rangle$ subspace, with classical randomization determining their mixing probability. Measuring reflection parity during the subsequent evolution requires resolving the full qutrit structure. The reflection operator $\Pi=S_{14}S_{23}$ is a product of two qutrit SWAP operators, whose eigenstates include the symmetric and antisymmetric combinations of $|ab\rangle$ and $|ba\rangle$, with $a,b\in\{g,e,f\}$. A calibrated SWAP-eigenbasis measurement, or an equivalent ancilla-assisted measurement, on each mirror pair yields two binary outcomes. Their product in each experimental realization gives a measurement outcome of the global reflection parity. Averaging these products retains correlations between the two mirror pairs, which would be lost by multiplying their separately averaged SWAP expectations. The measurement must therefore include the $|f\rangle$ level whenever it becomes populated during relaxation.

For $N_{\rm sh}$ independent ideal parity measurements, the standard error of the estimated expectation is $\sqrt{(1-q^2)/N_{\rm sh}}$, which is approximately $0.02$ for $N_{\rm sh}=10^3$ near the nominal stationary parity. The complementary excitation signal is obtained from local level-resolved measurements,
\begin{equation}
    \langle M\rangle=
    \sum_j(P_{j,e}+2P_{j,f}).
    \label{eq:excitation_signal}
\end{equation}
Gate and assignment errors require additional measurement calibration~\cite{Krantz2019,Blais2021,Andersen2019,Bagui2026}. The finite-shot and preparation-tolerance estimates are given in Appendix~\ref{app:circuit}.

The statistical precision of the parity signals determines whether dynamical calibration improves upon stationary-parity matching. For ideal independent measurements of the stationary state and both Bell endpoints, calibration at $t_1=0.5\,\mu\mathrm{s}$ improves upon perfectly known stationary-parity matching in approximately $80\%$ of simulated trials with $10^3$ shots per setting. At $t_1=1\,\mu\mathrm{s}$ and $10^4$ shots per setting, this probability increases to approximately $99.5\%$, as shown in Fig.~\ref{fig:appF_finite_shots}(b).

The relaxation times reported above exclude preparation and calibration overhead. At $10^4$ shots per setting and $t_1=1\,\mu\mathrm{s}$, the two endpoint signals alone require at least $20\,\mathrm{ms}$ of sequential evolution. The median intrinsic gain of $0.434\,\mu\mathrm{s}$ per subsequent preparation therefore requires more than $4.6\times10^4$ uses of a stable calibration to amortize even this lower bound, before reset and readout overheads (Appendix~\ref{app:circuit}). The protocol establishes control of intrinsic relaxation; a net cycle-time advantage depends on measurement resources and calibration reuse.

\section{Large-array relaxation and the resources of parity preparation}\label{sec:array}

A Bell-mixture preparation controls one reflection-sector population, regardless of array size. Its ability to accelerate relaxation depends on two further properties: whether the other mirror pairs preserve a measurable parity contrast, and whether population and coherence modes within each sector decay faster than the inter-sector imbalance. These requirements can be separated through exact preparation and current identities, without identifying the full many-body slow spectrum.

\subsection{Parity contrast at finite excitation density}

For an even array of $N=2m$ sites, reflection is the product of the swaps of its $m$ mirror pairs, $\Pi_N=\prod_{\ell=1}^{m}S_\ell$. Prepare the controllable pair in a symmetric or antisymmetric single-excitation Bell state and independently prepare the remaining pairs in states $\tau_\ell$. The two endpoint parities are
\begin{equation}
 q_\pm=\pm C_N,\qquad
 C_N=\prod_{\ell=2}^{m}\operatorname{Tr}(S_\ell\tau_\ell).
 \label{eq:manybody_contrast}
\end{equation}
The identity holds at any excitation density. For independently prepared, identical local mixed states $\sigma$ on the background sites, $C_N=[\operatorname{Tr}(\sigma^2)]^{m-1}$, so the contrast decays exponentially with the number of pairs. This loss is caused by independent local mixing, not by finite excitation density itself: the reflection-even pair mixture $(1-h)|gg\rangle\langle gg|+h|ee\rangle\langle ee|$ has unit swap expectation for every $0<h<1$. Such a background preserves $C_N=1$ for any array size without requiring multipartite entanglement.

The quality of these pair preparations nevertheless matters. If each background pair independently occupies an odd-swap state with probability $e$, then $C_N=(1-2e)^{m-1}$; maintaining contrast bounded away from zero as $N$ grows in the small-error regime requires $e=O(N^{-1})$. The controllable Bell pair still needs only one mixture probability, but its usable contrast depends on preparing the other pairs. Near equal endpoint mixing, a projective global-parity measurement requires a number of shots proportional to $C_N^{-2}$ to estimate that probability at fixed precision. Pair-resolved measurements may change the readout cost, but do not remove the preparation requirement.

The preparation contrast and the visibility of a sector imbalance in local measurements are different quantities. In the collective limit of the spin-flip model with a product stationary state, the two stationary states conditioned on reflection parity remain perfectly distinguishable by a global parity measurement at every size. Their local reduced states nevertheless approach one another. For $N=2m$, write $u=r/(1+r)$ and $a=u^2+(1-u)^2<1$. Any observable $O$ of norm at most one supported on at most $s$ mirror pairs obeys
\begin{equation}
    \big|\Tr[O(\rho_+-\rho_-)]\big|\le
    \frac{4a^{m-s}}{1-a^{2m}}.
    \label{eq:local_distinguishability_bound}
\end{equation}
The bound decays exponentially when the measurement support remains fixed as $N$ increases. Thus the slow inter-sector population may be visible globally while its signature in a fixed number of local excitation measurements becomes very small. This identity concerns the conditional states of the collective thermal model; it does not establish that they exhaust the slow modes of a finite-spacing interacting array.

\subsection{Initial parity transfer and late-time relaxation}

The sector weights fix $\langle\Pi_N\rangle$, but the initial rate of transfer also depends on the excitations accessible to reflection-odd jumps. For a reflection-compatible generator, let $C_\nu$ denote these physical jumps, including their rate factors. The exact parity-current identity is
\begin{equation}
 \frac{d}{dt}\langle\Pi_N\rangle
 =-2\operatorname{Tr}(\Pi_N K_o\rho),\qquad
 K_o=\sum_{\nu\in\mathrm{odd}}C_\nu^\dagger C_\nu.
 \label{eq:manybody_flux_identity}
\end{equation}
This is the general-$N$ form of the exact parity-current relation derived in Appendix~\ref{app:projection}. The current therefore depends on the conditional excitation distribution as well as on the sector weights. In the ideal common-frequency waveguide model, the odd spatial profile is $A_o=\sum_j\sin(kx_j)a_j$, and
$K_o=\gamma[(\bar n+1)A_o^\dagger A_o+\bar n A_o A_o^\dagger]$, where $\bar n$ is the thermal waveguide occupation.

For qutrit lowering operators, with the outer mirror pair prepared in the single-excitation Bell endpoints and the remaining pairs in the reflection-even background above, the jump intensities $I_\pm=\Tr(K_o\rho_\pm)$ can be evaluated exactly. Write $s_j=\sin(kx_j)$, $S_2=\sum_j s_j^2$, and let $s_0$ be the sine amplitude at one outer site.
\begin{align}
 I_+&=\gamma[(2\bar n+1)h(S_2-2s_0^2)+\bar n S_2],\\
 I_-&=I_++2\gamma(2\bar n+1)s_0^2.
 \label{eq:manybody_endpoint_intensities}
\end{align}
Since the endpoint parities are $+1$ and $-1$, their initial slopes are $\dot q_+=-2I_+$ and $\dot q_-=2I_-$. The Bell-mixture parity that makes the \emph{initial} flux vanish is consequently
\begin{equation}
 q_{\rm flux}(N)=\frac{I_--I_+}{I_-+I_+},\qquad I_-+I_+>0.
 \label{eq:manybody_qflux}
\end{equation}
The flux-cancelling value depends on the initial distribution of excitations. The stationary-parity target instead reflects the sector balance established after internal redistribution.

For equally spaced sites within a fixed footprint $X$, $S_2/N\to[1-\operatorname{sinc}(kX)]/2$. At nonzero $h$ and $\bar n$, the flux-cancelling parity is generically of order $N^{-1}$ (and vanishes at geometric nodes where $s_0=0$, provided that the total jump intensity is nonzero). By contrast, the stationary reflection parity of an \emph{ideal product number-thermal state} is $q_{\rm ss}=[\operatorname{Tr}(\sigma_r^2)]^{N/2}$, which is exponentially small whenever its local state $\sigma_r$ is mixed. These different scalings describe different quantities, not competing predictions for a many-body relaxation time. The instantaneous parity slope retains information about how the sectors were populated; the late-time population description applies only after internal mixing has removed the corresponding memory.

This distinction can be measured directly. Two reflection-even backgrounds with different mirrored excitation densities have the same global parity but need not have the same initial parity slope. If a single slow parity-population mode emerges, the difference between these slopes becomes irrelevant after the faster internal transient. Otherwise parity matching alone does not determine how the state approaches stationarity.

The spatial bath hierarchy also has a well-defined continuum limit distinct from its effect on many-body relaxation. For the sinc kernel of the XX chain, keep the total phase extent $\ell=(N-1)d$ fixed. The normalized correlation matrix tends to the integral kernel $\operatorname{sinc}[\ell(x-y)]$ on $0\le x,y\le1$, whose leading even and odd eigenvalues obey
\begin{equation}
    \frac{\lambda_{\rm odd}}{N}=\frac{\ell^2}{36}+O(\ell^4),\qquad
    \frac{\lambda_{\rm even}}{N}=1-\frac{\ell^2}{36}+O(\ell^4).
    \label{eq:continuum_eigenvalues}
\end{equation}
The ratio of odd to even channel weights remains small at fixed small $\ell$, although both weights grow with $N$. A small reservoir-channel ratio therefore persists in this limit without imposing a uniform separation between parity transfer and all other many-body relaxation rates.

\subsection{Independent relaxation signals}

A second observable can reveal a slow departure left unresolved by parity. Let $O_1$ and $O_2$ have operator norms at most one. At a chosen time $t$, write their departures from stationary expectations for the two endpoint states as $\mathbf a=(a_1,a_2)$ and $\mathbf b=(b_1,b_2)$. For a classical mixture with weight $p$, the departures are $\mathbf f(p)=p\mathbf a+(1-p)\mathbf b$. The trace-distance bound for the two observables yields
\begin{equation}
 \min_{0\le p\le1}D_{\rm tr}(\rho_p(t),\rho_{\rm ss})
 \ge\frac{|a_1b_2-a_2b_1|}
 {2\sqrt2\,\|\mathbf a-\mathbf b\|_2},
 \qquad \mathbf a\ne\mathbf b.
 \label{eq:two_readout_witness}
\end{equation}
A positive bound shows that no mixture of the two endpoint preparations removes both observed deviations at that time. In a qutrit array, global reflection parity and normalized total excitation $M/(2N)$ provide one such pair. A zero bound does not imply that the full state has relaxed: other population or coherence modes may remain invisible to both observables.

The weak reflection-odd waveguide channel sets one timescale, while internal excitation and coherence dynamics set others. In the harmonic limit, excitation memory can survive in modes untouched by the dominant even channel. Anharmonicity and saturation of the qutrit array can mix those excitations, but the relevant rates belong to the interacting Liouvillian spectrum. The finite-size perturbation study of Appendix~\ref{app:largeN} illustrates a separate limitation. In the four-spin Davies generator, a mirror-breaking site detuning rotates the slow left eigenoperator away from centered parity even when the stationary parity changes little [Table~\ref{tab:appGop}]. The preferred one-parameter mixture then need not coincide with stationary-parity matching.

An explicit finite-temperature construction reveals another large-array timescale in the same sinc-correlated reservoir architecture. Consider an XX chain with fixed nearest-neighbor exchange $J$ as its sites fill a fixed bath phase extent $\ell$. The rate obtained by projecting the weak parity-transfer channels onto the two collective-limit conditional states grows with $N$, but the expectation of the central-pair SWAP changes at a bounded rate. For every even $N\ge4$ one can prepare a state with the stationary global reflection expectation and the stationary excitation population at every site, while leaving a finite departure in the central-pair SWAP. On times proportional to the inverse \emph{projected} transfer rate, that departure gives a nonzero lower bound on the full-state trace distance as $N\to\infty$ (Appendix~\ref{app:central_pair}). This fixed-$J$ scaling differs from the size-dependent exchange in the constructive model of Sec.~\ref{sec:constructive}. The result identifies independent internal memory that parity matching cannot remove for all preparations; it does not preclude the finite-size crossings or an advantage in a restricted preparation family.

A Gibbs thermalizer with engineered detailed-balance jumps provides a complementary, analytically tractable thermodynamic-limit example, in which the population envelope and the parity imbalance retain distinct free-energy relaxation timescales [Appendix~\ref{app:encoded_limit}, Eq.~\eqref{eq:encoded_limiting_F}]. Its free-energy reversal follows from parity memory in reversible diagonal population kinetics; it does not establish the large-$N$ Liouvillian gap or settling-time scaling of the interacting correlated-bath chain. For a physical array, suppression of the global parity imbalance and decay of the remaining excitation and coherence signals must be established together before a one-parameter preparation can be identified with fast full-state relaxation.

\section{Discussion and conclusion}
\label{sec:discussion}

The control of slow quantum relaxation through a physical population imbalance emerges from the interplay between reservoir correlations and many-body dynamics. In a reflection-symmetric system, the spatial structure of the reservoir determines which dissipative channels preserve or exchange the parity-sector populations. When parity-changing dissipation is weak and the remaining degrees of freedom relax sufficiently rapidly, the late-time dynamics are governed by the effective population exchange between two conditional stationary states. The corresponding left Liouvillian eigenoperator
approaches reflection parity centered on its stationary expectation, providing a preparation target that can be determined without reconstructing the eigenoperator itself.

The constructive interacting spin model establishes this spectral hierarchy at arbitrary fixed finite size in the weak-leakage regime. The spatial suppression of the odd reservoir channels determines the leading scale of parity transfer, while the interacting dynamics ensure relaxation of the complementary modes. The exact parity-current identity further distinguishes the instantaneous exchange between sectors from their effective late-time dynamics. States with identical reflection expectations can exhibit different initial parity currents because the odd dissipative channels probe their internal excitation distributions. The emergence of a slow population coordinate therefore depends on the relaxation of this internal information.

The thermal and driven models demonstrate complementary consequences of this mechanism. In the interacting Davies model, redistributing energy populations between opposite reflection sectors increases the initial nonequilibrium free energy while preserving the entropy and suppressing the slow-mode amplitude. This produces an isospectral thermodynamic Mpemba reversal without requiring energy coherence. With two thermal reservoirs, the slowly evolving sector populations also govern a contribution to heat-current relaxation. In the driven bosonic dimer, varying the two-photon stabilization amplitude reverses the relaxation ordering of two fixed preparations by modifying both their slow-mode amplitudes and their distances from the coherent stationary state. Stationary coherence thus participates in determining the initial distance ordering, whereas long-lived inter-sector coherences can introduce independent relaxation timescales beyond the parity-population description.

The preparation principle also admits an operational implementation through time-resolved measurements. In the four-qutrit waveguide model, the parity signals of two Bell-state endpoints determine the correction to stationary-parity matching at finite leakage. The calibrated mixture relaxes faster in both full-state trace distance and the experimentally accessible excitation signal. The statistical precision of the parity measurements, the preparation tolerance, and the acquisition cost of calibration determine the resulting experimental advantage. This procedure connects the spectral description of relaxation to measurable quantities and accessible state preparations.

The extension to larger arrays reveals that controlling a single population variable does not necessarily constitute a size-independent physical resource. The available parity contrast depends on the preparation of the remaining mirror pairs, while the dynamical effectiveness of parity matching depends on whether internal relaxation continues to outpace population exchange as the array grows. The fixed-footprint spin-chain construction identifies internal memory that can survive global parity matching even when all local excitation populations have their stationary values. In a complementary setting, the engineered detailed-balance model demonstrates that parity memory can sustain a free-energy reversal in the thermodynamic
limit. These results distinguish the persistence of a parity-based relaxation mechanism from the scaling of spectral isolation in a particular interacting system.

A natural direction is to engineer frequency-dependent reservoir correlations together with interactions that promote relaxation within the physical symmetry sectors. The objective is to suppress population exchange at the relevant many-body transition frequencies while maintaining rapid decay of independent populations and coherences. Extensions beyond Markovian dynamics would also need to account for relaxation memory carried by the environment. For larger devices, the parity-current identity, mirror-pair measurements, and independent relaxation observables provide complementary means of assessing these dynamical and preparation requirements.

The central physical result is that symmetry identifies the population imbalance available for preparation control, while the relaxation spectrum determines whether it provides an effective slow coordinate. When such a coordinate emerges, controlling its initial amplitude offers a means of accelerating many-body relaxation without changing the intrinsic decay rates of the generator.

\paragraph*{Note added.}
While finalizing this manuscript, we became aware of recent work on strong quantum Mpemba relaxation in a pumped Rydberg array~\cite{Chen2026}, where symmetry selection and mixtures of preparations suppress slow spectral contributions, with related reflection-dependent relaxation in spin chains. In the present work, spatially correlated dissipation and interacting dynamics establish weak exchange between physical parity sectors and thereby identify their stationary population balance as a measurable preparation target.

\begin{acknowledgments}
		This study was financed in part by the Coordena\c{c}\~ao de Aperfei\c{c}oamento de Pessoal de N\'ivel Superior -- Brasil (CAPES) -- Finance Code 001. Generative AI tools were used for language editing and literature-search assistance; all scientific content was reviewed and validated by the authors, who take full responsibility for the manuscript.
	\end{acknowledgments}
	
	\section*{Data and code availability}
	The data and numerical code supporting the findings of this study are available from the corresponding author upon reasonable request.
	
\bibliographystyle{apsrev4-2}
\bibliography{reference}
\clearpage
\appendix
\emergencystretch=1.5em
\section{Projection onto weakly leaking reflection sectors}
\label{app:projection}

The separation between parity-preserving and parity-changing dissipative channels provides the basis for the reduction to two sector populations. Let $\Pi$ be a Hermitian involution and $P_\pm=(I\pm\Pi)/2$ the corresponding projectors. Using the decomposition introduced in Sec.~II, we write $\mathcal L=\mathcal L_0+\delta\mathcal L$, with $\mathcal L_0=\mathcal L_{\rm preserve}$ and $\delta\mathcal L=\mathcal L_{\rm flip}$. This decomposition is exact for the channel basis of Sec.~\ref{sec:generalN}. Even jumps satisfy $P_\mp C_eP_\pm=0$, whereas odd jumps satisfy $P_\pm C_o=C_oP_\mp$. Thus an odd jump has only off-diagonal parity blocks and maps states from either parity sector into the opposite sector whenever the jump has nonzero amplitude.

The anticommutator part of $\mathcal D[C_o]$ cannot transfer probability between sectors because $C_o^\dagger C_o$ is block diagonal. For any normalized state $\sigma_+$ supported in the positive-parity sector, the jump term gives
\begin{equation}
    \Tr\!\left[P_-\mathcal D[C_o]\sigma_+\right]
    =\Tr\!\left(C_o^\dagger C_o\sigma_+\right)\geq0,
    \label{eq:app_transfer_trace}
\end{equation}
with an analogous identity for the reverse transfer. Even dissipators conserve both sector populations, whereas odd dissipators allow transitions between them. Both types of dissipator are nevertheless covariant under $\rho\mapsto\Pi\rho\Pi$.

The adjoint action of an odd dissipator on reflection parity is
\begin{align*}
    \mathcal D^\dagger[C_o]\Pi
    &=C_o^\dagger\Pi C_o-\tfrac12\{C_o^\dagger C_o,\Pi\}\\
    &=-2\Pi C_o^\dagger C_o.
\end{align*}
Summing over the odd channels yields Eq.~\eqref{eq:parity_adjoint}, with $K_o=\sum_{\nu\in\mathrm{odd}}C_{o,\nu}^\dagger C_{o,\nu}$. Since $K_o$ commutes with $\Pi$, the evolution of $q=\Tr(\Pi\rho)=p_+-p_-$, where $p_\pm=\Tr(P_\pm\rho)$, obeys the exact flux equation~\eqref{eq:parity_flux}. A closed equation for $q$ valid for all initial states exists if and only if $K_o=aP_++bP_-$. Indeed, $\mathcal L^\dagger\Pi=-2\Pi K_o$ belongs to the linear span of $I$ and $\Pi$ precisely when $K_o$ is constant within each sector. This exact closure condition is independent of the relaxation of other observables.

More generally, a two-population description can emerge through fast relaxation within the preserving dynamics. Assume that the stationary operator space of $\mathcal L_0$ is two dimensional and spanned by normalized density operators $\rho_\pm$ satisfying $P_\pm\rho_\pm P_\pm=\rho_\pm$ and $\Tr\rho_\pm=1$. All complementary modes, including inter-sector coherences, are assumed to decay with a finite positive spectral gap. Every stationary density operator is then a convex mixture of $\rho_+$ and $\rho_-$. A faithful invariant state, together with the appropriate irreducibility or trivial-commutant condition, establishes uniqueness and relaxation within a finite-dimensional sector via the standard results of Refs.~\cite{Frigerio1977,Evans1977}; decay of inter-sector coherences must also be established. These dynamical properties are not consequences of reflection symmetry alone.

The accuracy of the two-population description can be examined directly through the parity flux. For $p_\pm(t)>0$, define the instantaneous conditional states $\sigma_\pm(t)=P_\pm\rho(t)P_\pm/p_\pm(t)$ and their parity-changing jump intensities $j_\pm(t)=\Tr(K_o\sigma_\pm(t))$. Then
\begin{equation*}
    \dot q=-2\left[p_+j_+(t)-p_-j_-(t)\right],
\end{equation*}
where a contribution from an unoccupied sector is understood to vanish. Evaluating the intensities in the conditional stationary states defines the rates $k_{\pm\to\mp}=\Tr(K_o\rho_\pm)$, their sum $\gamma_{\rm inter}=k_{+\to-}+k_{-\to+}>0$, and the effective stationary target $t_{\rm eff}=(k_{-\to+}-k_{+\to-})/\gamma_{\rm inter}$. The exact parity equation can therefore be written as
\begin{equation}
    \dot q=-\gamma_{\rm inter}(q-t_{\rm eff})+\mathcal E(t),
    \label{eq:app_parity_flux_error}
\end{equation}
where
\begin{align*}
    \mathcal E(t)&=-2\left[p_+\delta j_+(t)-p_-\delta j_-(t)\right],\\
    \delta j_\pm(t)&=\Tr\!\left[K_o(\sigma_\pm(t)-\rho_\pm)\right].
\end{align*}
The same zero-weight convention applies to $p_\pm\delta j_\pm$. By trace-norm duality,
\begin{equation*}
    |\mathcal E(t)|\leq2\|K_o\|_\infty
    \sum_{\nu=\pm}p_\nu(t)\|\sigma_\nu(t)-\rho_\nu\|_1.
\end{equation*}
Relaxation toward the conditional stationary states suppresses the flux correction, although convergence of the jump intensities alone is sufficient. The exact criterion for closure along a trajectory is $\mathcal E(t)=0$, which also allows cancellation between the two contributions. The bound quantifies the sensitivity of the parity flux to deviations from the conditional stationary states, while the preserving generator determines the leading timescale for their relaxation in the weak-leakage regime.

The spectral projection onto the stationary manifold of $\mathcal L_0$ provides the basis for the perturbative description of metastable dynamics~\cite{Macieszczak2016,MacieszczakRose2021}. For the two-sector stationary manifold considered here, this projection is
\begin{equation}
    \mathcal M X=\rho_+\Tr(P_+X)+\rho_-\Tr(P_-X),
    \qquad \mathcal Q=\mathcal I-\mathcal M.
    \label{eq:app_projection}
\end{equation}
Since the sector projectors are conserved by $\mathcal L_0$, one has $\mathcal L_0\mathcal M=\mathcal M\mathcal L_0=0$. The projection retains the sector populations and replaces their internal states by the conditional stationary states. Let $\Delta_{\rm intra}$ denote the smallest positive decay rate on the complementary subspace, including the decay rates of inter-sector coherences. For a diagonalizable, well-conditioned generator, the corresponding fast relaxation occurs on a characteristic timescale of order $1/\Delta_{\rm intra}$.

To quantify the perturbative effect of the odd channels, define the reduced resolvent
\begin{equation}
    \mathcal S=\mathcal Q(\mathcal Q\mathcal L_0\mathcal Q)^{-1}\mathcal Q,
    \label{eq:app_resolvent}
\end{equation}
where the inverse is taken on the range of $\mathcal Q$. For an eigenvalue $z$ near zero, elimination of the complementary component of its right eigenoperator gives the exact reduced spectral equation
\begin{align*}
    z\mathcal M X={}&\mathcal L_{\rm eff}(z)\mathcal M X,\\
    \mathcal L_{\rm eff}(z)={}&\mathcal M\delta\mathcal L\mathcal M\\
    &+\mathcal M\delta\mathcal L\mathcal Q
    (z\mathcal I_{\mathcal Q}-\mathcal Q\mathcal L\mathcal Q)^{-1}
    \mathcal Q\delta\mathcal L\mathcal M,
\end{align*}
where $\mathcal I_{\mathcal Q}$ is the identity on the complementary subspace. For the near-zero eigenvalues, $z=O(\|\delta\mathcal L\|)$ at fixed finite system size. Expanding the complementary inverse for $\eta=\|\delta\mathcal L\|\|\mathcal S\|\ll1$ gives the second-order expansion of the reduced spectral operator
\begin{equation}
    \mathcal L_{\mathrm{eff}}(z)
    =\mathcal M\delta\mathcal L\mathcal M
    -\mathcal M\delta\mathcal L\mathcal S\delta\mathcal L\mathcal M
    +O\!\left(\|\delta\mathcal L\|^3\|\mathcal S\|^2\right),
    \label{eq:app_schur}
\end{equation}
which is independent of $z$ through second order. Here the physical perturbation $\delta\mathcal L$ already contains the weak parity-changing rates. In the detailed-balance examples, a well-conditioned spectral representation gives $\|\mathcal S\|=O(1/\Delta_{\rm intra})$. For a general nonnormal generator, the reduced-resolvent norm controls the spectral correction and cannot in general be inferred from the decay gap alone.

At first order, the transfer rates follow by applying the odd dissipators to the conditional stationary states and projecting onto the opposite sector. Equation~\eqref{eq:app_transfer_trace} gives the gain in that sector, while trace preservation fixes the loss from the initial sector. In the basis $(\rho_+,\rho_-)$ the projected generator is
\begin{equation}
    \begin{aligned}
        W&=\begin{pmatrix}
            -k_{+\to-}&k_{-\to+}\\
            k_{+\to-}&-k_{-\to+}
        \end{pmatrix},\\
        k_{\pm\to\mp}&=\sum_{\nu\in\mathrm{odd}}
        \Tr\!\left(C_{o,\nu}^\dagger C_{o,\nu}\rho_\pm\right).
    \end{aligned}
    \label{eq:app_W}
\end{equation}
The physical jump operators $C_{o,\nu}$ include their weak amplitudes. Equivalently, for $\delta\mathcal L=\varepsilon\mathcal V$, one may write $C_{o,\nu}=\sqrt{\varepsilon}\,D_{o,\nu}$ and $k_{\pm\to\mp}=\varepsilon\kappa_{\pm\to\mp}$. The eigenvalues of $W$ are $0$ and $-\gamma_{\rm inter}$. Its stationary probabilities are
\begin{equation}
    \bar p_+=\frac{k_{-\to+}}{\gamma_{\rm inter}},\qquad
    \bar p_-=\frac{k_{+\to-}}{\gamma_{\rm inter}},
    \label{eq:app_stationary_probabilities}
\end{equation}
so that $t_{\rm eff}=\bar p_+-\bar p_-$. The leading stationary and slow right eigenoperators are
\begin{equation}
    R_{\rm ss}^{(0)}=\bar p_+\rho_++\bar p_-\rho_-,
    \qquad
    R_s^{(0)}=\rho_+-\rho_-.
    \label{eq:app_right_eigenoperators}
\end{equation}
The corresponding dual left operators are $I$ and
\begin{equation}
    L_s^{(0)}=\tfrac12(\Pi-t_{\rm eff}I),
    \qquad \Tr\!\left[L_s^{(0)}R_s^{(0)}\right]=1.
    \label{eq:app_left_eigenoperator}
\end{equation}
The right slow eigenoperator describes a redistribution of weight between the two conditional states, while the left eigenoperator determines the amplitude of this redistribution for a given preparation. Centering parity by $t_{\rm eff}$ ensures that the left slow eigenoperator has zero expectation in the projected stationary state.

For a fixed finite system with $\delta\mathcal L=\varepsilon\mathcal V$ and a positive first-order transfer coefficient $\gamma_{\rm inter}/\varepsilon$, the nonzero eigenvalue of $W$ is simple. Perturbation theory then gives, for sufficiently small $\varepsilon>0$, a unique stationary state and an isolated real slow eigenvalue $-\gamma_s$, with
\begin{equation}
    \gamma_s=\gamma_{\rm inter}+O\!\left(\|\delta\mathcal L\|^2\|\mathcal S\|\right),
    \label{eq:app_rate_correction}
\end{equation}
and, choosing the Hermitian left eigenoperator $L_s$ with $\Tr[L_s(\rho_+-\rho_-)]=1$,
\begin{align}
    q_{\rm ss}&=t_{\rm eff}+O(\eta),\nonumber\\
    L_s&=\tfrac12(\Pi-t_{\rm eff}I)+O(\eta)\nonumber\\
       &=\tfrac12(\Pi-q_{\rm ss}I)+O(\eta),
    \label{eq:app_perturbative_corrections}
\end{align}
where $q_{\rm ss}=\Tr(\Pi\rho_{\rm ss})$ is the parity of the full stationary state. The constants in these estimates depend on the conditioning of the spectral projection and the projected slow eigenproblem, including the first-order transfer coefficient relative to the perturbation norm. For a sequence of increasing system sizes, relative accuracy of the leading rate also requires $\|\delta\mathcal L\|^2\|\mathcal S\|\ll\gamma_{\rm inter}$, with the corresponding conditioning factors controlled.

The leading slow-mode amplitude of an initial preparation $\rho_0$ is consequently
\begin{equation}
    \Tr(L_s^{(0)}\rho_0)=\tfrac12[\Tr(\Pi\rho_0)-t_{\rm eff}].
    \label{eq:app_slow_amplitude}
\end{equation}
Matching the stationary parity, $q_0=q_{\rm ss}$, suppresses this amplitude to $O(\eta)$ in the stated normalization. Exact cancellation at finite leakage instead requires $\Tr(L_s\rho_0)=0$. Reflection parity thus provides a physical observable for controlling the slow mode without reconstructing its full left eigenoperator in the weak-leakage regime.

For a Davies generator at inverse temperature $\beta$, the reflection-symmetric Hamiltonian gives $[\rho_\beta,\Pi]=0$, where $\rho_\beta=e^{-\beta H}/Z$. When the even and odd frequency-resolved channel families separately satisfy thermal detailed balance, the preserving generator leaves each normalized Gibbs block
\begin{equation}
    \rho_\pm^{(\beta)}=\frac{P_\pm\rho_\beta P_\pm}{\Tr(P_\pm\rho_\beta)}
    \label{eq:app_gibbs_blocks}
\end{equation}
stationary. Under the mixing assumptions above, these are the conditional states in Eq.~\eqref{eq:app_projection}. The odd channels then obey $k_{+\to-}Z_+=k_{-\to+}Z_-$, where $Z_\pm=\Tr(P_\pm e^{-\beta H})$. Hence the projected target and the Gibbs parity coincide,
\begin{equation}
    t_{\rm eff}=\Tr(\Pi\rho_\beta)
    =\frac{Z_+-Z_-}{Z_++Z_-}.
    \label{eq:app_davies_target}
\end{equation}
The thermal target is therefore determined directly by the restricted partition functions. The existence of a separated parity mode depends, in addition, on the mixing properties of the preserving dynamics.

\section{Reflection algebra, collective-channel expansion, and preparation identities}
\label{app:reflection}

Let $\mathsf R$ denote reflection in the space of spatial coupling coefficients and $\Pi_N$ the corresponding reflection in the many-body Hilbert space. The former reverses the components of an $N$-component vector, while the latter reverses the order of the $N$ physical subsystems. For a reflection-symmetric Hamiltonian and reflection-compatible local couplings, the frequency-resolved operators satisfy $\Pi_N A_i(\Omega)\Pi_N=A_{N+1-i}(\Omega)$. At each Bohr frequency, the bath-correlation matrix $C(\Omega)$ is Hermitian and positive semidefinite. If it is centrosymmetric, $\mathsf RC\mathsf R=C$, it admits an orthonormal eigenbasis of definite reflection character, including within degenerate eigenspaces: $\mathsf Ru_{\alpha,\pm}=\pm u_{\alpha,\pm}$. Consequently, for $B_{\alpha,\pm}(\Omega)=\sum_i(u_{\alpha,\pm})_i A_i(\Omega)$,
\begin{equation}
    \Pi_N B_{\alpha,\pm}(\Omega)\Pi_N
    =\sum_i(u_{\alpha,\pm})_i A_{N+1-i}(\Omega)
    =\pm B_{\alpha,\pm}(\Omega).
    \label{eq:app_collective_parity}
\end{equation}
The adjoint channels have the same reflection character. Thus the even/odd classification of the GKLS jumps is exact at any separation for which the bath-correlation matrix is centrosymmetric; the relative strengths of these channels depend on the reservoir kernel.

Near collectivity, the bath responds primarily to the symmetric sum of the local transition operators. At zero spacing, the correlation matrix $C=\mathbf1\mathbf1^T$ has a single bright eigenvector and an $(N-1)$-dimensional degenerate dark subspace. The leading departure from collectivity is therefore determined by degenerate perturbation theory within this subspace.

At a fixed transition frequency, consider $N\geq2$ equally spaced sites with dimensionless spacing $d$ and an analytic even kernel with a nonzero quadratic correction, $C_{ij}=1-a_2d^2(i-j)^2+O(d^4)$, where $a_2>0$. Define $\mathbf 1=(1,\ldots,1)^T$, $x_i=i-(N+1)/2$, and the dark-space projector $\mathsf Q_\perp=I-\mathbf1\mathbf1^T/N$. Using $(i-j)^2=x_i^2+x_j^2-2x_ix_j$ and $\mathsf Q_\perp\mathbf1=0$, one obtains
\begin{equation*}
    \mathsf Q_\perp C\mathsf Q_\perp
    =2a_2d^2xx^T+O(d^4).
\end{equation*}
The terms proportional to $x_i^2$ or $x_j^2$ vanish under the double projection. The remaining quadratic correction has rank one, selecting $u_o=x/\|x\|$ as the leading-order spatial profile. Since $\mathsf Rx=-x$, this collective channel is odd under reflection. Its eigenvalue is
\begin{equation}
    \begin{aligned}
        \lambda_{\rm odd}&=2a_2d^2\sum_{i=1}^N x_i^2+O(d^4)\\
        &=\frac{a_2N(N^2-1)}{6}\,d^2+O(d^4),
    \end{aligned}
    \label{eq:app_odd_eigenvalue}
\end{equation}
where $\sum_i x_i^2=N(N^2-1)/12$. All remaining dark eigenvalues are of order $d^4$ or higher.

For $K(s)=\operatorname{sinc}(\Omega s)$, $a_2=\Omega^2/6$ and $\lambda_{\rm odd}=\Omega^2N(N^2-1)d^2/36+O(d^4)$. For $K(s)=\cos(ks)$, $a_2=k^2/2$ and the corresponding coefficient is $k^2N(N^2-1)/12$. Both kernels produce the same leading odd spatial profile at nonzero frequency or wave number. If the quadratic coefficient vanishes or the kernel is nonanalytic, the leading dark-space correction must be determined separately. Equation~\eqref{eq:app_odd_eigenvalue} is derived in the limit of small $d$ at fixed finite $N$. For increasing arrays, the full extent $(N-1)d$, rather than the nearest-neighbor spacing alone, must remain small on the relevant bath-correlation scales across the Bohr frequencies involved.

The environmental eigenvalue in Eq.~\eqref{eq:app_odd_eigenvalue} determines the strength of the corresponding spatial channel. Its contribution to the many-body parity-transfer rate depends additionally on the frequency-dependent bath factors, Hamiltonian matrix elements, and conditional stationary states. The projection derived in Appendix~\ref{app:projection} relates these microscopic quantities to the slow Liouvillian decay rate.

Reflection of a product state is implemented by disjoint swaps of mirror-related sites. The swap identity for two single-site density operators, $\Tr[S_{ij}(\rho_i\otimes\rho_j)]=\Tr(\rho_i\rho_j)$, therefore gives the reflection expectation of an $N$-site product preparation directly from local overlaps:
\begin{equation}
    \Tr\!\left[\Pi_N(\rho_1\otimes\cdots\otimes\rho_N)\right]
    =\prod_{j=1}^{\lfloor N/2\rfloor}\Tr(\rho_j\rho_{N+1-j}).
    \label{eq:app_product}
\end{equation}
For identical single-site states this reduces to $[\Tr(\rho_1^2)]^{\lfloor N/2\rfloor}$. A noninteracting homogeneous Hamiltonian with thermal product fixed point $\rho_\beta=\rho_{\beta,1}^{\otimes N}$ thus has stationary target $t_N=[\Tr(\rho_{\beta,1}^2)]^{\lfloor N/2\rfloor}$. For interacting Gibbs states the target generally also depends on correlations across mirror pairs. Each factor in Eq.~\eqref{eq:app_product} is nonnegative, and convex mixtures preserve this property. For $N\geq2$ spins, any reflection expectation in $[0,1]$ can be realized by varying the overlap of a single mirror pair while keeping the remaining pairs in identical pure states. A negative stationary reflection expectation therefore requires a preparation that is not fully separable.

A fixed parity expectation constrains one scalar quantity rather than the individual energy populations. Let $\{|r\rangle\}_{r=1}^D$ be a parity eigenbasis, chosen also to diagonalize the Hamiltonian when $[H,\Pi_N]=0$. For a diagonal state $\rho=\sum_r p_r|r\rangle\langle r|$, with $\Pi_N|r\rangle=\pi_r|r\rangle$, normalization and parity matching impose $\sum_r p_r=1$ and $\sum_r\pi_r p_r=q_{\rm ss}$, with $p_r\geq0$. When both parity sectors exist and $|q_{\rm ss}|<1$, these independent affine constraints define a slice of the probability simplex of dimension $D-2$. At $q_{\rm ss}=\pm1$, the allowed states lie on the corresponding sector face. At finite leakage, exact cancellation of the slow mode selects those preparations that also have zero overlap with the corrected left eigenoperator.

\section{Constructive interacting spin class and finite-size spectral reduction}\label{app:constructive}

We first establish the quadratic weight of the odd reservoir channels and determine the commutant of the interacting collective generator. These results yield a two-dimensional stationary manifold, a separated slow parity mode and an exact slow-mode cancellation that produces a trace-distance crossing at sufficiently small spacing. The subsequent finite-size calculations examine the time at which this crossing becomes observable.

The kernel in Eq.~\eqref{eq:constructive_gkls} has the positive Gram representation
\begin{equation*}
 F_{ij}(d)=\frac12\int_{-1}^{1}e^{i d(i-j)v}\,dv.
\end{equation*}
For fixed $N$ it expands as $F_{ij}=1-\tfrac16(i-j)^2d^2+O(d^4)$. Define the site-reversal matrix $\mathsf R_{ij}=\delta_{i,N+1-j}$, the odd spatial projector $Q_o=(I-\mathsf R)/2$, and centered site coordinates $x_j=j-(N+1)/2$. The total odd-channel weight is
\begin{align}
 T_o&=\Tr(Q_oFQ_o)
 =\frac{d^2}{3}\sum_jx_j^2+O(d^4)\nonumber\\
 &=\frac{N(N^2-1)}{36}d^2+O(d^4).
 \label{eq:constructive_oddweight}
\end{align}
This is a reservoir-matrix identity. Turning its weight into the slow Liouvillian rate additionally uses the conditional-sector mixing established below.

\subsection{The interacting commutant}
\label{app:constructive_algebra}
We establish Eq.~\eqref{eq:constructive_commutant} by resolving the collective spin operators of successive reflection pairs. The construction uses Bertrand's postulate to distinguish the adjoint frequencies of spatially separated groups of sites.

Define the unital $*$-algebra $\A$ generated by $B_N,J_+,J_-$. The proof shows that its commutant consists exactly of the identity and reflection. Our spin convention is $\sigma^-=|0\rangle\langle1|$, $X=\sigma^++\sigma^-$, $Y=-i(\sigma^+-\sigma^-)$ and $Z=[\sigma^+,\sigma^-]$.
\begin{equation}
 \{B_N,J_+,J_-\}'=\operatorname{span}_{\mathbb C}\{\id,\Pi_N\}. \label{eq:goal}
\end{equation}
The algebra is a finite-dimensional $*$-algebra. Collective rotations belong to $\A$, as do their conjugations of its elements. Since
$B_N=\frac12\sum_{i<j}(X_iX_j+Y_iY_j)/(j-i)$, rotating the coordinate axes gives
\begin{equation*}
 D=\sum_{i<j}\frac{Z_iZ_j}{j-i}\in\A.
\end{equation*}
Indeed, the sum of the $yz$ and $zx$ versions of $B_N$, minus its $xy$ version, equals $D$. With this convention, $\sigma^\pm=(X\pm iY)/2$ and
$[Z,\sigma^\pm]=\pm2\sigma^\pm$. Overall nonzero normalizations of generators do not affect their commutant.

\paragraph{Separating a symmetric shell.}
For a consecutive interval $I$ of $L$ sites write
\begin{equation*}
 S_I^\alpha=\sum_{i\in I}\sigma_i^\alpha,\qquad
 D_I=\sum_{i<j\in I}\frac{Z_iZ_j}{j-i},
 \quad \alpha=x,y,z,+,-.
\end{equation*}
\begin{lemma}[Central reduction]\label{lem:peel}
Suppose $S_I^{x,y,z}\in\A$ and $K_I=D_I+R\in\A$, where $R$ acts only outside $I$. If $L\geq3$, a smaller, nonempty central interval $I'\subset I$ of the same parity of length satisfies the same assumptions, with a new outside operator $R'$. Consequently $\A$ contains the collective spin of the central single site for odd $N$, and of the central pair for even $N$.
\end{lemma}
\begin{proof}
Choose a prime $p$ with $L/2<p<L$. For $L=3$ take $p=2$; for $L\geq4$ its existence follows from Bertrand's theorem, applied to $\lfloor L/2\rfloor$. Label the sites of $I$ by $1,\ldots,L$ and set
\begin{align*}
 A&=\{1,\ldots,L-p\}\cup\{p+1,\ldots,L\},\nonumber\\
 I'&=\{L-p+1,\ldots,p\}.
\end{align*}
The shell $A$ consists exactly of sites having a partner at distance $p$. Every such site has exactly one such partner; no site of $I'$ has one.

The matrix elements of $\sigma_i^+$ in the computational basis have adjoint frequencies under $D_I$ equal to
\begin{equation*}
 2f_i(z),\qquad f_i(z)=\sum_{j\in I\setminus\{i\}}\frac{z_j}{|i-j|},\qquad z_j\in\{-1,1\}.
\end{equation*}
Let $M=\operatorname{lcm}(1,\ldots,L-1)$. Write $v_p(n)$ for the exponent of the prime $p$ in the integer $n$.
Since $2p>L$, the only multiple of $p$ among $1,\ldots,L-1$ is $p$
itself. In particular $v_p(M)=1$. Every distance $k\ne p$ in this range
satisfies $v_p(k)=0$, and $k$ divides $M$, so
\begin{equation*}
 v_p(M/k)=1\quad(k\ne p),\qquad v_p(M/p)=0.
\end{equation*}
Equivalently, $p\mid M/k$ for all $k\ne p$, whereas $p\nmid M/p$.
There is exactly one distance-$p$ term at each shell site, so it cannot
cancel against another distance-$p$ term. Thus
\begin{align*}
 M f_i(z)&\equiv \pm M/p\not\equiv0\pmod p &&(i\in A),\\
 M f_i(z)&\equiv0\pmod p &&(i\in I').
\end{align*}
In particular, the finite sets of frequencies for shell and interior sites are disjoint. Let $\Omega_A$ and $\Omega_{I'}$ be the sets of distinct shell and interior
frequencies $2f_i(z)$, and $\Omega=\Omega_A\cup\Omega_{I'}$.
Disjointness of the $f_i$ values implies disjointness of their doubles
as real numbers, including when $p=2$; no division by two modulo $p$
is used. Repeated frequencies within either set are listed only once.
An explicit interpolation is
\begin{equation*}
 h(z)=\sum_{\omega\in\Omega_A}
 \prod_{\nu\in\Omega\setminus\{\omega\}}\frac{z-\nu}{\omega-\nu}.
\end{equation*}
All denominators are nonzero because the nodes are distinct. This is a real polynomial equal to one on shell frequencies and zero on
interior frequencies. Modular arithmetic establishes disjointness only;
the polynomial acts on the actual real frequencies, not on residue classes. Because $R$ acts outside $I$, repeated commutators with $K_I$ on operators supported in $I$ agree with those with $D_I$. Therefore
\begin{equation*}
 h(\ad_{K_I})S_I^+=S_A^+\in\A.
\end{equation*}
Taking adjoints and commutators gives $S_A^{x,y,z}\in\A$, and subtracting from $S_I^{x,y,z}$ gives $S_{I'}^{x,y,z}\in\A$.

Average $K_I$ over collective $SU(2)$ rotations on $A$. The cross terms between $A$ and $I'$ average to zero, while $Z_iZ_j$ with $i,j\in A$ averages to $\boldsymbol\sigma_i\cdot\boldsymbol\sigma_j/3$. Hence the average is
\begin{equation*}
 K_{I'}=D_{I'}+
 \underbrace{R+\frac13\sum_{i<j\in A}
 \frac{\boldsymbol\sigma_i\cdot\boldsymbol\sigma_j}{j-i}}_{R'\text{ supported outside }I'}\in\A.
\end{equation*}
The average belongs to $\A$: all rotated operators belong to this finite-dimensional linear space, which is closed. The new length is $2p-L$, strictly between zero and $L$ and with the same parity. Starting with $I=\{1,\ldots,N\}$, $K_I=D$, repeated reduction ends at length one or two.
\end{proof}

\paragraph{Independently resolved mirror pairs.}
Let $r_i=N+1-i$ and group sites into reflection pairs $\{i,r_i\}$. Their swaps are denoted $F_i$, with triplet/singlet projectors $P_{i,\pm}=(\id\pm F_i)/2$.
\begin{lemma}\label{lem:pairs}
On any collection of reflection pairs of this chain, an operator commuting with the collective spin of each pair and with the exchange Hamiltonian restricted to those sites is a linear combination of the identity and the product of their swaps. For one pair this follows already from its collective spin.
\end{lemma}
\begin{proof}
The collective representation on each pair is the multiplicity-free sum of spin one and spin zero. Commuting with the independent pair rotations therefore forces the operator to have the form
\begin{equation*}
 X=\sum_{\varepsilon\in\{+,-\}^r}x_\varepsilon
 \bigotimes_i P_{i,\varepsilon_i}.
\end{equation*}
For two distinct pairs $i,j$, define $S_i^\pm=\sigma_i^\pm+\sigma_{r_i}^\pm$ and $A_i^\pm=\sigma_i^\pm-\sigma_{r_i}^\pm$. Their exchange interaction is
\begin{align*}
 &\frac{a+b}{2}(S_i^+S_j^-+S_i^-S_j^+)\nonumber\\
 &\quad+\frac{a-b}{2}(A_i^+A_j^-+A_i^-A_j^+),
\end{align*}
where $a=1/|i-j|$ and $b=1/(N+1-i-j)$.
Here $i,j$ are the left members of the pairs, so $a>b>0$. The second term flips the swap parity of both pairs and has a nonzero block for each of the four choices of initial pair parities. For an explicit check, write $|s\rangle=(|\uparrow\downarrow\rangle-
|\downarrow\uparrow\rangle)/\sqrt2$ and
$|t_\pm\rangle=|\uparrow\uparrow\rangle,|\downarrow\downarrow\rangle$.
For $K=A_i^+A_j^-+A_i^-A_j^+$,
\begin{align*}
 K|s,s\rangle&=-2(|t_+,t_-\rangle+|t_-,t_+\rangle),\\
 K|s,t_+\rangle&=2|t_+,s\rangle,\qquad
 K|t_+,t_-\rangle=-2|s,s\rangle.
\end{align*}
Hermitian conjugation or pair interchange gives the fourth parity block.
These nonzero matrix elements establish the claim without assuming an
invertible transition between the differently sized sectors. No other pair interaction contributes to that same change of precisely these two parity labels.

Commutation with the exchange Hamiltonian gives $x_\varepsilon=x_{\varepsilon'}$ whenever $\varepsilon'$ is obtained by flipping two labels. Such moves connect all sign strings with a fixed product $\prod_i\varepsilon_i$. Thus only two scalars remain, giving $X=\alpha\id+\beta\prod_iF_i$. For a single pair each product class contains one string and the same conclusion holds.
\end{proof}

\paragraph{Odd site numbers.}
Let $N=2m+1$ and $c=m+1$. Lemma~\ref{lem:peel} supplies $X_c,Y_c,Z_c\in\A$. Conjugating $D$ by $X_c$ isolates
\begin{equation*}
 D_{c,\mathrm{rest}}=\tfrac12(D-X_cDX_c)
 =Z_c V,\qquad V=\sum_{i\ne c}\frac{Z_i}{|i-c|}.
\end{equation*}
Multiplication by $Z_c$ shows $V\in\A$. The rest collective spin also belongs to $\A$. In particular,
\begin{equation*}
 (\ad_V)^k S_{\mathrm{rest}}^+
 =2^k\sum_{i\ne c}|i-c|^{-k}\sigma_i^+.
\end{equation*}
The $m$ distinct values $1,1/2,\ldots,1/m$ distinguish all reflection pairs. Vandermonde interpolation, using $k=0,\ldots,m-1$, yields $S_{\{i,r_i\}}^+\in\A$ for every pair, and hence all three collective components of each pair.

Any $X\in\A'$ is the identity on the central qubit tensored with an operator $X_R$ on the rest, because it commutes with the full matrix algebra of that qubit. It commutes with every independent pair rotation. Taking the partial trace over the central qubit in $[X,B_N]=0$ gives $[X_R,B_R]=0$, since cross terms have zero central trace. Lemma~\ref{lem:pairs} implies
$X_R=\alpha\id+\beta\prod_iF_i$. Reflection fixes the central site, so this proves Eq.~\eqref{eq:goal} for odd $N\geq3$.

\paragraph{Even site numbers.}
The case $N=2$ follows directly from the spin-one plus spin-zero decomposition. Let $N=2m\geq4$, and let $a=m$, $b=m+1$ be the central pair. Its collective Pauli operators $S_0^\alpha=\sigma_a^\alpha+\sigma_b^\alpha$ belong to $\A$ by Lemma~\ref{lem:peel}. So do its triplet and singlet projectors,
\begin{equation*}
 P_t=\frac18\sum_{\alpha=x,y,z}(S_0^\alpha)^2,\qquad P_s=\id-P_t.
\end{equation*}
Operators on the central pair are implicitly embedded with the identity on the remaining sites $R$. In explicit tensor-product decompositions below, $P_s$ and $\id_{s,t}$ denote the unembedded central-pair operators.

\paragraph{Resolving the remaining pairs within the central triplet.}
A collective $\pi$ rotation about $x$ on the central pair isolates from $D$ the interaction between that pair and $R$:
\begin{equation*}
 D_{0R}=Z_a\sum_{i\in R}c_{ai}Z_i+Z_b\sum_{i\in R}c_{bi}Z_i,
 \qquad c_{ji}=|j-i|^{-1}.
\end{equation*}
Since $P_t(Z_a-Z_b)P_t=0$,
\begin{equation*}
 P_tD_{0R}P_t=\frac12S_0^z V_+,
 \quad V_+=\sum_{i\in R}(c_{ai}+c_{bi})Z_i.
\end{equation*}
Central collective rotations also give $S_0^xV_+/2$ and $S_0^yV_+/2$. Multiplying by $S_0^\alpha$ and summing yields $4P_tV_+\in\A$. Also $P_tS_R^+\in\A$. Repeated commutators thus produce
\begin{equation*}
 P_t\sum_{i\in R}(c_{ai}+c_{bi})^k\sigma_i^+\in\A.
\end{equation*}
For a reflection pair at distance $r$ from the nearer central site, the common weight is $v_r=1/r+1/(r+1)$, $r=1,\ldots,m-1$. These positive weights are strictly decreasing. Vandermonde interpolation resolves every remaining reflection pair conditionally on the central triplet:
\begin{equation}
 P_tS_{\{i,r_i\}}^{x,y,z}\in\A.
 \label{eq:conditionalcontrols}
\end{equation}

For $X\in\A'$, central Schur decomposition gives
\begin{equation*}
 X=\id_t\otimes X_t+\id_s\otimes X_s.
\end{equation*}
Equation~\eqref{eq:conditionalcontrols} implies that $X_t$ commutes with all pair rotations on $R$. Taking the trace over the three-dimensional central triplet in the triplet block of $[X,B_N]=0$ gives $[X_t,B_R]=0$: the projected cross interaction is linear in the traceless spin-one generators, and the internal central exchange contributes only a scalar to this partial trace. By Lemma~\ref{lem:pairs},
\begin{equation*}
 X_t=\alpha\id_R+\beta\Pi_R,\qquad \Pi_R=\prod_{i\in R\text{ pairs}}F_i.
\end{equation*}
Full reflection is $F_0\Pi_R$, where $F_0$ is $+1$ on the central triplet and $-1$ on its singlet. Consequently
\begin{equation*}
 Y=X-\alpha\id-\beta\Pi_N=P_s\otimes Y_s
\end{equation*}
for an operator $Y_s$ on $R$. It remains to prove $Y_s=0$.

\paragraph{Eliminating the central-pair singlet remainder.}
Because $Y$ commutes with global spin, $[Y_s,J_R^\pm]=0$. The singlet-to-triplet block of $[Y,B_N]=0$ gives
\begin{equation}
 W_+Y_s=W_-Y_s=0,
 \label{eq:dark}
\end{equation}
Here $W_\pm=\sum_{i\in R}w_i\sigma_i^\pm$ and $w_i=c_{ai}-c_{bi}$.
Indeed, acting on the central singlet, the cross exchange produces the polarized triplets with rest operators proportional to $W_-$ and $W_+$, respectively; their central states are orthogonal.

Set $W_z=\sum_{i\in R}w_i Z_i=[W_+,J_R^-]$. From Eq.~\eqref{eq:dark} and $[Y_s,J_R^-]=0$ it follows that
\begin{equation*}
 W_zY_s=0.
\end{equation*}
If two operators annihilate $Y_s$ by left multiplication, their commutator does as well. Repeated commutation of $W_\pm$ with $W_z$ therefore implies
\begin{equation*}
 \left(\sum_{i\in R}w_i^k\sigma_i^\pm\right)Y_s=0
 \qquad(k=1,2,\ldots).
\end{equation*}
The $N-2$ numbers $w_i$ are precisely
\begin{equation*}
 \left\{\frac1{r(r+1)},-\frac1{r(r+1)}:
 r=1,\ldots,m-1\right\}.
\end{equation*}
They are all nonzero and pairwise distinct. The matrix $(w_i^k)_{k=1}^{N-2}$ is an invertible Vandermonde matrix times a nonzero diagonal matrix. It follows that
\begin{equation*}
 \sigma_i^+Y_s=\sigma_i^-Y_s=0\qquad\text{for every }i\in R.
\end{equation*}
For any one such site, $\sigma_i^-\sigma_i^++\sigma_i^+\sigma_i^-=\id$ forces $Y_s=0$. This closes the even case. Finally, both $\id$ and $\Pi_N$ commute with the generators by direct inspection, proving equality in Eq.~\eqref{eq:goal}.

\subsection{Slow-mode isolation and the crossing construction}
\label{app:constructive_spectral}

Fix $N\geq2$, $J\ne0$, and strictly positive, $d$-independent rates $\gamma_\uparrow$ and $\gamma_\downarrow$. We consider $d>0$ and take the limit $d\to0$ at these fixed parameters. Set $r=\gamma_\uparrow/\gamma_\downarrow$, $u=r/(1+r)$, and $\rho_r=r^M/\Tr(r^M)$, where $M=\sum_{j=1}^N\sigma_j^+\sigma_j^-$ is the total excitation number. The stationary reflection expectation is $t_N=\Tr(\Pi_N\rho_r)$. The parity projections $\rho_\pm=P_\pm\rho_r/w_\pm$, with $w_\pm=(1\pm t_N)/2$, are the conditional stationary states of
\begin{equation*}
 \mathcal L_{0,d}\rho=-i[J B_N/d,\rho]
 +\gamma_\downarrow\D[J_-]\rho+\gamma_\uparrow\D[J_+]\rho.
\end{equation*}
The remainder $V_d=\mathcal L_d-\mathcal L_{0,d}$ has norm $O(d^2)$ for fixed $N$. The faithful state $\rho_r$ is stationary for both generators. The adjoint Dirichlet identity in its weighted inner product reads
\begin{equation}
 -2\operatorname{Re}\langle X,\mathcal L_{0,d}^\dagger X\rangle_{\rho_r}
 =\sum_{a=\pm}\gamma_a\,\|[J_a,X]\|_{\rho_r}^2.
 \label{eq:constructive_dirichlet}
\end{equation}
Here $\gamma_+=\gamma_\uparrow$ and $\gamma_-=\gamma_\downarrow$. The Hamiltonian contributes no real part because $[B_N,\rho_r]=0$. A stationary observable must therefore commute with both collective jumps and, by its stationary equation, with $B_N$. Equation~\eqref{eq:constructive_commutant} reduces the fixed space to $\operatorname{span}\{I,\Pi_N\}$. The resulting conditional stationary states are unique within their sectors, and cross-sector coherences have no stationary component. In the weighted inner product $\langle X,Y\rangle_{\rho_r}=\Tr(\rho_r X^\dagger Y)$, the orthogonal complement of $\operatorname{span}\{I,\Pi_N\}$ is invariant under $\mathcal L_{0,d}^\dagger$: the Hamiltonian and the collective jumps commute with the sector projectors, and $P_\pm\rho_r$ are stationary under $\mathcal L_{0,d}$.

The fast gap remains positive as $d\to0$ for fixed $N$ despite the coherent scale $J/d$. Suppose a sequence of complementary eigenobservables, normalized in the weighted inner product, had decay rates tending to zero. By finite-dimensional compactness a subsequence converges to a normalized operator $X$ in the same complement. Equation~\eqref{eq:constructive_dirichlet} implies $[J_\pm,X]=0$. Multiplying the eigenvalue equations by $d$ gives, along a further subsequence,
\begin{equation*}
 [B_N,X]=\omega X,\qquad \omega\in\mathbb R.
\end{equation*}
The scaled eigenvalues are bounded because $d\mathcal L_{0,d}^\dagger$ is bounded at fixed $N$, and $J\ne0$ permits division by the coherent prefactor. This step accommodates eigenfrequencies of order $1/d$.

For a nonzero parity block $Y=P_aXP_b$, one has $[J_\pm,Y]=0$ and $[B_N,Y]=\omega Y$. Consequently $Y^\dagger Y$ and $YY^\dagger$ commute with all three generators, and the commutant identity gives $Y^\dagger Y=c_bP_b$ and $YY^\dagger=c_aP_a$, with $c_a,c_b>0$. The parity sectors have unequal dimensions,
\begin{equation*}
 \dim P_\pm\mathcal H=\frac{2^N\pm 2^{\lceil N/2\rceil}}2,
\end{equation*}
so these identities exclude a nonzero block with $a\ne b$. If $a=b$, $Y$ is invertible on that sector. Multiplying the commutator equation by the sector inverse $Y^{-1}$ and taking the trace within the sector gives
\begin{equation*}
 \Tr_a\!\left(Y^{-1}[B_N,Y]\right)
 =\omega\dim(P_a\mathcal H)=0,
\end{equation*}
where the last equality follows from cyclicity of the trace. Hence $\omega=0$, and the commutant identity forces $X\in\operatorname{span}\{I,\Pi_N\}$, contradicting its normalization in the complement. This proves a positive lower bound on complementary decay rates at each fixed $N$.

The complementary reduced inverse is also bounded as $d\to0$. Otherwise there would exist normalized complementary observables $X_d$ with $\mathcal L_{0,d}^\dagger X_d\to0$. Equation~\eqref{eq:constructive_dirichlet} again forces a subsequential limit to commute with $J_\pm$. Multiplication by $d$ forces it to commute with $B_N$ as well. The commutant identity then contradicts complementarity. This inverse bound supplies the resolvent control required in Appendix~\ref{app:projection}, independently of the bound on the real parts of eigenvalues.

Projecting $V_d$ onto the conditional states gives a classical transfer matrix with rates
\begin{equation}
 k_{+\to-}=\frac{2\gamma_\downarrow u T_o}{1+t_N},\qquad
 k_{-\to+}=\frac{2\gamma_\downarrow u T_o}{1-t_N}.
 \label{eq:constructive_rates}
\end{equation}
The total stationary odd-channel jump intensity is $2\gamma_\downarrow u T_o$. Detailed balance makes the two directional stationary fluxes equal, giving $w_+k_{+\to-}=w_-k_{-\to+}=\gamma_\downarrow u T_o$. The nonzero eigenvalue of the projected transfer matrix is $-(k_{+\to-}+k_{-\to+})$. The bounded complementary inverse and $V_d=O(d^2)$ give two eigenvalues near zero by the Schur reduction, with corrections of order $d^4$ to the projected generator. One eigenvalue is exactly zero by stationarity, and the other is simple and real: its leading term is strictly negative and the spectrum is closed under complex conjugation by Hermiticity preservation. The remaining eigenvalues stay separated in real part. Indeed, a normalized eigenobservable of the full adjoint with decay rate tending to zero and lying outside the near-zero cluster would again have a subsequential limit in $\operatorname{span}\{I,\Pi_N\}$, by the same Dirichlet and scaled-eigenvalue arguments (the additional term $V_d^\dagger$ vanishes in norm). The uniform bound on the complementary reduced inverse ensures resolvent control on a sufficiently small fixed
contour around zero. The corresponding spectral projection therefore converges to the unperturbed stationary projection, excluding such a limit for eigenobservables outside that cluster. Equations~\eqref{eq:constructive_oddweight} and \eqref{eq:constructive_rates} then give Eq.~\eqref{eq:constructive_rate}. The corresponding biorthogonal left and right eigenoperators satisfy
\begin{equation}
 \begin{aligned}
 \ell_s&=\tfrac12(\Pi_N-t_N I)+O(d^2),\\
 R_s&=\rho_+-\rho_-+O(d^2),\qquad
 \Tr(\ell_sR_s)=1.
 \end{aligned}
 \label{eq:constructive_eigenoperators}
\end{equation}

For $\rho_0=|10^{N-1}\rangle\langle10^{N-1}|$ and $\rho_1=|1^N\rangle\langle1^N|$ the slow overlaps have opposite signs at small $d$, since $\Tr(\Pi_N\rho_0)=0$ and $\Tr(\Pi_N\rho_1)=1$ with $0<t_N<1$. Thus a unique $p_*(d)=t_N+O(d^2)$ cancels the exact slow spectral projection in $\rho_A(p)=(1-p)\rho_0+p\rho_1$. To construct a closer reference, set
\begin{align}
 v_0&=\frac{r}{(1+r)^N},\quad
 v_1=\frac{r^N}{(1+r)^N},\quad R=1-v_0-v_1,\nonumber\\
 \varepsilon&=\frac{R}{2(1-v_1)},\quad
 \rho_B=(1-\varepsilon)\rho_r+\varepsilon\rho_1.
 \label{eq:constructive_reference}
\end{align}
Let $P_A$ project onto the two-dimensional span of the two product-state kets. Then $D_{\rm tr}(\rho_A,\rho_r)\ge |\Tr P_A(\rho_A-\rho_r)|=R$ initially, while $D_{\rm tr}(\rho_B,\rho_r)=R/2$. The reference has a nonzero slow amplitude proportional to $\varepsilon\Tr(\ell_s\rho_1)$, whereas the prepared $\rho_A(p_*)$ does not. With the fast spectral complement separated from the slow eigenvalue, the trace-distance ratio of the two evolving deviations tends to zero at late times, even if the fast block has nontrivial Jordan structure. Continuity then gives a genuine farther-at-preparation, faster-at-late-time crossing for each sufficiently small $d$ at fixed finite $N$.

The result establishes slow-mode isolation and a crossing for each fixed finite $N$ at sufficiently small spacing. The small-$d$ expansion, the reduced-inverse bound and the fast gap have size-dependent constants; they do not establish uniform spectral separation along a sequence of increasing $N$. Other Hamiltonians and dissipators must satisfy the conditional mixing hypothesis of Sec.~\ref{sec:mechanism} independently.

\subsection{Finite-time preparation tolerance}\label{app:constructive_window}

\begin{figure}[t]
 \centering
 \includegraphics[width=0.58\textwidth]{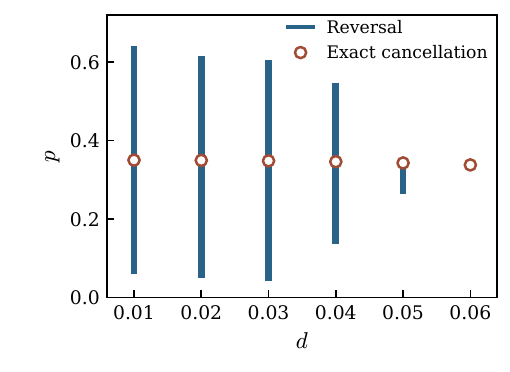}
 \caption{Finite-time preparation tolerance in the interacting spin model. Blue segments give the range of mixture probabilities $p$ for which $D_{\rm tr}[\rho_A(p,0),\rho_r]>D_{\rm tr}(\rho_B,\rho_r)$ but $D_{\rm tr}[\rho_A(p,\tau),\rho_r]<D_{\rm tr}(\rho_B(\tau),\rho_r)$ at $\tau=0.04$. Open circles mark the distinct exact slow-mode cancellation probabilities. Six values of $d$ are evaluated independently, with no interpolation between them. At $d=0.06$ no mixture has crossed by this time, although the exactly tuned preparation crosses later. The parameter $d$ modifies both the bath and $JB_N/d$.}
 \label{fig:appH_preparation_window}
\end{figure}

The exact slow-mode cancellation condition fixes a single mixture coefficient $p_*(d)$, while finite-time reversals can persist over a range of preparations retaining a small slow-mode amplitude~\cite{MackinnonPaternostro2026,Taye2026}. For $N=4$, $J/\gamma_\downarrow=0.13$, and $r=0.4$, we compare the entire accessible family $\rho_A(p)$ against the fixed reference defined in Eq.~\eqref{eq:constructive_reference} at $\tau=\gamma_s(d)t=0.04$. The intervals in Fig.~\ref{fig:appH_preparation_window} contain mixtures that start farther from stationarity and are closer at this observation time. Each interval is obtained from the full propagated states, rather than from the slow-mode amplitude alone.

The finite-time window contracts as the fast internal modes become less separated from parity transfer. At the largest separation, all accessible mixtures remain farther than the reference at the specified observation time, even though the exactly tuned preparation still eliminates the slowest eigenmode and crosses later. Thus the ability to cancel the asymptotic tail and the time at which a reversal becomes observable answer different questions. The observation time is normalized independently by each generator's slow rate; the intervals do not compare equal laboratory times across different $d$.

\subsection{Finite-size crossings against an independent product reference}\label{app:finiteN_crossings}
For the generator in Eq.~\eqref{eq:constructive_gkls}, consider the same initial family
$\rho_A(p)=(1-p)|10^{N-1}\rangle\langle10^{N-1}|+p|1^N\rangle\langle1^N|$,
with $p=p_*$ cancelling the exact slow left-mode amplitude. Here we use an independent product reference,
\begin{equation*}
    \rho_B^{\rm prod}=
    \bigotimes_{j=1}^N
    [0.85|0\rangle\langle0|+0.15|1\rangle\langle1|],
\end{equation*}
instead of the reference constructed in Eq.~\eqref{eq:constructive_reference}. Both preparations are fully separable, evolve under the same generator, and satisfy $D_{\rm tr}(\rho_A(0),\rho_r)>D_{\rm tr}(\rho_B^{\rm prod},\rho_r)$ at the parameter values below. For a common total bath phase extent $X=(N-1)d=0.15$, $J/\gamma_\downarrow=0.13$, and $r=0.4$, Table~\ref{tab:appHfiniteN} gives the first crossing times and the decay rates of the full finite-size generators.
\begin{table}[tbp]
    \caption{Finite-size slow decay rates and first trace-distance crossings against an independent product reference at fixed total bath extent $X=0.15$, $J/\gamma_\downarrow=0.13$, and $r=0.4$. Rates $\gamma_s$ are in units of $\gamma_\downarrow$ and $\tau_\times=\gamma_s t_\times$.}
    \label{tab:appHfiniteN}
    \centering\small
\setlength{\tabcolsep}{3.1pt}
\begin{tabular}{@{}rrrrr@{}}\toprule
$N$ & $d$ & $\gamma_s$ & $\gamma_2/\gamma_s$ & $\tau_\times$\\\midrule
2 & 0.1500 & 0.00659 & 61.1 & 0.010\\
3 & 0.0750 & 0.00659 & 2.90 & 0.339\\
4 & 0.0500 & 0.00534 & 2.86 & 0.054\\
5 & 0.0375 & 0.00606 & 9.05 & 0.048\\
6 & 0.0300 & 0.00621 & 5.49 & 0.034\\\bottomrule
\end{tabular}
\end{table}
Here $\gamma_2$ is the next decay rate of the full finite-dimensional generator. For $N=2$, a coherence between different total-excitation sectors decays at about $61\,\gamma_s$, whereas the next mode within the excitation-number-conserving operator block decays at about $213\,\gamma_s$. The latter governs the accessible spectral complement of the Fock-diagonal preparations, but the former sets the full-generator gap. The coherent Hamiltonian prefactor $J/d$ changes as $N$ increases at fixed $X$; these numbers do not describe the frequency-resolved Davies model. The stationary parity is $t_N=[(1+r^2)/(1+r)^2]^{\lfloor N/2\rfloor}$, taking the values $0.592$, $0.350$, and $0.207$ for successive pairs of system sizes in this table. All excitation-difference coherence blocks were checked in the numerical study for $N\le6$, as well as exact propagation within the zero-charge-difference block. At $\tau=0.1$, the $N=3$ crossing has not yet occurred, while finite intervals of weights yield crossings for $N=4$--6. The nonmonotonic onset is consequently sensitive to internal relaxation rather than the stationary sector balance alone.

\section{Interacting four-spin Davies dynamics}
	\label{app:fourspin}

	The thermal realization in Sec.~\ref{sec:fourspin} consists of four spin-1/2 sites with open boundaries and Hamiltonian
	\begin{equation*}
		\begin{aligned}
			H={}&\sum_{j=1}^{4}\omega_j\sigma_j^+\sigma_j^-\\
			&+J\sum_{j=1}^{3}\bigl(\sigma_j^+\sigma_{j+1}^-
			+\sigma_{j+1}^+\sigma_j^-\bigr),\\
			\omega_j={}&1+\delta\frac{x_j^2}{x_{\max}^2}.
		\end{aligned}
	\end{equation*}
Here $x_j=j-5/2$, $x_{\max}=3/2$, $J=0.14$, and $\delta=0.12$. Energies are measured in units of the reference on-site frequency, with $\hbar=k_{\mathrm B}=1$; time is measured in the corresponding inverse-frequency unit. The dimensionless separation enters the frequency-dependent propagation phase $\Omega d|i-j|$.

The bath couples through $\sigma_i^x=\sigma_i^++\sigma_i^-$. Writing $H=\sum_e eQ_e$ in terms of its spectral projectors $Q_e$, the transition operators and spatial correlation matrix at positive Bohr frequency $\Omega$ are
\begin{align*}
 A_i(\Omega)&=\sum_{e'-e=\Omega}Q_e\sigma_i^xQ_{e'},\\
 C_{ij}(\Omega)&=\operatorname{sinc}[\Omega d(i-j)],
\end{align*}
with $C_{ii}(\Omega)=1$. Diagonalizing $C(\Omega)$ gives eigenvectors $u_\alpha(\Omega)$ and eigenvalues $\lambda_\alpha(\Omega)$, and the collective transition operators are $B_\alpha(\Omega)=\sum_i u_{\alpha i}(\Omega)A_i(\Omega)$. The downward and upward jumps are
	\begin{align*}
		J_{\alpha\Omega}^{\downarrow}
		&=\sqrt{\lambda_\alpha(\Omega)\frac{\Omega}{1-e^{-\beta\Omega}}}\,B_\alpha(\Omega),\\
		J_{\alpha\Omega}^{\uparrow}
		&=\sqrt{\lambda_\alpha(\Omega)\frac{\Omega e^{-\beta\Omega}}{1-e^{-\beta\Omega}}}\,B_\alpha^\dagger(\Omega).
	\end{align*}
	The upward and downward rate factors obey detailed balance at each Bohr frequency, so the Gibbs state $\rho_\beta=e^{-\beta H}/\Tr(e^{-\beta H})$ is stationary.  No Lamb-shift or independent zero-frequency dephasing term is included.  The sinc spatial profile and the Ohmic-like frequency prefactor specify the reservoir used in this example.

	The complete generator is $\mathcal L_\beta\rho=-i[H,\rho]+\sum_{\alpha,\Omega>0,s}\mathcal D[J_{\alpha\Omega}^s]\rho$.  At exact collectivity ($d=0$), the generator conserves the reflection-sector weights. Direct diagonalization gives four stationary modes for $J=0$ but only two for $J=0.14$, one per reflection sector. The XX interaction therefore reduces the stationary manifold at collectivity to the two conditional states required by the reduction in Sec.~\ref{sec:generalN}.

At finite spacing, let $\gamma_s$ and $\gamma_2$ denote the two smallest positive decay rates, obtained from the negative real parts of the Liouvillian eigenvalues. The alignment of the slow left eigenoperator $L_s$ with centered reflection parity is quantified by
	\begin{equation*}
		\mathcal O_\Pi=
		\frac{|\Tr[L_s^\dagger(\Pi-q_{\rm ss}I)]|}
		{\sqrt{\Tr(L_s^\dagger L_s)\,\Tr[(\Pi-q_{\rm ss}I)^2]}}.
	\end{equation*}
	At $d=0.025$ and $\beta=2.66573$,
	\begin{equation}
		\begin{aligned}
			\gamma_s &=6.284\times10^{-4},\\
			\gamma_2 &=4.467\times10^{-2},\\
			\gamma_2/\gamma_s &=71.08,\\
			\mathcal O_\Pi &=0.99995,\quad
			q_{\rm ss}=0.74213.
		\end{aligned}
		\label{eq:app_C_point}
	\end{equation}
Varying the spacing in the interval $0.006\le d\le0.065$ while keeping the remaining parameters fixed gives $\gamma_s\propto d^{1.99}$ from a log--log fit to the six smallest spacings. The many-body slow rate thus
inherits the quadratic spatial dependence of the odd reservoir channel derived in Appendix~\ref{app:reflection}. Table~\ref{tab:davies_spectral_separation} shows the accompanying increase in spectral separation and alignment with centered parity as $d$ decreases.
    
\begin{table}[t]
\caption{Slow decay rate $\gamma_s$, spectral separation $\gamma_2/\gamma_s$, and left-eigenoperator parity overlap $\mathcal O_\Pi$ as functions of the dimensionless emitter separation $d$, for $J=0.14$, $\delta=0.12$, and $\beta=2.66573$. Decreasing d isolates the slow parity-population mode and increases its alignment with centered reflection parity.}
    \label{tab:davies_spectral_separation}
    \centering
    \begin{tabular}{@{}rrrr@{}}
        \toprule
        $d$ & $\gamma_s$ & $\gamma_2/\gamma_s$ & $\mathcal O_\Pi$\\
        \midrule
        0.00600 & $3.67\times10^{-5}$ & 1215 & 1\\
        0.01226 & $1.53\times10^{-4}$ & 292 & 0.999997\\
        0.02506 & $6.31\times10^{-4}$ & 70.7 & 0.999954\\
        0.04036 & $1.60\times10^{-3}$ & 28.0 & 0.999696\\
        0.06500 & $3.88\times10^{-3}$ & 11.6 & 0.998043\\
        \bottomrule
    \end{tabular}
\end{table}

	For the dynamical comparison, we use two pure preparation endpoints of definite reflection parity,
	\begin{equation*}
		\begin{aligned}
			\rho_{\rm seed,+}&=|0000\rangle\langle0000|,\\
			\rho_{\rm seed,-}&=|\psi_-\rangle\langle\psi_-|,\\
			|\psi_-\rangle&=\frac{|1000\rangle-|0001\rangle}{\sqrt2}.
		\end{aligned}
	\end{equation*}
	with $\Tr(\Pi\rho_{\rm seed,\pm})=\pm1$.  The stationary-parity preparation is $\rho_{\rm match}=[(1+q_{\rm ss})\rho_{\rm seed,+}+(1-q_{\rm ss})\rho_{\rm seed,-}]/2$.  The exact slow-mode amplitudes of the even endpoint and the parity-matched preparation satisfy
	\begin{equation*}
		\frac{|\Tr[L_s^\dagger(\rho_{\rm seed,+}-\rho_\beta)]|}
		{ |\Tr[L_s^\dagger(\rho_{\rm match}-\rho_\beta)]|}=71.06.
	\end{equation*}
The suppression follows from the close alignment of the slow left eigenoperator with centered reflection parity. Stationary-parity matching cancels the leading contribution to the slow-mode amplitude, leaving a residual determined by the finite-leakage correction derived in Appendix~\ref{app:projection}. Weak intersector leakage therefore accounts for both the spectral isolation in Eq.~\eqref{eq:app_C_point} and the strong amplitude suppression. Their numerical ratios need not coincide, since the latter also depends on the chosen initial states. The slow decay rate $\gamma_s$ is unchanged.

A reflection-symmetric longitudinal interaction $U\sum_{j=1}^{3}n_jn_{j+1}$, with $n_j=\sigma_j^+\sigma_j^-$, preserves the even/odd classification of the collective channels while modifying the Bohr frequencies, transition matrix elements, and conditional thermal states.
The symmetry-based construction therefore extends to interacting XXZ Hamiltonians, with the corresponding relaxation rates determined by the frequency-resolved generator. The numerical results presented here
correspond to $U=0$.

\section{Energy-diagonal thermodynamic Mpemba construction}
\label{app:thermodynamic}

The thermodynamic example in Sec.~\ref{sec:thermo} isolates population redistribution from energy coherence. The two preparations are diagonal in the Hamiltonian eigenbasis and differ only by an exchange of populations between levels of opposite reflection parity. They therefore have identical initial von Neumann entropy, while their energies and slow-mode amplitudes differ. We use the four-spin Davies generator of Appendix~\ref{app:fourspin}, with $d=0.025$ and $J=0.14$. The representative preparation below corresponds to $\beta=2.66573$; the preparations in Fig.~\ref{fig:thermo} are constructed at $\beta=2.2$ and $3.2$.

Let $H|E_a\rangle=E_a|E_a\rangle$, with energies in ascending order, and $\Pi|E_a\rangle=\pi_a|E_a\rangle$. The three lowest levels have $\pi_0=\pi_2=+1$ and $\pi_1=-1$. A uniform background of total weight $0<\epsilon<1$ gives every level a population $b=\epsilon/D$, where $D$ is the Hilbert-space dimension, ensuring full rank. Both preparations carry an additional population $x$ on level $2$. The remaining weight $y=1-\epsilon-x$ occupies level $0$ in the reference state and level $1$ in the parity-matched state:
\begin{equation}
    \begin{aligned}
        p_a^{\rm ref}&=b+x\,\delta_{a2}+y\,\delta_{a0},\\
        p_a^{\rm match}&=b+x\,\delta_{a2}+y\,\delta_{a1}.
    \end{aligned}
    \label{eq:app_D_pair}
\end{equation}
Transferring the population $y$ from the even ground state to the odd first excited state increases the mean energy by $y(E_1-E_0)$ and reduces the reflection expectation by $2y$. The reflection expectations are
\begin{align*}
    q_{\rm ref}&=\epsilon\frac{\Tr\Pi}{D}+1-\epsilon,\\
    q_{\rm match}&=\epsilon\frac{\Tr\Pi}{D}+x-y.
\end{align*}
Imposing $q_{\rm match}=q_{\rm ss}$ determines the weights,
\begin{align*}
    x&=\frac12\left[
        1-\epsilon+q_{\rm ss}
        -\epsilon\frac{\Tr\Pi}{D}
    \right],\\
    y&=1-\epsilon-x.
\end{align*}
For this choice of background and nonnegative additional weights $x,y$, the accessible parity targets satisfy
\begin{equation*}
    \left|q_{\rm ss}-\epsilon\frac{\Tr\Pi}{D}\right|
    \leq 1-\epsilon.
\end{equation*}
A strict energy increase relative to the reference requires $y>0$.
For $D=16$ and $\epsilon=0.05$, the weights are $x=0.83981$ and $y=0.11019$, giving $q_{\rm ref}=0.9625$ and $q_{\rm match}=q_{\rm ss}=0.74213$. Table~\ref{tab:appDpop} compares the resulting populations of the three lowest levels with their Gibbs values. All other levels have population $b=0.003125$ in both preparations.

\begin{table}[tbp]
    \caption{Energies, reflection parities, and populations of the three lowest energy levels for the Gibbs state and the two isospectral preparations defined in Eq.~\eqref{eq:app_D_pair} (rounded for display).}
    \label{tab:appDpop}
    \centering
    \footnotesize
    \setlength{\tabcolsep}{3.2pt}
    \begin{tabular}{@{}rrrrrr@{}}
        \toprule
        $a$ & $E_a$ & $\pi_a$ & $p_a^\beta$
        & $p_a^{\rm ref}$ & $p_a^{\rm match}$\\
        \midrule
        $0$ & $0$ & $+1$ & $0.7775$ & $0.1133$ & $0.003125$\\
        $1$ & $0.810$ & $-1$ & $0.0897$ & $0.003125$ & $0.1133$\\
        $2$ & $0.996$ & $+1$ & $0.0547$ & $0.8429$ & $0.8429$\\
        \bottomrule
    \end{tabular}
\end{table}

For the nondegenerate Hamiltonian considered here, the Davies generator preserves the energy-diagonal operator subspace. The populations obey
\begin{equation*}
    \begin{aligned}
        \dot p_a&=\sum_b R_{ab}p_b,\\
        R_{ab}&=\sum_\mu|\langle E_a|J_\mu|E_b\rangle|^2
        \quad(a\ne b),\\
        R_{bb}&=-\sum_{a\ne b}R_{ab}.
    \end{aligned}
\end{equation*}
Here $J_\mu$ are the frequency-resolved jumps of the full Liouvillian. Thus $p(t)=e^{Rt}p(0)$ describes the full evolution of these preparations, without generating energy coherence.

Since the initial entropies coincide, the energy increase associated with the population transfer is also the initial nonequilibrium free-energy increase,
\begin{equation*}
    F_{\rm neq}(p^{\rm match})-F_{\rm neq}(p^{\rm ref})
    =y(E_1-E_0)>0.
\end{equation*}
Table~\ref{tab:thermodynamic_initial_ordering} shows that the parity-matched state is initially farther from equilibrium in both free energy and trace distance. Nevertheless, the first crossings occur at $\gamma_s t_{\times,F}=0.00785$ and $\gamma_s t_{\times,{\rm tr}}=0.0148$, respectively. The reversed ordering persists throughout the subsequent evolution examined, up to $\gamma_s t=12$.

\begin{table}[t]
    \caption{Initial excess free energy and trace distance from the Gibbs state for the reference and parity-matched preparations. Despite having identical entropy, the parity-matched state is initially farther from equilibrium according to both measures.}
    \label{tab:thermodynamic_initial_ordering}
    \centering
    \begin{tabular}{@{}lrrr@{}}
        \toprule
        Measure & Reference & Matched & Ratio\\
        \midrule
        $F_{\rm neq}-F_{\rm eq}$ & $0.7960$ & $0.8852$ & $1.112$\\
        $D_{\rm tr}$ & $0.8074$ & $0.8310$ & $1.029$\\
        \bottomrule
    \end{tabular}
\end{table}

The spectrum of the full Liouvillian identifies the slowest nonzero mode as a population mode. With $\Delta_H$ denoting dephasing in the energy basis, the population weight of a right eigenoperator $R_k$ is quantified by $w_k^{\rm pop}=\|\Delta_H(R_k)\|_2/\|R_k\|_2$, where $\|\cdot\|_2$ denotes the Hilbert--Schmidt norm. The slow population rate is $6.284\times10^{-4}$, whereas the first coherence pair decays at $0.0720=114.57\gamma_s$. The intersector-coherence contribution in Eq.~\eqref{eq:parity_entropy_decomposition} vanishes throughout both trajectories. The initial entropies coincide, but their subsequent entropy gains differ, producing the free-energy crossing while the energy difference remains positive over the displayed interval.

Let $\ell_s$ be the exact left slow eigenvector of the population generator $R$. The finite-$d$ accuracy of parity matching is quantified by the ratio
\begin{equation*}
    \frac{|\ell_s^{\mathsf T}(p^{\rm ref}-p^\beta)|}
         {|\ell_s^{\mathsf T}(p^{\rm match}-p^\beta)|}=74.2.
\end{equation*}
Since both preparations evolve under the same generator, the suppression arises entirely from their different projections onto the slow mode.

For the parameters of Fig.~\ref{fig:thermo}, exact slow-mode cancellation is achieved by interpolating between the two isospectral preparations,
\begin{equation*}
    \begin{aligned}
        p_a^*&=(1-\lambda_*)p_a^{\rm ref}+\lambda_*p_a^{\rm match},\\
        \ell_s^{\mathsf T}(p^*-p^\beta)&=0.
    \end{aligned}
\end{equation*}
The cancellation condition is affine in $\lambda_*$, giving $\lambda_*\simeq0.991$ at $\beta=2.2$ and $0.980$ at $\beta=3.2$. At both temperatures the interpolated preparation is full rank, energy diagonal, and initially farther from equilibrium than the reference. Unlike the parity-matched endpoint, however, it is not isospectral with the reference. The interpolation demonstrates exact removal of the slow mode, while the endpoint construction establishes thermodynamic reversal at equal initial entropy.

Recalculating the Gibbs parity and the isospectral pair at each temperature gives the initial free-energy ratios and crossing times in Table~\ref{tab:appDtemp}. The thermodynamic reversal occurs at all five sampled inverse temperatures between $\beta=2.2$ and $3.2$.

\begin{table}[tbp]
		\centering
\small
\setlength{\tabcolsep}{3.4pt}

\caption{Stationary parity $q_{\rm ss}$, initial excess-free-energy ratio $R_F(0)=[F_{\rm neq}(p^{\rm match})-F_{\rm eq}]/[F_{\rm neq}(p^{\rm ref})-F_{\rm eq}]$, and first thermodynamic crossing time as functions of inverse temperature $\beta$.}
		\label{tab:appDtemp}
		\begin{tabular}{@{}rrrr@{}}
			\toprule
			$\beta$ & $q_{\rm ss}$ & $R_F(0)$ & $\gamma_s t_{\times,F}$\\
			\midrule
			$2.2$ & $0.6435$ & $1.175$ & $0.00540$\\
			$2.4$ & $0.6885$ & $1.146$ & $0.00638$\\
			$2.6657$ & $0.7421$ & $1.112$ & $0.00785$\\
			$2.9$ & $0.7834$ & $1.088$ & $0.00926$\\
			$3.2$ & $0.8281$ & $1.063$ & $0.0112$\\
			\bottomrule
		\end{tabular}
	\end{table}

\section{Current-carrying reflection sectors under two thermal reservoirs}
\label{app:two_bath_extension}

The separation between intra-sector relaxation and intersector leakage can also occur in a system carrying a stationary heat current. Consider the four-spin Hamiltonian and frequency-resolved Davies channels of Appendix~\ref{app:fourspin}, with two independent reservoirs at inverse temperatures $\beta_h<\beta_c$. Each reservoir couples to the entire chain through the same reflection-symmetric sinc correlation kernel,
\begin{equation*}
 C_{ij}(\Omega,d)=\operatorname{sinc}(\Omega d|i-j|).
\end{equation*}
Using the eigenvalues $\lambda_\alpha(\Omega)$ and collective transition operators $B_\alpha(\Omega)$ defined in Appendix~\ref{app:fourspin}, the jump operators for reservoir $b\in\{h,c\}$ are
\begin{align*}
 J_{b,\alpha\Omega}^{\downarrow}
 &=\sqrt{g_b\lambda_\alpha(\Omega)\frac{\Omega}{1-e^{-\beta_b\Omega}}}\,B_\alpha(\Omega),\\
 J_{b,\alpha\Omega}^{\uparrow}
 &=\sqrt{g_b\lambda_\alpha(\Omega)\frac{\Omega e^{-\beta_b\Omega}}{1-e^{-\beta_b\Omega}}}\,B_\alpha^\dagger(\Omega),
\end{align*}
where $g_b$ denotes the overall coupling prefactor of the corresponding reservoir. The dissipators $\mathcal L_b=\sum_{\alpha,\Omega>0,s}\mathcal D[J_{b,\alpha\Omega}^{s}]$ define the generator $\mathcal L=-i[H,\cdot]+\mathcal L_h+\mathcal L_c$.
Both reservoirs have equal coupling prefactors, $g_h=g_c=1$, in the dimensionless units of Appendix~\ref{app:fourspin}.
The heat current from reservoir $b$ into the system is $J_b(t)=\Tr[H\mathcal L_b(\rho(t))]$. At stationarity, energy conservation gives $J_h^{\mathrm{ss}}=-J_c^{\mathrm{ss}}$, and the entropy-production rate is $\sigma=(\beta_c-\beta_h)J_h^{\mathrm{ss}}\geq0$. This describes energy exchange between reservoirs coupled to the same chain, rather than spatial transport between its ends.

At collectivity ($d=0$), the population generator is block diagonal in reflection parity. For the interacting model, let $r_\pm^{(0)}$ denote the normalized stationary populations of its two parity blocks, with stationary currents $J_{h,\pm}^{(0)}=E^T R_h^{(0)}r_\pm^{(0)}$, where $E$ is the energy vector and $R_h^{(0)}$ is the hot-reservoir population generator at collectivity. The kernel expansion $C_{ij}=1-(\Omega d)^2(i-j)^2/6+O(d^4)$ introduces odd channels at order $d^2$. Under the separation of relaxation scales discussed in Appendix~\ref{app:projection}, the sector weights evolve approximately according to
\begin{equation}
 \dot w_+ \simeq -k_{+\to-}w_+ + k_{-\to+}(1-w_+),
 \label{eq:app_slow_weight}
\end{equation}
where $w_+$ is the even-sector population and $k_{\pm\to\mp}=O(d^2)$ are the leading conditional parity-transfer rates, summed over both reservoirs. The current is then
\begin{align}
 J_h(t) &= w_+(t)J_{h,+}^{(0)}+[1-w_+(t)]J_{h,-}^{(0)}\notag\\
 &\quad+O(d^2)+O(e^{-\gamma_f t}),
 \label{eq:app_current_decomposition}
\end{align}
where $\gamma_f$ denotes the fast internal-relaxation scale. The slow decay rate is $\gamma_s=k_{+\to-}+k_{-\to+}+O(d^4)$, and the stationary even-sector weight is $w_+^{\mathrm{ss}}=k_{-\to+}/(k_{+\to-}+k_{-\to+})$ to leading order. Since the two conditional currents differ, the slow redistribution of sector populations contributes to the relaxation of the heat current even after the internal populations have relaxed.

For $\beta_h=1$ and $\beta_c=4$ in the dimensionless four-spin model, $J_{h,+}^{(0)}\simeq0.90$ and $J_{h,-}^{(0)}\simeq0.46$. The transfer-rate coefficients are $k_{-\to+}/d^2\simeq3.69$ and $k_{+\to-}/d^2\simeq1.36$, yielding $w_+^{\mathrm{ss}}\simeq0.73$ and $J_h^{\mathrm{ss}}\simeq0.78$ as $d\to0^+$. The stationary current therefore remains finite while the parity-transfer rate vanishes quadratically. At exactly $d=0$, the initial sector weight is conserved and determines the stationary current. For an initial weight different from the value selected by weak leakage, taking $d\to0$ before or after the long-time limit gives different stationary currents.

At finite separation, matching the stationary reflection parity suppresses the leading slow contribution to the heat current. We use the isospectral preparation family defined in Eq.~\eqref{eq:app_D_pair}, with $\epsilon=0.05$ and the weights recalculated for the nonequilibrium stationary state. At $d=0.025$, the stationary reflection expectation $q_{\rm ss}=0.46257$ gives $x=0.70003$ and $y=0.24997$. The parity-matched preparation is initially farther from the stationary state in trace distance, with $D_{\rm tr}^{\rm match}(0)=0.71888$ compared with
$D_{\rm tr}^{\rm ref}(0)=0.59909$. At $\gamma_s t=0.1$, the absolute current deviation $|J_h(t)-J_h^{\mathrm{ss}}|$ decreases from $0.10077$ for the reference to $3.74\times10^{-4}$ for the parity-matched preparation, a suppression by a factor of approximately $270$. Both preparations evolve under the same generator, so this difference results from the suppression of the slow current amplitude rather than a change in the relaxation rate. The finite stationary energy flow is compatible with arbitrarily slow sector equilibration, while preparation of the stationary parity balance reduces the contribution of this slow process to the transient heat current.

\section{Driven nonequilibrium steady state: cutoff convergence and slow-mode calibration}

	\label{app:ness}

	For the driven dimer of Sec.~\ref{sec:noneq}, the Hamiltonian and jumps are those of Eqs.~\eqref{eq:bosonH} and \eqref{eq:bosonjumps}, with $J=0.50$, $U=0.10$, $\alpha=0.65$, and $\kappa_1=0.004$.  Two-photon stabilization preserves global photon-number parity, while one-photon loss transfers population between parity sectors. The alignment of the slow left eigenoperator with centered photon-number parity $P-q_{\rm ss}I$ is quantified by the Hilbert--Schmidt overlap defined in Appendix~\ref{app:fourspin}.

	Table~\ref{tab:appEcutoff} shows the convergence of the stationary parity, exact cancellation target, and slow spectral quantities with the number $n_{\rm cut}$ of retained Fock levels per mode, corresponding to occupations $0,\ldots,n_{\rm cut}-1$.
	\begin{table}[tbp]
		\centering
\footnotesize
\setlength{\tabcolsep}{3.2pt}

		\caption{Fock-cutoff convergence of stationary and exact-cancellation parity targets, slow spectral quantities, and stationary edge population for the driven nonlinear dimer.}
		\label{tab:appEcutoff}
		\begin{tabular}{@{}rrrrrr@{}}
			\toprule
			$n_{\rm cut}$ & $q_{\rm ss}$ & $q_{\rm opt}$ & $\gamma_s$ & $\gamma_2/\gamma_s$ &  $p_{\rm edge}$\\
			\midrule
			3 & 0.576914 & 0.576202 & 0.005695 & 11.738 & $1.31\times10^{-2}$\\
			4 & 0.539231 & 0.537587 & 0.005989 & 7.337 & $7.25\times10^{-3}$\\
			5 & 0.533026 & 0.531314 & 0.006058 & 6.804 & $4.52\times10^{-4}$\\
			6 & 0.533061 & 0.531351 & 0.006073 & 6.679 & $4.18\times10^{-5}$\\
			7 & 0.533038 & 0.531329 & 0.006074 & 6.673 & $3.05\times10^{-6}$\\
			8 & 0.533038 & 0.531329 & 0.006074 & 6.671 & $1.30\times10^{-7}$\\
			\bottomrule
		\end{tabular}
	\end{table}
	The edge population $p_{\rm edge}$ is the stationary probability that at least one mode occupies the highest retained Fock level. The spectral quantities stabilize as the cutoff increases from six to eight levels, and the overlap of the slow left eigenoperator with centered parity is $0.99991$. The time-domain results use $n_{\rm cut}=6$.

	Consider the preparation family
\begin{equation*}
        \rho(q)=\frac{1+q}{2}\rho_{\rm seed,+}
    +\frac{1-q}{2}\rho_{\rm seed,-},
    \qquad -1\le q\le1,
\end{equation*}
where $\rho_{\rm seed,+}=|00\rangle\langle00|$ and $\rho_{\rm seed,-}=|10\rangle\langle10|$. The slow-mode amplitude $\Tr[L_s^\dagger(\rho(q)-\rho_{\rm ss})]$ is affine in $q$, so its zero determines the exact cancellation target $q_{\rm opt}$ within this family. At $n_{\rm cut}=6$, the stationary and cancellation targets are $q_{\rm ss}=0.53306$ and $q_{\rm opt}=0.53135$, respectively. Matching the stationary parity rather than the exact target leaves a residual of only about $1.1\times10^{-3}$ of the larger absolute endpoint amplitude.

	For preparations with $\langle P\rangle_0\ne q_{\rm ss}$, the normalized parity deviation
\begin{equation*}
    Q(\tau)=\frac{\langle P\rangle_t-q_{\rm ss}}
    {\langle P\rangle_0-q_{\rm ss}},
    \qquad \tau=\gamma_s t,    
\end{equation*}
approaches the exponential $e^{-\tau}$ in the regime where the parity-population dynamics is approximately closed.

Increasing the one-photon loss rate from $\kappa_1=0.001$ to $0.012$ changes $\gamma_s/\kappa_1$ from $1.522$ to $1.508$, while the parity overlap decreases from $0.999995$ to $0.9992$ and the gap ratio from $24.5$ to $2.73$. The nearly linear dependence of $\gamma_s$ on $\kappa_1$ is consistent with weak intersector leakage, whereas the decreasing gap ratio indicates a loss of spectral isolation.

	Hopping controls whether the parity-aligned mode governs late relaxation. At $J=0$, the slowest nonzero modes decay at $8.22\times10^{-4}$ and are almost entirely off diagonal in the two-mode Fock basis, with overlaps with centered parity below $3\times10^{-10}$. A mode with a parity component appears only near the decay rate $4.9\times10^{-3}$. Restoring $J=0.5$ makes the real parity-aligned mode the slowest nonzero mode, with a gap ratio of $6.68$. The zero-hopping example thus illustrates the importance of relaxation of the complementary modes in Appendix~\ref{app:projection}.

\paragraph{Fixed-preparation drive dependence.}
Varying the drive $\alpha$ changes both the stationary state and the slow eigenoperator while leaving the two initial states of Eq.~\eqref{eq:ness_fixed_pair} unchanged. Let $D_X(t)=D_{\rm tr}(\rho_X(t),\rho_{\rm ss})$ and $c_X=\Tr[L_s^\dagger(\rho_X-\rho_{\rm ss})]$ denote the trace distance and slow-mode amplitude, respectively, for preparation $X=A,B$. Let $p_*(\alpha)=[1-q_{\rm opt}(\alpha)]/2$ denote the odd-sector population that cancels the slow-mode amplitude. Since the initial odd-sector populations are $p_A=0.50$ and $p_B=0.10$, the condition $|c_A|<|c_B|$ is equivalent to $p_*(\alpha)>0.30$. The amplitude ordering changes near $\alpha=0.72$, while the initial distances become equal near $\alpha=0.81$.

\begin{figure}[t]
 \centering
 \includegraphics[width=0.65\textwidth]{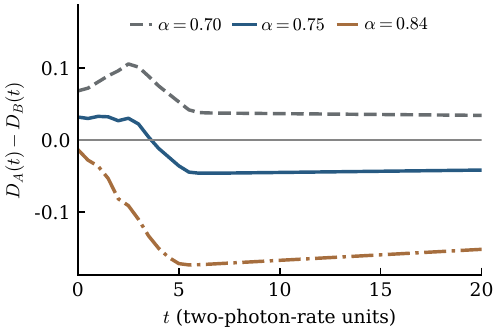}
\caption{Drive-controlled relaxation ordering of fixed initial
preparations.
Signed trace-distance difference
$\Delta D_{\rm tr}(t)=D_A(t)-D_B(t)$ for the initial
states defined in Eq.~\eqref{eq:ness_fixed_pair},
evolving under the driven bosonic dimer dynamics of
Eqs.~\eqref{eq:bosonH} and \eqref{eq:bosonjumps}.
Positive values indicate that state $A$ is farther
from stationarity than state $B$.
At $\alpha=0.75$, the initially more distant state
$A$ overtakes $B$ at $t\simeq3.62$, corresponding
to $\gamma_s t\simeq0.028$.
At $\alpha=0.70$, no reversal occurs within the
displayed time interval, whereas at $\alpha=0.84$,
state $A$ is already initially closer to stationarity.
The stationary state is determined separately for
each stabilization amplitude, while the initial
preparations and parameters $J=0.50$, $U=0.10$,
and $\kappa_1=0.004$ remain unchanged.
Time is expressed in units of the inverse two-photon
dissipation rate, and six Fock levels are retained
per mode.}
 \label{fig:ness_drive}
\end{figure}

Between these boundaries, the sampled drives exhibit a reversal of the trace-distance ordering. At $\alpha=0.75$, $D_A(0)-D_B(0)\simeq0.032$ and $|c_A/c_B|\simeq0.78$, giving a crossing near $\gamma_s t=0.028$ (Fig.~\ref{fig:ness_drive}). Crossings also occur at $\alpha=0.73,0.77,0.79$. At $\alpha=0.69$, the initially more distant state has the larger slow amplitude and no crossing occurs through $\gamma_s t=1$; at $\alpha=0.81$, state $A$ is initially closer. Calculations with six, seven, and eight retained levels per mode reproduce this ordering at the sampled drives, with the largest cutoff sensitivity near the upper boundary. Table~\ref{tab:dimer_crossing_cutoff} gives a direct cutoff comparison at the representative crossing and near the upper boundary. At $\alpha=0.75$, increasing the cutoff from six to eight levels changes the first crossing time by about $0.2\%$, and both cutoffs yield an initially more distant state $A$ with a smaller slow-mode amplitude. At $\alpha=0.81$ both cutoffs give a negative initial distance difference, consistent with the loss of the initial ordering required for this reversal.
\begin{table}[tbp]
\caption{Cutoff convergence of the driven-dimer reversal. Here $\Delta D_0=D_A(0)-D_B(0)$, and $\tau_\times=\gamma_s t_\times$ is the first positive-to-negative crossing in the displayed relaxation interval. A dash indicates that the initial ordering required for the $A$-over-$B$ reversal is absent.}
\label{tab:dimer_crossing_cutoff}
\centering\small
\begin{tabular}{@{}rrrrrr@{}}\toprule
$\alpha$ & $n_{\rm cut}$ & $\Delta D_0$ & $p_*$ & $|c_A/c_B|$ & $\tau_\times$\\\midrule
0.75 & 6 & 0.031927 & 0.324134 & 0.7846 & 0.02757\\
0.75 & 8 & 0.031838 & 0.324215 & 0.7840 & 0.02753\\
0.81 & 6 & $-0.001068$ & 0.370736 & 0.4775 & --\\
0.81 & 8 & $-0.001228$ & 0.370931 & 0.4764 & --\\\bottomrule
\end{tabular}
\end{table}

\paragraph{Initial-distance contribution of stationary pair coherence.}
The shifted pair dissipator includes a coherent pump component, $\mathcal D[a_j^2-\alpha^2]\rho=\mathcal D[a_j^2]\rho+\frac{\alpha^2}{2}[a_j^{\dagger 2}-a_j^2,\rho]$ for real $\alpha$. Let $\mathcal T_M(\rho)=\sum_n Q_n\rho Q_n$, where $Q_n$ projects onto total photon number $m_1+m_2=n$. This number-phase twirl retains the Fock populations and parity expectation while eliminating coherence between different total-number sectors. At $\alpha=0.75$, replacing $\rho_{\rm ss}$ by $\mathcal T_M(\rho_{\rm ss})$ solely in the initial-distance comparison changes $D_A(0)-D_B(0)$ from approximately $+0.032$ to $-0.039$. The effect persists across local cutoffs $6$--$8$. The twirled matrix is not the stationary state of the driven Lindbladian; this comparison isolates the contribution of stationary coherence to the initial trace-distance ordering, rather than specifying another relaxation protocol.

\paragraph{Inter-sector coherences at zero hopping.}
At $J=0$ and $\alpha=0.65$, consider the parity-matched diagonal state $\rho_{\rm mix}=(1-p)|00\rangle\langle00|+p|10\rangle\langle10|$ and the coherent preparation $|\psi\rangle=\sqrt{1-p}|00\rangle+\sqrt p|10\rangle$, where $p=(1-q_{\rm ss})/2$. Parity covariance ensures that the coherence between opposite photon-parity sectors does not contribute to $\langle P\rangle_t$; the two states therefore have identical parity trajectories. The coherent preparation excites long-lived modes in the parity-odd operator block, whereas the incoherent mixture remains within the parity-even block. At model time $t=10^3$, the coherent and incoherent states have full-state trace distances of approximately $0.18$ and $0.001$, respectively, at local cutoff $6$. Larger cutoffs preserve this pronounced separation. Matching parity suppresses the population tail but does not remove a slower coherence that the chosen state can excite.

\section{Full four-qutrit waveguide master equation and experimental parameter domain}

	\label{app:circuit}

	The stationary state, slow spectrum, and relaxation trajectories are obtained from the same four-qutrit master equation. Each transmon is truncated to $|g\rangle,|e\rangle,|f\rangle$, giving Hilbert-space dimension $3^4=81$.  In a frame rotating at the nominal $g\leftrightarrow e$ frequency,
	\begin{align*}
		H={}&\sum_{j=1}^{4}\delta_j n_j
		-\frac{\eta_{\rm q}}{2}\sum_{j=1}^{4}n_j(n_j-1)\\
		&+J\sum_{j=1}^{3}
		(a_j^\dagger a_{j+1}+a_{j+1}^\dagger a_j)\\
		&+\sum_{i<j}J_{ij}^{\rm wg}
		(a_i^\dagger a_j+a_j^\dagger a_i).
	\end{align*}
where $a_j$ is the truncated transmon lowering operator, $n_j=a_j^\dagger a_j$, $\delta_j$ is the local detuning, $\eta_{\rm q}$ is the anharmonicity, and $J$ is the nearest-neighbor exchange coupling. The waveguide-mediated exchange and collective decay coefficients are
	\begin{equation*}
		\begin{aligned}
			J_{ij}^{\rm wg}&=\frac{\gamma_{\rm wg}}{2}
			\sin\!\left(k|x_i-x_j|\right),\\
			\Gamma_{ij}&=\gamma_{\rm wg}
			\cos\!\left[k(x_i-x_j)\right].
		\end{aligned}
	\end{equation*}
Here $x_j$ denotes the position of transmon $j$, $k=2\pi/\lambda_g$ is the guided wave number, and $\gamma_{\rm wg}$ is the single-transmon radiative decay rate. Diagonalizing $\Gamma$ gives collective lowering modes $B_\alpha=\sum_j u_{\alpha j}a_j$ with eigenvalues $\lambda_\alpha$.  The thermal waveguide jumps are $\sqrt{(\bar n+1)\lambda_\alpha}\,B_\alpha$ and $\sqrt{\bar n\lambda_\alpha}\,B_\alpha^\dagger$, with $\bar n=[e^{\beta\hbar\omega}-1]^{-1}$.  Intrinsic loss, local number dephasing, and collective dephasing add $\sqrt{\kappa_{\rm nr}}a_j$, $\sqrt{\gamma_\phi}n_j$, and $\sqrt{\kappa_{\phi,c}}\sum_jn_j$, respectively.  The mirror-symmetric detunings are $\delta_j=(+\Delta,-\Delta,-\Delta,+\Delta)$.

	Hamiltonian coefficients and dissipative rates are quoted as conventional frequencies ($x/2\pi$); lengths and temperatures are given separately.  The nominal settings are $\eta_{\rm q}/2\pi=220\,$MHz, $J/2\pi=12\,$MHz, $\gamma_{\rm wg}/2\pi=14\,$MHz, guided wavelength $\lambda_g=96.2\,$mm, spacing $0.60\,$mm, $\Delta/2\pi=3.5\,$MHz, intrinsic loss $15\,$kHz, collective dephasing $437\,$kHz, and $\beta\hbar\omega=2.66573$.  The latter gives $\bar n=0.0748$ and an effective temperature near $130.5\,$mK at $7.25\,$GHz. The local dephasing rate $\gamma_\phi/2\pi$ is set to
20 or 50 kHz for all four transmons.

	The four-qutrit operator space has dimension $6561$.  Global excitation-number rotations decompose operator space into excitation-difference sectors, and the stationary state and all preparations used here belong to the invariant zero-difference block of dimension 1107.  Propagation in that invariant block is therefore exactly equivalent to the full four-qutrit master equation for this preparation family; full-space diagonalization gives the same leading spectrum.

	Table~\ref{tab:appFnominal} compares the slow-mode properties at the nominal device parameters for the two local dephasing rates.
	\begin{table}[tbp]
		\centering
\footnotesize
\setlength{\tabcolsep}{3.2pt}

		\caption{Slow relaxation in the four-qutrit model. Rates $\gamma_s$ are in $\mu\mathrm{s}^{-1}$; $\mathcal O_\Pi$ is the left-mode parity overlap.}
		\label{tab:appFnominal}
		\begin{tabular}{@{}lrrrrr@{}}
			\toprule
			$\gamma_\phi/2\pi$ & $q_{\rm ss}$ & $q_{\rm opt}$ & $\gamma_s$ & $\gamma_2/\gamma_s$ & $\mathcal O_\Pi$\\
			\midrule
			20 kHz & 0.7875 & 0.8352 & 0.647 & 5.07 & 0.9942\\
			50 kHz & 0.7831 & 0.8685 & 0.773 & 4.45 & 0.9911\\
			\bottomrule
		\end{tabular}
	\end{table}
	The residual slow amplitudes after stationary-parity matching are $2.60\%$ and $4.57\%$ of the larger endpoint amplitude at 20 and 50 kHz, respectively.

The preparation family consists of mixtures of the outer-pair Bell endpoints $\rho_{\rm seed,\pm}=|B_\pm\rangle\langle B_\pm|$, where
\begin{equation*}
    |B_\pm\rangle=
    \frac{|1000\rangle\pm|0001\rangle}{\sqrt2}.    
\end{equation*}
The reference is the odd endpoint, while the stationary-parity preparation is the mixture with reflection expectation $q_{\rm ss}$. Relaxation in Sec.~\ref{sec:circuit} is quantified by
\begin{equation*}
    d(t)=\frac{D_{\rm tr}[\rho(t),\rho_{\rm ss}]}
    {D_{\rm tr}[\rho(0),\rho_{\rm ss}]}.
\end{equation*}
The settling times correspond to the final passage below the prescribed distance threshold. All preparations evolve under the same generator.

	To identify a useful device parameter domain, we adopt three operational criteria: $\gamma_2/\gamma_s>2$, $\mathcal O_\Pi>0.98$, and a residual slow amplitude after stationary-parity matching below $10\%$ of the larger endpoint amplitude.  At the nominal noise levels, spacings of approximately $0.25$--$0.75$ mm satisfy these conditions.  At $0.60$ mm, local dephasing remains compatible up to about $120$ kHz and intrinsic loss through roughly $100$ kHz; exchange coupling $J/2\pi=9$--$30$ MHz maintains clear separation, whereas $3$--$6$ MHz brings additional slow modes close to the parity mode.  Mirror-breaking detunings up to about $1$ MHz retain strong parity alignment.  At the nominal geometry, $\gamma_{\rm wg}/2\pi\simeq6$--$18$ MHz remains in the same region.  Symmetric detuning over 0--10 MHz and anharmonicity over 120--340 MHz have comparatively weak effects over the ranges considered.

	For a chosen normalized-distance threshold $d_*$, preparation overhead can be compared with the relaxation advantage through
	\(\Delta t_{\rm prep}^{\max}=t_{\rm ref}(d_*)-t_{\rm match}(d_*).\)
	At the nominal 20 kHz point the break-even budgets are $2.82\,\mu$s at the 10\% threshold and $5.25\,\mu$s at 1\%; at 50 kHz they are $2.26\,\mu$s and $3.86\,\mu$s. These values set the maximum additional preparation time compatible with a net cycle-time advantage at the corresponding relaxation threshold, assuming equal remaining cycle overheads.

	\paragraph{Transition-frequency-resolved waveguide check.}
	The main circuit calculation uses one effective propagation wave number and thermal occupation for the qutrit lowering operator.  Resolving the $g\leftrightarrow e$ and $e\leftrightarrow f$ families separately gives
	\(a_j=A_{01,j}+A_{12,j},\quad A_{01,j}=|g_j\rangle\langle e_j|,\quad A_{12,j}=\sqrt2|e_j\rangle\langle f_j|,\)
	with
	\begin{equation*}
		\begin{aligned}
			\Gamma_{ij}^{(\nu)}&=\gamma_\nu\cos[k_\nu(x_i-x_j)],\\
			J_{ij}^{(\nu)}&=\frac{\gamma_\nu}{2}
			\sin[k_\nu|x_i-x_j|],\\
			&\hspace{2em}\nu\in\{01,12\}.
		\end{aligned}
	\end{equation*}
	For $f_{01}=7.25$ GHz and $f_{12}=7.03$ GHz, the illustrative transition-resolved calculation holds the effective phase velocity fixed, giving guided wavelengths $96.2$ and $99.21$ mm and thermal occupations $0.0748$ and $0.0816$ at the same temperature. The factors $\gamma_\nu$ specify the radiative coupling of each transition family; the $\sqrt{2}$ matrix element of the upper transition is already included in $A_{12,j}$. The transition-resolved calculations in Table~\ref{tab:appFfreq} use equal radiative coupling coefficients, $\gamma_{01}/2\pi=\gamma_{12}/2\pi=14\,\mathrm{MHz}$.
	A near-cutoff waveguide instead has a strongly frequency-dependent $k(\omega)$ and radiative coupling, both set by its geometry. Table~\ref{tab:appFfreq} compares the common-frequency and transition-resolved calculations for the three representative parameter sets.
	\begin{table}[tbp]
		\centering
\small
\setlength{\tabcolsep}{3.4pt}

		\caption{Waveguide spectral-resolution comparison. Each point is specified by $(d,\Delta/2\pi)$ in mm and MHz; $\mathcal O_\Pi$ denotes the left-mode parity overlap, and the residual is the slow-mode amplitude after stationary-parity matching relative to the larger endpoint amplitude.}
		\label{tab:appFfreq}
		\begin{tabular}{@{}llrrr@{}}
			\toprule
			$(d,\Delta/2\pi)$ & model & $\gamma_2/\gamma_s$ & $\mathcal O_\Pi$ & residual\\
			\midrule
			$(0.60,3.5)$ & common frequency & 5.068 & 0.9942 & 2.60\%\\
			& resolved & 4.681 & 0.9932 & 2.91\%\\
			$(0.35,2)$ & common frequency & 11.157 & 0.9988 & 1.24\%\\
			& resolved & 10.565 & 0.9985 & 1.32\%\\
			$(0.70,2)$ & common frequency & 4.954 & 0.9887 & 2.14\%\\
			& resolved & 4.750 & 0.9869 & 2.34\%\\
			\bottomrule
		\end{tabular}
	\end{table}
	At the nominal point, resolving the two transition families changes the 10\% and 1\% trace-distance speedups from $6.43$ and $4.20$ to $6.00$ and $3.85$.  For a linear spectral envelope, $\gamma_{12}=\gamma_{01}f_{12}/f_{01}$ with $\gamma_{01}/2\pi=14\,\mathrm{MHz}$, the gap ratio is $4.729$, the parity overlap $0.99334$, and the speedups $6.07$ and $3.91$.

	\paragraph{Preparation tolerance and excitation-readout relaxation.}
	A small error in the Bell-mixture probability generally restores a nonzero slow-mode amplitude, as in other strong-Mpemba preparations~\cite{MackinnonPaternostro2026}. Write the Bell-mixture preparation as $\rho(p)=p\rho_{\rm seed,+} +(1-p)\rho_{\rm seed,-}$ with $p=(1+q)/2$ and $\rho_{\rm seed,\pm}$ the even and odd Bell endpoints defined above. At the nominal point $p_{\rm ss}=0.894$, $p_{\rm opt}=0.918$, and the ideal $10^3$-shot parity uncertainty corresponds to $\sigma_p\simeq9.7\times10^{-3}$.  At five percentage points below the stationary matching probability, the calculated trace-distance speedups remain $5.25$ at the $10\%$ threshold and $2.23$ at $1\%$. This tolerance is distinct from the finite-shot estimator uncertainty considered below.

	A directly measurable performance observable is the total transmon excitation $N_{\rm exc}=\sum_j a_j^\dagger a_j$, reconstructed from local qutrit populations as $\langle N_{\rm exc}\rangle=\sum_j(P_{j,1}+2P_{j,2})$.  With
	\begin{equation*}
		r_N(t)=\frac{|\langle N_{\rm exc}\rangle_t-\langle N_{\rm exc}\rangle_{\rm ss}|}
		{|\langle N_{\rm exc}\rangle_{\rm ref}(0)-\langle N_{\rm exc}\rangle_{\rm ss}|},
	\end{equation*}
	the nominal reference and stationary-matched trajectories reach the 10\% threshold at $3.813$ and $0.639\,\mu$s and the 1\% threshold at $7.372$ and $1.924\,\mu$s, giving speedups $5.96$ and $3.83$.  The same metric gives $4.95$ and $2.76$ at 50 kHz local dephasing and $5.50$ and $3.52$ for the transition-resolved bath.

	Parity is the complementary mechanism observable.  Since $\|\Pi\|_\infty=1$,
	\(D_{\rm tr}(\rho,\rho_{\rm ss})\ge\tfrac12|\langle\Pi\rangle-\langle\Pi\rangle_{\rm ss}|.\)
	A nonzero parity deviation therefore witnesses incomplete relaxation without tomography, but small parity error does not upper-bound the full trace distance.

	The circuit results apply to the stated effective waveguide master equation.  A device-specific prediction should additionally use measured dispersion, package-mode structure, Purcell filtering, control errors, readout assignment, and any retardation or non-Markovian propagation relevant to the chosen hardware.

\subsection{Reflection-parity readout with qutrit levels}
The reflection operation in the simulated Hilbert space exchanges both mirror pairs, including their third levels. For local states $|a\rangle$, $a\in\{g,e,f\}$, define $S_{ij}^{(3)}|a_i b_j\rangle=|b_i a_j\rangle$. The full observable and its pair-resolved projectors are
\begin{equation}
 \Pi=S_{14}^{(3)}S_{23}^{(3)},\qquad
 P_{ij,\pm}=\frac{I\pm S_{ij}^{(3)}}2.
 \label{eq:qutrit_swap_readout}
\end{equation}
Each pair has six symmetric and three antisymmetric basis states. A projective readout of both pair parities produces a single binary outcome equal to their product, with expectation $\langle\Pi\rangle$. Implementing this readout requires a full qutrit-pair symmetry measurement, including the antisymmetric combinations containing $|f\rangle$; a qubit-only Bell measurement does not measure Eq.~\eqref{eq:qutrit_swap_readout} after multilevel evolution.

An alternative based on local qutrit rotations and level-resolved population measurements follows from the exact identity
\begin{equation}
 S_{ij}^{(3)}=\frac13 I_{ij}+\frac12\sum_{a=1}^{8}\lambda_a^{(i)}\lambda_a^{(j)},
 \label{eq:qutrit_swap_gellmann}
\end{equation}
where the Gell--Mann matrices satisfy $\Tr(\lambda_a\lambda_b)=2\delta_{ab}$. Expanding the product of the two swap operators in Eq.~\eqref{eq:qutrit_swap_readout} yields 81 terms, including the identity and two- and four-qutrit correlations, which can be estimated without an entangling readout but require multiple measurement settings and their associated shot costs. Such correlation reconstruction is not equivalent to the single-shot binary parity readout assumed in the finite-shot simulation.

For direct pair-parity measurements with independent symmetric sign-assignment error $e$ on each mirror pair, the measured global signal is attenuated by $(1-2e)^2$. A common attenuation cancels from the ideal stationary-anchored ratio in Eq.~\eqref{eq:circuit_calibration}, but reduces statistical contrast. Pair-gate errors, asymmetric assignments, leakage, and the connectivity needed to resolve the distant pair $(1,4)$ must be calibrated on the chosen device before using the ideal finite-shot success probabilities as experimental predictions.

\subsection{Endpoint-signal calibration}
The general parity-signal estimator is given by Eq.~\eqref{eq:circuit_calibration}, and its two-time variant by the endpoint differences in Sec.~\ref{sec:measuredcalibration}.  Here the observables $y_\pm(t)$ are calculated using the full four-qutrit master equation and the Bell endpoints.  At finite calibration time they retain faster-mode corrections; later the endpoint contrast decreases, raising the uncertainty of the inferred mixture probability.

At the nominal parameters, $q_{\rm ss}=0.78750$ and the exact slow-amplitude target is $q_{\rm opt}=0.83521$. A stationary-anchored estimate at $1.5\,\mu\mathrm{s}$ gives $q_{\rm cal}=0.83393$. The corresponding intrinsic full-state $1\%$ settling time is $1.191\,\mu\mathrm{s}$, compared with $1.641\,\mu\mathrm{s}$ for stationary-parity matching and $6.897\,\mu\mathrm{s}$ for the odd-Bell endpoint. 

\begin{figure}[t]
 \centering
 \includegraphics[width=0.62\textwidth]{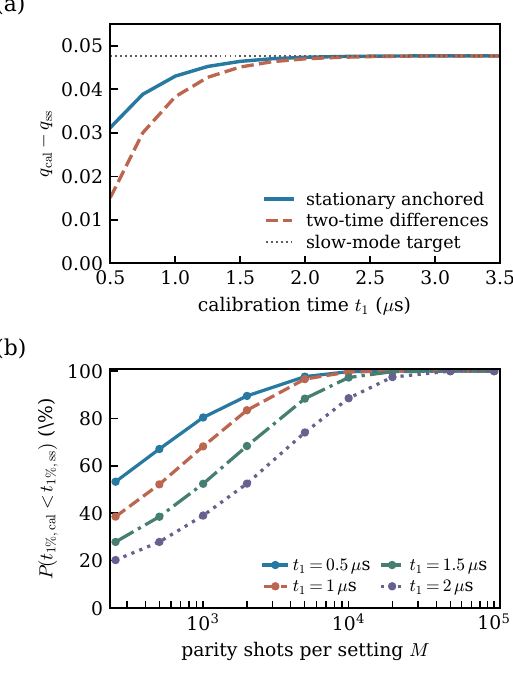}
 \caption{Parity calibration and measurement precision in the four-qutrit model. (a) Correction to stationary-parity matching inferred from the two Bell-endpoint signals. Both estimators approach the exact slow-mode target after faster transients decay. (b) Probability that finite-shot calibration reaches the 1\% full-state trace-distance threshold before stationary-parity matching. Each point uses $3\times10^4$ simulated calibration trials with ideal binary parity readout and $N_{\rm sh}$ shots per setting (denoted $M$ on the horizontal axis). Diminishing endpoint contrast makes later calibration statistically less reliable. Parameters are those of Fig.~\ref{fig:circuit}; preparation and readout overhead is excluded.}
 \label{fig:appF_finite_shots}
\end{figure}

Finite-shot estimates introduce a tradeoff between the decay of faster-mode corrections and the loss of endpoint contrast. In the ideal finite-shot model with $10^3$ parity measurements in each of three settings, calibration at $0.5\,\mu\mathrm{s}$ outperforms an exactly known stationary-parity preparation in $80.4\%$ of simulated realizations, compared with $52.3\%$ at $1.5\,\mu\mathrm{s}$. Figure~\ref{fig:appF_finite_shots} illustrates the bias--variance tradeoff in using late signals to refine the mixture. With $10^4$ ideal binary measurements per setting at a $1.0\,\mu\mathrm{s}$ calibration time, the median inferred-mixture settling time is $1.207\,\mu\mathrm{s}$, and $99.5\%$ of sampled calibrations improve on a preparation matched to exactly known $q_{\rm ss}$. 

The settling times begin after preparation and exclude calibration acquisition. At $10^4$ shots per setting, the median intrinsic gain is about $0.434\,\mu\mathrm{s}$ per later use. Sequential evolution for the two Bell-endpoint measurements alone requires at least $20\,\mathrm{ms}$ at this shot count; amortizing that cost requires more than $4.6\times10^4$ uses of a stable calibration, even before reset and readout overhead. The resulting cycle-time advantage therefore depends on the reuse of a stable calibration and on the actual measurement overhead.

\section{Reflection leakage and mirror-breaking effects at larger size}

	\label{app:largeN}

	We consider noninteracting spins coupled through spatially correlated thermal excitation and decay channels. The stationary state is a thermal product state, allowing the projected parity-transfer rate to be evaluated using $N\times N$ spatial correlation matrices. Let $E>0$ denote the dimensionless single-site transition energy, $r=e^{-2\pi E}$, $s_{ij}=|i-j|d$, and
	\begin{equation*}
		F_{ij}=\operatorname{sinc}(s_{ij})=
		\begin{cases}
			\sin(s_{ij})/s_{ij},&s_{ij}\neq0,\\
			1,&s_{ij}=0.
		\end{cases}
	\end{equation*}
	The total extent is $X=(N-1)d$.  If $\mathsf R$ reverses site order, the reflection-odd spatial block is $F_o=(F-\mathsf RF-F\mathsf R+\mathsf RF\mathsf R)/4$.  The single-site rates are $\Gamma_\downarrow=E/[2\pi(1-r)]$ and $\Gamma_\uparrow=r\Gamma_\downarrow$.  For the product thermal target, the reflection expectation is
	\(t_N(E)=\left[\frac{1+r^2}{(1+r)^2}\right]^{\lfloor N/2\rfloor}.\)

	The quadratic sinc expansion gives
	\begin{equation*}
		\begin{aligned}
			\gamma_{d^2}&=\kappa_N^{\rm sinc}(E)d^2,\\
			\kappa_N^{\rm sinc}(E)&=
			\frac{N(N^2-1)E}
			{36\pi\sinh(2\pi E)[1-t_N(E)^2]}.
		\end{aligned}
	\end{equation*}
	For the full sinc kernel, define $Q_\Pi=\Pi_N-t_NI$ and the stationary-state weighted inner product $\langle A,B\rangle_\rho=\Tr(\rho A^\dagger B)$.  Projection onto the span of $Q_\Pi$ gives
	\begin{equation*}
		\gamma_\Pi^{\rm proj}
		=-\frac{\operatorname{Re}\langle Q_\Pi,\mathcal L^\dagger Q_\Pi\rangle_\rho}
		{\langle Q_\Pi,Q_\Pi\rangle_\rho}.
	\end{equation*}
For the thermal product state, this projection reduces to
\begin{equation*}
    \gamma_\Pi^{\rm proj}
    =\frac{E\,\Tr(F_o)}
    {\pi\sinh(2\pi E)[1-t_N(E)^2]}.
\end{equation*}
The quadratic approximation follows from $\Tr(F_o)=N(N^2-1)d^2/36+O(d^4)$ at fixed $N$.
    
	The rate error is $\varepsilon_{\rm rate}=|\gamma_\Pi^{\rm proj}/\gamma_{d^2}-1|$.  For this factorized sinc model the thermal prefactor cancels in the ratio, so at fixed $N$ the rate error depends on $X$ but not on $E$.  At $N=200$ it reaches $1\%$ at $X\simeq0.576$ and $1.918\%$ at $X=0.80$, while it remains below $0.031\%$ for $X\le0.10$.

	\begin{samepage}
Using the stationary-state weighted norm $\|A\|_\rho=\sqrt{\langle A,A\rangle_\rho}$, the component of the adjoint dynamics orthogonal to
centered parity is quantified by
		\begin{equation*}
			r_\Pi=
			\frac{\|\mathcal L^\dagger Q_\Pi+\gamma_\Pi^{\rm proj}Q_\Pi\|_\rho}{\|Q_\Pi\|_\rho},
			\qquad
			\widetilde r_\Pi=\frac{r_\Pi}{\Gamma_\downarrow}.
		\end{equation*}
	\end{samepage}
	Table~\ref{tab:appGprojected} compares the projected rate and the departure from single-rate parity dynamics at $X=0.05$ and $N=200$.
	\begin{table}[tbp]
    \caption{Accuracy of the quadratic projected parity-transfer rate and the normalized adjoint residual $\widetilde r_\Pi$ at fixed extent $X=0.05$ and $N=200$, for three dimensionless transition energies $E$.}
    \label{tab:appGprojected}
    \centering
		\begin{tabular}{@{}rrrr@{}}
			\toprule
			$E$ & rate error (\%) & $\widetilde r_\Pi$ & $\gamma_\Pi^{\rm proj}$\\
			\midrule
			0.20 & $7.57\times10^{-3}$ & $1.49\times10^{-2}$ & $5.53\times10^{-4}$\\
			0.42 & $7.57\times10^{-3}$ & $7.49\times10^{-3}$ & $2.69\times10^{-4}$\\
			0.80 & $7.57\times10^{-3}$ & $2.36\times10^{-3}$ & $5.06\times10^{-5}$\\
			\bottomrule
		\end{tabular}
	\end{table}
	The rate error is below $0.008\%$ at all three energies, but this accuracy does not establish autonomous exponential relaxation of parity. Relative to the projected rate itself, the residual is $r_\Pi/\gamma_\Pi^{\rm proj}=\widetilde r_\Pi\Gamma_\downarrow/\gamma_\Pi^{\rm proj}\simeq1.20,\,2.00,\,5.97$ for the three energies in Table~\ref{tab:appGprojected}, respectively. Thus the quadratic expansion accurately captures the projected rate even when the orthogonal component of the adjoint dynamics exceeds it. Spectral isolation requires separate control of the complementary modes, as discussed in Appendix~\ref{app:projection}.

	For $N$ two-level sites the operator block with zero excitation-number difference has dimension
	\begin{equation*}
		D_0=\sum_{m=0}^{N}\binom Nm^2=\binom{2N}{N}.
	\end{equation*}
	At $N=200$, $\log_{10}D_0\simeq119$. The spatial-matrix projection therefore provides access to the parity-transfer scale without determining the full many-body relaxation spectrum.

	To examine the sensitivity of the slow mode itself to broken reflection symmetry, we return to the four-spin Davies model of Appendix~\ref{app:fourspin} and add the detuning $\epsilon_H(n_1-n_4)$ to the Hamiltonian. The frequency-resolved generator is recalculated for each $\epsilon_H$. Table~\ref{tab:appGmirror_spectrum} gives the resulting slow decay rate, spectral separation, and alignment with centered parity.
	\begin{table}[tbp]
    \caption{Slow decay rate, spectral separation, and centered-parity overlap in the four-spin Davies model with mirror-breaking detuning $\epsilon_H$.}
    \label{tab:appGmirror_spectrum}
    \centering
		\begin{tabular}{@{}rrrr@{}}
			\toprule
			$\epsilon_H/\omega_0$ & $\gamma_s$ & $\gamma_2/\gamma_s$ & $\mathcal O_\Pi$\\
			\midrule
			0      & $6.284\times10^{-4}$ & 71.08 & 0.99995\\
			0.001  & $7.05\times10^{-4}$  & 63.41 & 0.99990\\
			0.002  & $9.32\times10^{-4}$  & 48.00 & 0.99971\\
			0.005  & $2.46\times10^{-3}$  & 18.39 & 0.9981\\
			0.010  & $7.09\times10^{-3}$  & 6.63  & 0.9886\\
			0.020  & $1.762\times10^{-2}$ & 3.07  & 0.9178\\
			0.050  & $3.376\times10^{-2}$ & 2.67  & 0.6365\\
			\bottomrule
		\end{tabular}
	\end{table}

	Mirror breaking also shifts the optimum within the accessible preparation family. We retain the preparation endpoints defined in
Appendix~\ref{app:fourspin}, varying only their mixing probability. Let $p_-^{\rm ss}=\Tr(P_-\rho_{\beta,\epsilon_H})$ denote the odd-sector weight of the perturbed Gibbs state $\rho_{\beta,\epsilon_H}$. Table~\ref{tab:appGop} compares the preparation matched to this weight with the even-sector reference at $\tau=\gamma_s(\epsilon_H)t=0.1$. Each distance is measured relative to the perturbed Gibbs state and normalized by its own initial value.
	\begin{table}[tbp]
		\centering
\small
\setlength{\tabcolsep}{3.4pt}

		\caption{Mirror-breaking detuning in the four-spin Davies generator. $R_X=D_X(\tau)/D_X(0)$ at $\tau=0.1$; $p_-^{\rm best}$ minimizes the distance within the preparation family.}
		\label{tab:appGop}
		\begin{tabular}{@{}rrrrr@{}}
			\toprule
			$\epsilon_H/\omega_0$ & $p_-^{\rm ss}$ & $p_-^{\rm best}$ & $R_{\rm ref}$ & $R_{\rm match}$\\
			\midrule
			0.000 & 0.12894 & 0.13078 & 0.5247 & 0.00901\\
			0.005 & 0.12894 & 0.14137 & 0.5440 & 0.0964\\
			0.010 & 0.12895 & 0.18827 & 0.6653 & 0.3541\\
			0.020 & 0.12899 & 0.23192 & 0.7313 & 0.5728\\
			0.050 & 0.12925 & 0.36404 & 0.6987 & 0.6486\\
			\bottomrule
		\end{tabular}
	\end{table}
	Here $p_-^{\rm best}$ minimizes the absolute trace distance within the fixed preparation family at the stated normalized time. It is a finite-time optimum rather than an exact slow-mode cancellation condition.

	Weak mirror breaking increases the slow rate while retaining strong parity alignment and a substantial preparation advantage. At larger $\epsilon_H$, the alignment deteriorates and the advantage decreases, even though the stationary odd-sector weight changes little. The stationary parity alone therefore becomes a less accurate guide to preparation as reflection symmetry is broken.

\section{Mirror-pair memory in a finite-temperature XX chain}\label{app:central_pair}

Suppression of reflection-odd reservoir couplings at small nearest-neighbor separation does not necessarily establish a separation between parity transfer and the relaxation of other observables in large arrays. A mirror-pair correlation illustrates this distinction in an XX chain with $N=2m\ge4$ sites, a fixed nearest-neighbor hopping strength $J$, and thermal lowering and raising correlations $\gamma_\downarrow F_{ij}$ and $\gamma_\uparrow F_{ij}$, where
\begin{equation*}
 H_N=J\sum_{j=1}^{N-1}(\sigma_j^+\sigma_{j+1}^-+\mathrm{H.c.}),\quad
 F_{ij}=\operatorname{sinc}\!\left[\frac{\ell(i-j)}{N-1}\right].
\end{equation*}
Here the total phase extent $\ell>0$, the single-site rates, and $J$ remain fixed as $N$ increases. Let $r=\gamma_\uparrow/\gamma_\downarrow\in(0,1)$, $u=r/(1+r)$, and $a=(1-u)^2+u^2<1$. The product state $\omega_N=(1+r)^{-N}r^{\hat M}$, where $\hat M$ is total excitation number, is stationary: the Hamiltonian conserves $\hat M$, and the paired raising and lowering channels preserve the state because their rates have ratio $r$. This is a stationary state of the specified spin-flip model, rather than the Gibbs state of the interacting XX Hamiltonian in general. Its reflection expectation is $q_N=a^m$.

The parity-conditioned blocks of the product stationary state of the \emph{collective} ($\ell=0$) dynamics define the projected parity-transfer rate
\begin{align}
 \Gamma_N&=\frac{4\gamma_\downarrow u T_N}{1-q_N^2},\notag\\
 T_N&=\frac12\sum_{j=1}^{N}\left[1-\operatorname{sinc}\!\left(\frac{\ell(2j-N-1)}{N-1}\right)\right].
 \label{eq:central_projected_transfer}
\end{align}
Here $T_N=\Tr(P_oF)$ is the total reflection-odd spatial channel weight, with $P_o=(I-\mathsf R)/2$ the projector onto the odd spatial subspace. At fixed $\ell>0$, the Riemann sum yields $\Gamma_N/(N\gamma_\downarrow)\to2u[1-\operatorname{Si}(\ell)/\ell]>0$, where $\operatorname{Si}(\ell)=\int_0^\ell(\sin x)/x\,dx$. This is a projected transfer rate, not the exact finite-spacing Liouvillian gap.

Let $P_c=S_{m,m+1}$ exchange the two central spins. For every pair use the thermal diagonal probabilities $((1-u)^2,u(1-u),u(1-u),u^2)$ in the ordered basis $|00\rangle,|01\rangle,|10\rangle,|11\rangle$, allowing a real coherence $c$ between $|01\rangle$ and $|10\rangle$. Its swap expectation is $a+2c$, while both one-site excitation probabilities remain $u$. Choose the central pair with $c=u(1-u)$, one outer mirror pair with $c=-a u(1-u)$, and every other mirror pair in its unmodified product thermal state. Each two-spin density matrix is positive semidefinite because $|c|\le u(1-u)$. The initial many-body state $\rho_0$ is the tensor product of these mirror-pair density matrices. The central and selected outer pairs have swap expectations $1$ and $a^2$, respectively, while the remaining $m-2$ pairs have expectation $a$. Since reflection is the product of these disjoint swaps, the resulting preparation satisfies
\begin{align}
 \Tr(\Pi_N\rho_0)&=a^m=q_N,\notag\\
 \langle n_j\rangle_0&=u,\qquad
 \Tr(P_c\rho_0)=1.
 \label{eq:central_matched_state}
\end{align}
In contrast, $\Tr(P_c\omega_N)=a$. Thus the initial parity and every local occupation equal their stationary values, while the central-pair correlation does not.

The exchange bond within the central pair commutes with $P_c$, as do all bonds disjoint from that pair. Only the two bonds connecting the central sites to their external neighbors contribute to the Hamiltonian commutator. Each has operator norm $|J|$, so $\|[H_N,P_c]\|_\infty\le4|J|$. The dissipative contribution is controlled by the differences between the bath correlations of the two swapped sites. Using $|1-\operatorname{sinc}x|\le x^2/6$ and $|\operatorname{sinc}'x|\le|x|/3$ gives the uniform bound
\begin{equation}
 \|\mathcal L_N^\dagger P_c\|_\infty\le M_N
 =4|J|+\frac{2\gamma_\downarrow(1+r)\ell^2}{3}
 \left[1+\frac{1}{(N-1)^2}\right].
 \label{eq:central_swap_speed}
\end{equation}
Since $\|P_c\|_\infty=1$, trace-distance duality and the bound on the rate of change of its expectation imply
\begin{equation}
 D_{\rm tr}(\rho_0(t),\omega_N)\ge
 \frac12\max\{0,1-a-M_Nt\}.
 \label{eq:central_trace_bound}
\end{equation}
Consequently, on the shrinking projected-transfer timescale $t_N=\tau/\Gamma_N$ at every fixed $\tau>0$,
\begin{equation}
 \liminf_{N\to\infty}D_{\rm tr}(\rho_0(t_N),\omega_N)
 \ge\frac{1-a}{2}=u(1-u)>0.
 \label{eq:central_trace_limit}
\end{equation}
For $r=0.4$, the right-hand side is about $0.204$. The initial trace distance is approximately $0.283$, independently of $N$, because tensoring both states with identical thermal states on the remaining mirror pairs leaves their trace distance unchanged. Direct four- and six-spin evaluations verify the central-swap adjoint bound and its stationary-weighted norm; the analytical inequality provides the arbitrary-even-$N$ statement.

At fixed microscopic $J$ and bath extent, the projected parity-transfer rate increases with system size, whereas the rate of change of the central-swap expectation remains bounded. The resulting trace-distance bound establishes that matching global parity and local populations is insufficient for full-state relaxation on the projected-transfer timescale. This result concerns a projected rate rather than an exact Liouvillian eigenvalue and applies to fixed exchange, distinct from the $J/d$ scaling in Sec.~\ref{sec:constructive}.

\section{Gibbs-thermalizing parity model in the thermodynamic limit}
\label{app:encoded_limit}

An encoded model illustrates how thermodynamic relaxation can retain global reflection-sector memory at arbitrarily large size. Let $N=2m$ physical spins form $m$ mirror pairs, each restricted to the symmetric and antisymmetric one-excitation states $|+\rangle$ and $|-\rangle$, with reflection eigenvalues $+1$ and $-1$. The encoded Hamiltonian is $H_{\rm enc}=\Delta\sum_{j=1}^m|-\rangle_j\langle-|$, with $\Delta>0$ and $r=e^{-\beta\Delta}$. The dynamics considered here differ from those of the interacting spin models with spatially correlated reservoirs.

Detailed-balance jumps simultaneously excite or de-excite two encoded pairs at rate scale $\kappa/m$, preserving global reflection parity. Weaker single-pair excitation and decay processes at scale $\epsilon/m$ exchange population between the sectors. For permutation-invariant density matrices diagonal in the encoded basis, let $P_k(t)$ be the probability that exactly $k$ pairs are antisymmetric. The evolution reduces exactly to the $(m+1)$-state population equation $\dot P_k=\sum_l Q_{kl}P_l$, with nonzero off-diagonal transition rates
\begin{align}
 Q_{k+2,k}&=\frac{\kappa r^2}{2m}(m-k)(m-k-1),\notag\\
 Q_{k-2,k}&=\frac{\kappa}{2m}k(k-1),\notag\\
 Q_{k+1,k}&=\frac{\epsilon r}{m}(m-k),\notag\\
 Q_{k-1,k}&=\frac{\epsilon}{m}k.
 \label{eq:encoded_rates}
\end{align}
The diagonal entries enforce probability conservation. For $\kappa,\epsilon>0$ these rates define an irreducible reversible chain with stationary distribution $\pi_k={m\choose k}p^k(1-p)^{m-k}$, where $p=r/(1+r)$. Permutation invariance assigns equal populations to configurations with the same $k$, so the encoded Gibbs free-energy excess is $\beta[F(t)-F_\beta]=D_{\rm KL}(P_t\Vert\pi)$. Global reflection parity is $s_k=(-1)^k$, with Gibbs expectation $q_\beta=(1-2p)^m$.

The two preparations probe different relaxation processes. Write $B_k(h)={m\choose k}(p+h)^k(1-p-h)^{m-k}$ for a binomial distribution with $0<p+h<1$. Preparation $A$ has a displaced population envelope with $h=c/\sqrt m$, where $c$ is independent of $m$, while preparation $B$ has the Gibbs envelope with a prescribed parity bias $b\in[-1,1]$. Their populations are
\begin{align*}
 P_k^A(0)&=B_k(c/\sqrt m)
 \frac{1+q_\beta s_k}{1+q_A s_k},\\
 P_k^B(0)&=\pi_k\frac{1+b s_k}{1+q_\beta s_k},
\end{align*}
where $q_A=[1-2(p+c/\sqrt m)]^m$ is the parity of the uncorrected binomial law. The reweighting fixes the parity of $A$ to $q_\beta$ and that of $B$ to $b$, without altering the relative probabilities within either parity sector.

To obtain the relaxation of the population envelope, consider the centered fluctuation $z=(k-mp)/\sqrt m$ and write $v=p(1-p)$. For the backward generator $G_m=Q^{\mathsf T}$, expansion of Eq.~\eqref{eq:encoded_rates} gives
\begin{align*}
 G_m z&=-2\kappa r z+O(m^{-1/2}),\\
 \sum_{l\ne k}Q_{lk}(z_l-z_k)^2
 &=4\kappa r v+O(m^{-1/2}),
\end{align*}
for bounded $z$ at fixed $r$, $\kappa$, and $\epsilon$. The leading drift follows from the pair-flip contribution $\kappa[r^2(m-k)(m-k-1)-k(k-1)]/m$ to the rate of change of $k$. The single-pair flips contribute only at subleading order to the fluctuation dynamics. The limiting fluctuation generator is therefore $-2\kappa r z\partial_z+2\kappa r v\partial_z^2$. Its stationary Gaussian has variance $v$, and the displaced Gaussian relaxes at constant variance with mean $c_t=ce^{-2\kappa rt}$.

The entropy limit can be obtained directly from the reversible population equation. For the likelihood $f_k=P_k/\pi_k$, detailed balance gives $\dot f=G_m f$. Define $g_{m,k}(t)=B_k(c_t/\sqrt m)/\pi_k$. Substituting this likelihood into the backward equation, using
\[
 \frac{g_{m,k+1}}{g_{m,k}}=
 \frac{(p+c_t/\sqrt m)(1-p)}{p(1-p-c_t/\sqrt m)},
\]
shows that both $\partial_t\ln g_{m,k}$ and $(G_m g_m)_k/g_{m,k}$ have leading term $-2\kappa r c_t(z-c_t)/v$. The remaining terms are bounded by $O(m^{-1/2})$ times a polynomial in $|z|$. The binomial exponential moments bound the corresponding weighted residual $\|\partial_t g_m-G_m g_m\|_{2,\pi}=O(m^{-1/2})$ on bounded time intervals, where $\|f\|_{2,\pi}^2=\sum_k\pi_k|f_k|^2$. Both $q_A$ and $q_\beta$ are exponentially small as $m\to\infty$, so the initial parity correction changes the likelihood by an exponentially small amount in this norm. Since the reversible semigroup is contractive in $L^2(\pi)$, the evolving likelihood for $A$ differs from $g_m(t)$ by $O(m^{-1/2})$. The bounded second moments of the likelihoods ensure convergence of their relative entropies to the same limit. In particular,
\[
 D_{\rm KL}(B(c_t/\sqrt m)\Vert\pi)
 =\frac{c_t^2}{2v}+O(m^{-1/2}).
\]
Thus the quadratic dependence of the free-energy excess on the displacement gives the decay factor $e^{-4\kappa rt}$.

For preparation $B$, the relevant variable is instead the parity bias. Only single-pair flips change $s_k$, giving the exact adjoint action
\begin{align*}
 (G_m s)_k&=-2a_m(k)s_k,\\
 a_m(k)&=\epsilon\left[r(1-k/m)+k/m\right].
\end{align*}
Under the Gibbs distribution, $k/m$ concentrates at $p$, and $a_m(k)=2\epsilon p+\epsilon(1-r)z/\sqrt m$. Consequently $s-q_\beta$ is an approximate eigenfunction in $L^2(\pi)$ with decay rate $\gamma_\Pi=4\epsilon p$ and residual of order $m^{-1/2}$. The initial likelihood of $B$ is $1+(b-q_\beta)(s-q_\beta)/(1-q_\beta^2)$. Contractivity therefore gives, on bounded time intervals,
\[
 f_k^B(t)=1+\frac{b-q_\beta}{1-q_\beta^2}
 e^{-\gamma_\Pi t}(s_k-q_\beta)+o_{L^2(\pi)}(1).
\]
The two Gibbs parity weights tend to $1/2$, so the relative entropy tends to that of a binary distribution with bias $be^{-\gamma_\Pi t}$ relative to equal weights.

Combining the envelope and parity relaxation results gives
\begin{align}
 \beta\Delta F_A(t)&\longrightarrow
 \frac{c^2}{2p(1-p)}e^{-4\kappa r t},\notag\\
 \beta\Delta F_B(t)&\longrightarrow
 \Phi\!\left(be^{-\gamma_\Pi t}\right),
 \quad \gamma_\Pi=\frac{4\epsilon r}{1+r},
 \label{eq:encoded_limiting_F}
\end{align}
where $\Phi(z)=\tfrac{1+z}{2}\ln(1+z)+\tfrac{1-z}{2}\ln(1-z)$. For $c=0.37$, $b=0.48$, $r=0.4$, $\epsilon=0.015$, and $\kappa=1$, preparation $A$ has a larger initial free-energy excess but relaxes faster, with the limiting crossing at $\kappa t\simeq0.65663$. Direct evolution under Eq.~\eqref{eq:encoded_rates} gives $\kappa t_\times\simeq0.629$, $0.635$, and $0.648$ for physical spin sizes $N=40$, $200$, and $2000$,
respectively.

The initially farther distribution has exponentially small parity imbalance even before the parity correction. Its relaxation is governed by the population envelope, whereas the deliberately parity-biased reference retains a slower thermodynamic contribution. This distinction persists at large $m$ because the envelope carries a finite excess free energy through fluctuations of order $\sqrt m$, while the reference carries finite information in the relative weights of the two parity sectors. The invariant diagonal dynamics constitute a reversible classical Markov chain: the crossing illustrates a thermodynamic parity bottleneck within the encoded model, distinct from the interacting Davies and sinc-correlated XX dynamics.

A full-spin realization can include the excluded $|00\rangle$ and $|11\rangle$ pair states, both at energy $\Lambda$ relative to $|+\rangle$, with thermally balanced transitions into them. For additive pair energies the Gibbs probability of the encoded space is
\[
 W_{\rm enc}=\left[\frac{1+r}{1+r+2e^{-\beta\Lambda}}\right]^m.
\]
A penalty $\beta\Lambda=\log N+O(1)$ gives a finite nonzero limiting confinement weight if the offset converges, whereas $\beta\Lambda-\log N\to+\infty$ makes the Gibbs leakage vanish. A fixed penalty instead leads to vanishing encoded weight as $N$ increases. The resulting suppression of equilibrium leakage provides a route toward embedding the encoded dynamics in the full spin Hilbert space. The persistence of the
thermodynamic crossing then depends on the transition rates between the encoded and excluded states and on the relaxation dynamics outside the encoded space.

\end{document}